\documentclass[prd,floatfix,onecolumn,amsmath,amssymb,10pt]{revtex4}
\usepackage{newtxtext,newtxmath} 
\usepackage{graphicx,color,dcolumn,booktabs,bm}
\usepackage{subfigure}
\usepackage{amssymb}
\usepackage{longtable}
\usepackage{indentfirst}
\usepackage{epsfig,gensymb,siunitx}
\usepackage{feynmf}   
\usepackage{epstopdf}   
\usepackage{slashed}  
\usepackage{cases}
\usepackage{xcolor}
\definecolor{navyblue}{RGB}{0,0,150}
\definecolor{CobaltBlue}{rgb}{0,0.28,.67}
\definecolor{maroon}{RGB}{139,25,150}
\usepackage{multirow}
\usepackage{float}
\usepackage{pgf}
\usepackage{graphicx,color,dcolumn,booktabs,bm}
\usepackage[colorlinks, citecolor=purple,anchorcolor=purple,menucolor=purple, linkcolor=purple,filecolor=purple,runcolor=purple,urlcolor=purple,frenchlinks=purple, urlcolor=purple]{hyperref}
\usepackage{orcidlink}
\usepackage{bbold}
\usepackage{tikz}
\usepackage[compat=1.1.0]{tikz-feynman}
\usetikzlibrary{decorations.markings}

\tikzfeynmanset{
	momentum arrow/.style={
		decoration={
			markings,
			mark=at position 0.55 with {\arrowreversed{>}}
		},
		postaction={decorate}
	}
}

\begin{document}
	\preprint{}
	
	\title{\color{navyblue}{ Spin-5/2 strange  $s^3q^2\bar{s}^2$  heptaquark of the form  $\Lambda\phi\phi$ with both parities}}
	
	\author{K.~Azizi$^{1,2}$\orcidlink{0000-0003-3741-2167}}
	\email{kazem.azizi@ut.ac.ir}
	\thanks{Corresponding author}
	
	\author{Z.~Asmaee$^{1}$\orcidlink{0000-0002-3357-0574}}
	\email{zahra.asmaee@ut.ac.ir}

	\affiliation{
	$^{1}$Department of Physics, \href{https://ut.ac.ir/en}{University of Tehran}, North Karegar Avenue, Tehran 14395-547, Iran\\
	$^{2}$Department of Physics, \href{https://www.dogus.edu.tr/en}{Dogus University}, Dudullu-\"{U}mraniye, 34775
	Istanbul,  T\"{u}rkiye}	
	
\begin{abstract}
We study hidden-strangeness heptaquark states with quark content $s^3q^2\bar{s}^2$ ($q=u,d$), isospin $I=0$, strangeness $-1$ and spin $J=5/2$ with negative and positive parities  in the framework of QCD sum rules. The states are interpolated by a local current built as the product of a general $\Lambda$-type baryon current, with mixing parameter $\beta=\tan\theta$, and two $\phi$-meson vector currents. The
correlation function is computed with $m_u=m_d=0$, keeping terms linear in $m_s$ and nonperturbative contributions up to condensate dimension 15. Two Lorentz structures that receive contributions only from spin-$5/2$ states are identified in the ordered Dirac basis, and
the positive- and negative-parity states are separated with parity projected sum rules. The working regions of the Borel parameter, the continuum threshold and the mixing angle are fixed
by requiring a sizeable pole contribution, a small contribution from the highest dimension terms of the operator product expansion, and positivity of the Borel transformed sum rules. We obtain
$m_{5/2^+}=4.56^{+0.13}_{-0.14}~\mathrm{GeV}$ and
$m_{5/2^-}=4.45^{+0.14}_{-0.15}~\mathrm{GeV}$, with normalized
residues
$\tilde{\lambda}_{5/2^+}=(3.59^{+1.16}_{-1.02})
\times10^{-5}~\mathrm{GeV}^9$ and
$\tilde{\lambda}_{5/2^-}=(2.51^{+0.87}_{-0.78})
\times10^{-5}~\mathrm{GeV}^9$. The uncertainties are dominated by the continuum threshold,
to which the masses are closely tied ($m\simeq\sqrt{s_0}-0.5$~GeV).
The two parities are nearly degenerate because the chirality-odd part is small and they lie about $1.3$--$1.4~\mathrm{GeV}$ above the $\Lambda\phi\phi$ threshold.
\end{abstract}
\maketitle
\section{Introduction}\label{Introduction}
Since the early days of the quark model~\cite{Gell-Mann:1964ewy, Zweig:1964ruk, Zweig:1964jf}, it has been recognized that neither the quark model nor QCD forbids the existence of hadrons beyond the conventional $q\bar q$ and $qqq$ configurations~\cite{Jaffe:1976ig, Jaffe:1976yi}. Over the past two decades, numerous candidates for such multiquark states have been reported. Among the prominent examples are the charmonium-like $X(3872)$~\cite{Belle:2003nnu}, charged charmonium-like states, and doubly charmed tetraquark states; see Refs.~\cite{Chen:2022asf, Brambilla:2019esw} for reviews.
	
Among baryons, the hidden charm pentaquarks observed by the LHCb Collaboration in the $J/\psi p$ spectrum~\cite{LHCb:2015yax, LHCb:2019kea}, together with their strange counterparts in the $J/\psi\Lambda$ spectrum~\cite{LHCb:2020jpq, LHCb:2022ogu}, provided strong evidence for baryonic structures containing a hidden quark-antiquark pair. 
Their proximity to baryon-meson thresholds has prompted extensive debate over their possible interpretations as hadronic molecules, compact multiquark configurations, or kinematic effects~\cite{Chen:2022asf, Brambilla:2019esw}. The history of claims concerning the light $\Theta^+$ pentaquark~\cite{LEPS:2003wug, Hicks:2005gp, Hicks:2012zz} also highlights the need for caution when interpreting signals of light multiquark states.
	
The light hidden strangeness sector provides a natural counterpart to the hidden charm sector, with the $\phi$ meson ($\approx s\bar{s}$) playing a role analogous to that of charmonium. Since the $\phi$ is nearly a pure $s\bar{s}$ state, its interaction with non-strange hadrons is expected to be suppressed by the OZI rule. Consequently, a significant attractive $\phi$-baryon interaction would be of particular interest, as it could indicate the importance of mechanisms beyond conventional meson exchange. The possibility of a $\phi N$ bound state driven by multigluon exchange was proposed long ago~\cite{Gao:2000az}.
More recently, the ALICE Collaboration reported experimental evidence for an attractive $p\phi$ interaction through femtoscopy~\cite{ALICE:2021cpv}, while lattice QCD calculations with nearly physical quark masses found an attractive $N\phi$ potential in the spin-$3/2$ channel~\cite{Lyu:2022imf}.
On the experimental side, BESIII has studied baryon–antibaryon–$\phi$ final states, e.g. $\psi(3686)\to\Sigma^0\bar\Sigma^0\phi$, and searched for intermediate structures in the $\Sigma\phi$ system, without conclusive evidence~\cite{BESIII:2024muk}. Recent theoretical studies of hidden strangeness pentaquarks have also appeared~\cite{Liu:2025hvc, Ben:2025vfw}. These developments motivate investigating whether the baryon--$\phi$ attraction could also be relevant in systems containing a baryon and two $\phi$ mesons, corresponding to seven-quark (heptaquark) configurations.
	
The $\Lambda\phi\phi$ system is a natural candidate for this study. The $\Lambda$ is an isosinglet with strangeness $-1$, while the $\phi$ meson has isospin zero and strangeness zero. Thus, the $\Lambda\phi\phi$ system has $I=0$ and strangeness $S=-1$. In an $S$-wave configuration, the two identical $\phi$ mesons can couple to total spin $j_{\phi\phi}=0$ or $2$, in accordance with Bose symmetry. The $j_{\phi\phi}=2$ configuration, combined with the spin-$1/2$ of the $\Lambda$, allows total spin $J=5/2$ with positive parity. This is the maximum spin attainable for the $\Lambda\phi\phi$ system in an $S$-wave. The corresponding quark content is $s^3q^2\bar{s}^2$ ($q=u,d$).
	
Heptaquarks have so far received little attention. They have been discussed as molecular-type $K\pi N$ ``Borromean'' states in connection with the $\Theta^+$~\cite{Bicudo:2003rw}, in algebraic models of multiquark spectra~\cite{NunezV:2004qam}, and in a chromomagnetic model study of heptaquarks containing two identical heavy antiquarks~\cite{Park:2017mdp}. The latter study found that the $q^2s^3\bar{s}^2$ configuration with $I=0$ and total spin $J=5/2$ is the most stable heptaquark against strong decay into one baryon and two mesons within that model. This coincides with the quark content and spin of the $\Lambda\phi\phi$ system discussed above. A QCD-based study of this channel is therefore well motivated. To the best of our knowledge, no QCD sum rule (QCDSR) analysis of heptaquarks has been reported so far.
	
The QCDSR method~\cite{Shifman:1978bx, Shifman:1978by, Reinders:1984sr, Ioffe:1981kw} has been extensively applied to multiquark hadrons, including tetraquarks~\cite{Agaev:2020zad}, pentaquarks~\cite{Ben:2025vfw, Azizi:2023iym, Yang:2022uot, Duan:2024uuf}, and six-quark states~\cite{Mutuk:2022zgn, Ahmadi:2025vjv}. In particular, parity projected sum rules for molecular-type pentaquark currents with spins up to $5/2$ have been used for doubly charmed pentaquarks~\cite{Duan:2024uuf}. The analysis of heptaquark correlators is technically demanding. 
The operator product expansion (OPE) involves seven propagators and receives contributions from vacuum condensates of increasingly high dimension, of which those up to dimension $15$ are retained here.
In addition, the spectral densities grow as $s^8$, making the requirements of pole dominance and OPE convergence considerably more difficult to satisfy simultaneously than in ordinary baryon studies.

For a spin-$5/2$ current, one must isolate Lorentz structures that receive no contributions from spin-$3/2$ and spin-$1/2$ states. Moreover, baryonic currents couple to states of both positive and negative parity~\cite{Jido:1996ia, Ohtani:2012ps}, requiring both parity contributions to be treated consistently. 
In multiquark QCDSR analyses, factorizable contributions associated with noninteracting multihadron configurations must also be considered~\cite{Lucha:2019pmp, Lucha:2019cpe}. Such contributions can affect the interpretation of the extracted poles and should therefore be kept in mind when discussing the nature of the states coupled to the interpolating current.
Accordingly, the poles extracted from the correlation function characterize the spectral strength coupled to the chosen interpolating current and do not, by themselves, establish a compact heptaquark structure.
	
In this work, a $\Lambda\phi\phi$-type interpolating current is constructed using a general $\Lambda$ current~\cite{Ioffe:1981kw, Chung:1981cc}, characterized by a mixing parameter $\beta$. The correlation function is calculated in the limit $m_u=m_d=0$, retaining terms linear in $m_s$ and including condensates up to dimension 15. Two Lorentz structures associated exclusively with spin-$5/2$ states are identified in the ordered Dirac basis, and the $5/2^+$ and $5/2^-$ contributions are separated using parity projected sum rules. While the tensor structure $g_{\mu\alpha}g_{\nu\beta}+g_{\mu\beta}g_{\nu\alpha}$ has been adopted in earlier spin-$5/2$ analyses~\cite{Duan:2024uuf}, we show explicitly that its coefficients of $\slashed p$ and $\mathbb{1}$ receive no contributions from spin-$3/2$ and spin-$1/2$ states in the ordered basis. The masses and residues of these states are then determined. The working regions of all auxiliary parameters are established, with the dependence of the results on $\beta$ examined throughout its considered range. An uncertainty analysis is also provided.

The analysis yields poles at approximately $4.56$ GeV for $J^P=5/2^+$ and $4.45$ GeV for $J^P=5/2^-$, with uncertainties dominated by the continuum threshold. These masses lie about $1.3$--$1.4$ GeV above the $\Lambda\phi\phi$ threshold. 
The analysis is not sensitive to a near-threshold pole, since no acceptable Borel window exists for $s_0\lesssim20$~GeV$^2$.

The paper is organized as follows. In Section~\ref{sec2}, the interpolating current is introduced, the physical and QCD representations of the correlation function are derived, and the parity-projection procedure is presented. Section~\ref{sec3} is devoted to the numerical analysis and the presentation of the results. Finally, Section~\ref{sec4} discusses the findings and summarizes the conclusions.  We give some details of the calculations in the appendices. 
	
\section{The QCDSR approach for the heptaquark state}\label{sec2} 	
The QCDSR formulation begins with the construction of the two-point correlation function using the chosen interpolating current. The correlation function is evaluated in both the physical and QCD representations. By matching the corresponding Lorentz structures and applying the parity projection method, the sum rules for the $J^P=5/2^+$ and $J^P=5/2^-$ states are derived.
\subsection{Interpolating current for the heptaquark}\label{subsec: Interpolating current}
In the QCDSR approach, the properties of the hadronic states are investigated through the two-point correlation function constructed from the corresponding interpolating current. For the hidden strangeness heptaquark considered in this work, the correlation function is defined as~\cite{Shifman:1978bx, Reinders:1984sr, Duan:2024uuf, Colangelo:2000dp, Wang:2017zjw}
\allowdisplaybreaks
\begin{align}
\Pi_{\mu\nu\alpha\beta}(p)=i\!\int\! d^4x\,e^{ip\cdot x}\,\langle0|\mathcal T\{J_{\mu\nu}(x)\bar J_{\alpha\beta}(0)\}|0\rangle,
\qquad \bar J_{\alpha\beta}=J_{\alpha\beta}^\dagger\gamma^0,
\label{eq:corr}
\end{align}
where $J_{\mu\nu}$ denotes the interpolating current of the heptaquark state, $\bar J_{\alpha\beta}$ is its Dirac adjoint, and $\mathcal{T}$ is the time-ordering operator.
The correlation function receives contributions from all physical states that couple to this current and carry the same baryon number, strangeness and isospin. Since the covariant current couples to states with different spins and both parities, the corresponding correlation function receives contributions from states with various spin and parity assignments. Its Lorentz decomposition provides the basis for identifying the contributions of states with different spins and parities and for constructing the corresponding QCDSRs.

To describe the hidden strangeness heptaquark with quark content $s^3q^2\bar{s}^2$, where $q=u,d$ denotes a light up or down quark and $s$ denotes the strange quark, a local $\Lambda\phi\phi$-type interpolating current is constructed from a general isosinglet $\Lambda$ baryonic current and two vector currents carrying the quantum numbers of the $\phi$ meson.
The general interpolating current for the $\Lambda$ baryon, which allows for mixing between different local three-quark structures, is given by~\cite{Ioffe:1981kw, Chung:1981cc}
\allowdisplaybreaks
\begin{align}
	\eta_\Lambda(x)=\frac{2}{\sqrt6}\,\epsilon^{abc}\sum_{\ell=1}^{2}\Big[2\big(u^{aT}CA_1^\ell d^b\big)A_2^\ell s^c+\big(u^{aT}CA_1^\ell s^b\big)A_2^\ell d^c-\big(d^{aT}CA_1^\ell s^b\big)A_2^\ell u^c\Big],
	\label{eq:etaL}
\end{align}
where,
\allowdisplaybreaks
\begin{align}
A_1^1=\mathbb{1},\qquad A_1^2=A_2^1=\gamma_5,\qquad A_2^2=\beta\ \mathbb{1}.
\end{align}
Here, $C$ denotes the charge conjugation matrix, $\epsilon^{abc}$ is the totally antisymmetric Levi-Civita tensor in color space, and $\mathbb{1}$ is the identity matrix in Dirac space. The indices $a,b,c$ are color indices, and $\beta$ is a dimensionless mixing parameter.
The two Dirac structures entering this current correspond to pseudoscalar ($\ell=1$) and scalar ($\ell=2$) diquarks and allow their relative weight to be varied through $\beta$. In particular, setting $\beta=-1$ reproduces the Ioffe current.
The antisymmetric flavour combination under the interchange $u\leftrightarrow d$ ensures that $\eta_\Lambda$ has isospin $I=0$, as required for the $\Lambda$ baryon.

The $\phi$ meson is described by the strange-quark vector current $\bar{s}\gamma_\mu s$, which has the quantum numbers $J^{PC}=1^{--}$~\cite{Shifman:1978by}. Following the construction of molecular-type currents as products of colour-singlet baryon and meson currents at the same point~\cite{Duan:2024uuf, Azizi:2023tmw}, the heptaquark interpolating current is built as the product of the $\Lambda$ baryonic current and two identical $\phi$-meson currents:
\allowdisplaybreaks
\begin{align}
	J_{\mu\nu}(x)=\eta_\Lambda(x)\,
	\big[\bar{s}^e(x)\gamma_\mu s^e(x)\big]
	\big[\bar{s}^f(x)\gamma_\nu s^f(x)\big],
	\label{eq:J}
\end{align}
where $e$ and $f$ are colour indices. 
Note that all fields are evaluated at the same spacetime point $x$, and that the three clusters, consisting of the baryon and the two $\bar s s$ pairs, are separately colour singlets. Thus, the current has a local molecular-like colour structure, distinguishing it from diquark-based currents and currents constructed from spatially separated clusters.

This local seven-quark current has the flavour content
\allowdisplaybreaks
\begin{align}
\frac{1}{\sqrt{2}}(ud-du)\,sss\,\bar{s}\bar{s},
\end{align}
baryon number $B=1$, strangeness $S=-1$, and isospin $I=0$. Since the two vector currents are identical bosonic colour-singlet bilinears, which commute at the same point, the current is symmetric under the interchange of its Lorentz indices, $J_{\mu\nu}=J_{\nu\mu}$. Under parity, $s(x)\to\gamma^0 s(\tilde x)$ with $\tilde x=(x^0,-\vec x)$, so that $\bar s\gamma_\mu s\,(x)\to\bar s\gamma^\mu s\,(\tilde x)$, while both terms of $\eta_\Lambda$ transform as $\eta_\Lambda(x)\to\gamma^0\eta_\Lambda(\tilde x)$. Hence $J_{\mu\nu}(x)\to\gamma^0J^{\mu\nu}(\tilde x)$, i.e.\ the current has positive intrinsic parity.

The choice of two identical vector currents is also consistent with the Bose symmetry of the two $\phi$ mesons. 
In a nonrelativistic $S$-wave picture, the combined spin of the $\phi\phi$ pair, denoted $j_{\phi\phi}$, can take the values $j_{\phi\phi}=0$ and $2$. Coupling these to the spin-$1/2$ of the $\Lambda$ gives total spin $J=1/2$ (from $j_{\phi\phi}=0$) and $J=3/2,\,5/2$ (from $j_{\phi\phi}=2$).
In particular, the $J=5/2$ channel corresponds to the maximum total spin of the $\Lambda\phi\phi$ system in this configuration. The symmetric rank-two Lorentz structure of $J_{\mu\nu}$ is therefore suitable for investigating this channel. However, the covariant current is not restricted to a single spin: it also couples to states with $J=1/2$ and $3/2$, so the spin-$5/2$ contribution must be isolated through an appropriate choice of Lorentz structures in the correlation function.

\subsection{Physical side}\label{subsec: Physical side}
The physical representation of the correlation function is obtained by inserting a complete set of hadronic states carrying the same baryon number, strangeness and isospin as the interpolating current. Since the current has no definite spin or parity, these include states of spin $1/2$, $3/2$ and $5/2$ and of both parities. The lowest-lying spin-$5/2$ states are written explicitly,
\allowdisplaybreaks
\begin{align}
	\mathbb{1}=|0\rangle\langle 0|
	&+\sum_r\int\frac{d^3\boldsymbol{k}}{(2\pi)^3\,2E_k}
	|H^+(k,r)\rangle\langle H^+(k,r)|
	+\sum_r\int\frac{d^3\boldsymbol{k}}{(2\pi)^3\,2E_k}
	|H^-(k,r)\rangle\langle H^-(k,r)|
	+\text{higher states},
	\label{eq:completeness}
\end{align}
where $H^+(k,r)$ and $H^-(k,r)$ denote the spin-$5/2$ heptaquark states with positive and negative parities, respectively, four-momentum $k=(E_k,\boldsymbol{k})$ and $E_k=\sqrt{\boldsymbol{k}^2+m_\pm^2}$. Their masses are $m_+$ and $m_-$, and $r$ is the spin projection, which takes the six values $r=-5/2,\ldots,5/2$. The term ``higher states'' accounts for the spin-$1/2$ and $3/2$ states, the excited states and the continuum.

By inserting the complete set of hadronic states given in Eq.~\eqref{eq:completeness} into the correlation function defined in Eq.~\eqref{eq:corr} and integrating over the space-time coordinate $x$, the contributions of the lowest-lying spin-$5/2$ states are separated from those of higher states. In this procedure, the following relation is used, with $m_H=m_\pm$:
\allowdisplaybreaks
\begin{align}
	&i\int d^4x\,e^{ip\cdot x}
	\int\frac{d^3\boldsymbol{k}}{(2\pi)^3\,2E_k}
	\left[
	\theta(x^0)e^{-ik\cdot x}
	+\theta(-x^0)e^{ik\cdot x}
	\right]
	=\frac{1}{m_H^2-p^2-i\epsilon}.
	\label{eq:pole_relation}
\end{align}
Numerators are evaluated on shell, $k\to p$; the resulting differences are polynomial in $p$ and have no discontinuity, so they vanish after the Borel transformation.
Applying this relation to the positive- and negative-parity ground states, the hadronic representation of the correlation function is obtained as
\allowdisplaybreaks
\begin{align}
\Pi_{\mu\nu\alpha\beta}^{\mathrm{Had}}(p)=&
\sum_r\frac{\langle 0|J_{\mu\nu}(0)|H^+(p,r)\rangle\langle H^+(p,r)|\bar{J}_{\alpha\beta}(0)|0\rangle}{m_+^2-p^2}
+\sum_r\frac{\langle 0|J_{\mu\nu}(0)|H^-(p,r)\rangle\langle H^-(p,r)|\bar{J}_{\alpha\beta}(0)|0\rangle}{m_-^2-p^2}+\cdots.
\label{eq:hadronic_corr}
\end{align}
where the ``$\cdots$'' represents the contributions of higher excited states, the continuum, and the states of spin $1/2$ and $3/2$.
The interpolating current $J_{\mu\nu}(0)$ couples to both positive- and negative-parity spin-$5/2$ heptaquark states. The corresponding vacuum-to-hadron matrix elements are parametrized differently for the two parities, with an additional $\gamma_5$ matrix appearing in the coupling to the negative-parity state:
\allowdisplaybreaks
\begin{align}
\langle0|J_{\mu\nu}(0)|H^+(p,r)\rangle=\lambda_+\,u_{\mu\nu}(p,r),\qquad
\langle0|J_{\mu\nu}(0)|H^-(p,r)\rangle=\lambda_-\,\gamma_5\,u_{\mu\nu}(p,r),
\label{eq:residues}
\end{align}
where $\lambda_\pm$ are the residues associated with the positive- and negative-parity states, respectively, and $u_{\mu\nu}(p,r)$ is the spin-$5/2$ Rarita--Schwinger spinor~\cite{Rarita:1941mf}. It is symmetric in its Lorentz indices and satisfies the constraints
\allowdisplaybreaks
\begin{align}
	\gamma^\mu u_{\mu\nu}(p,r)&=0,\qquad
	p^\mu u_{\mu\nu}(p,r)=0,\qquad
	g^{\mu\nu}u_{\mu\nu}(p,r)=0.
\end{align}
The polarization sum is given by~\cite{Wang:2017zjw}
\allowdisplaybreaks
\begin{align}
	\sum_r u_{\mu\nu}(p,r)\bar{u}_{\alpha\beta}(p,r)
	&=(\slashed{p}+m)\mathcal{P}_{\mu\nu\alpha\beta}(p;m),
	\label{eq:spinsum}
\end{align}
where
\allowdisplaybreaks
\begin{align}
	\mathcal{P}_{\mu\nu\alpha\beta}(p;m)
	={}&\frac{1}{2}
	\left(
	\widetilde{g}_{\mu\alpha}\widetilde{g}_{\nu\beta}
	+\widetilde{g}_{\mu\beta}\widetilde{g}_{\nu\alpha}
	\right)
	-\frac{1}{5}\widetilde{g}_{\mu\nu}\widetilde{g}_{\alpha\beta}
	-\frac{1}{10}\Big(
	\widetilde{\gamma}_{\mu}\widetilde{\gamma}_{\alpha}
	\widetilde{g}_{\nu\beta}
	+\widetilde{\gamma}_{\mu}\widetilde{\gamma}_{\beta}
	\widetilde{g}_{\nu\alpha}
	+\widetilde{\gamma}_{\nu}\widetilde{\gamma}_{\alpha}
	\widetilde{g}_{\mu\beta}
	+\widetilde{\gamma}_{\nu}\widetilde{\gamma}_{\beta}
	\widetilde{g}_{\mu\alpha}
	\Big),
	\label{eq:projector}
\end{align}
with
\allowdisplaybreaks
\begin{align}
	\widetilde{g}_{\mu\nu}
	=g_{\mu\nu}-\frac{p_\mu p_\nu}{m^2},
	\qquad
	\widetilde{\gamma}_{\mu}
	=\gamma_\mu-\frac{p_\mu}{m^2}\slashed{p},
	\label{eq: gs}
\end{align}
where the on-shell condition $p^2=m^2$ is understood.
Substituting Eqs.~\eqref{eq:residues} and~\eqref{eq:spinsum} into Eq.~\eqref{eq:hadronic_corr} requires the corresponding conjugate matrix elements. Using the relation $\bar J=J^\dagger\gamma^0$, these matrix elements are obtained as
\begin{align}
	\langle H^+(p,r)|\bar J_{\alpha\beta}(0)|0\rangle
	&=\lambda_+\,\bar u_{\alpha\beta}(p,r),
	\nonumber\\
	\langle H^-(p,r)|\bar J_{\alpha\beta}(0)|0\rangle
	&=-\lambda_-\,\bar u_{\alpha\beta}(p,r)\gamma_5.
\end{align}
For the negative-parity state, the projector $\mathcal{P}_{\mu\nu\alpha\beta}$ commutes with $\gamma_5$, since it contains only scalar terms and products of an even number of gamma matrices. Consequently,
\begin{align}
\gamma_5(\slashed p+m_-)\mathcal{P}_{\mu\nu\alpha\beta}(p;m_-)\gamma_5=(-\slashed p+m_-)\mathcal{P}_{\mu\nu\alpha\beta}(p;m_-).
\label{eq: gammaP}
\end{align}
Thus, the hadronic representation of the correlation function takes the form
\allowdisplaybreaks
\begin{align}
\Pi^{\mathrm{Had}}_{\mu\nu\alpha\beta}(p)=\frac{\lambda_+^2(\slashed p+m_+)}{m_+^2-p^2}
\mathcal{P}_{\mu\nu\alpha\beta}(p;m_+)+\frac{\lambda_-^2(\slashed p-m_-)}{m_-^2-p^2}
\mathcal{P}_{\mu\nu\alpha\beta}(p;m_-)+\cdots .
\label{eq:hadronic_full}
\end{align}
It should be noted that the interpolating current $J_{\mu\nu}$ is expected to couple to spin-$5/2$ heptaquark states. However, due to its Lorentz structure, it can also have nonzero overlaps with spin-$3/2$ and spin-$1/2$ states.
These overlaps give rise to unwanted contributions to the correlation function, which must be excluded when extracting the spin-$5/2$ spectral functions.

The unwanted lower spin contributions can be excluded by selecting appropriate Lorentz structures in the correlation function. 
To this end, the Lorentz and Dirac structures are organized in an ordered basis in which the gamma matrices appear in the sequence $\gamma_\mu, \gamma_\nu, \slashed p, \gamma_\alpha$, and $\gamma_\beta$. Products of these matrices are kept in this order and are multiplied by the relevant metric tensors and momentum components, without antisymmetrization. With this convention, the gamma matrices carrying the indices $\mu,\nu$, associated with the vertex $\langle0|J_{\mu\nu}|H\rangle$, are placed to the left of the numerator $(\slashed p\pm m)$, whereas those carrying the indices $\alpha,\beta$, associated with $\langle H|\bar J_{\alpha\beta}|0\rangle$, are placed to its right.

The most general on-shell vertices of the lower spin states, subject to symmetry under $\mu\leftrightarrow\nu$ and up to terms reducible by the Dirac equation, can be expressed in terms of the following structures:
\allowdisplaybreaks
\begin{align}
	&\mathrm{spin}\ \frac32:\quad
	\gamma_\mu u_\nu+\gamma_\nu u_\mu,\quad
	p_\mu u_\nu+p_\nu u_\mu,
	\nonumber\\[3pt]
	&\mathrm{spin}\ \frac12: \quad g_{\mu\nu}u,~~
	p_\mu p_\nu u,~~
	(p_\mu\gamma_\nu+p_\nu\gamma_\mu)u,
	\label{spin}
\end{align}
where $u_\mu$ and $u$ denote the corresponding spin-$3/2$ and spin-$1/2$ spinors, respectively. For negative-parity states, the corresponding vertices contain an additional $\gamma_5$.
The separation of the spin-$5/2$ contribution from those of lower spin states follows from three properties.
\begin{itemize}
\item 
The spin sums connect the Lorentz indices of the left and right vertices through the explicit transverse metric tensors $\tilde g_{\rho\sigma}$. The spin-$3/2$ spin sum contains only one such tensor, while the spin-$1/2$ spin sum contains none. Consequently, at most one of the cross-index pairs $(\mu\alpha)$, $(\mu\beta)$, $(\nu\alpha)$, and $(\nu\beta)$ can be connected by a metric tensor. The other indices remain associated with gamma matrices, momenta, or the tensors $g_{\mu\nu}$ and $g_{\alpha\beta}$.
\item 
Rewriting the Dirac products in the prescribed ordered basis requires the following anticommutations and reorderings: (a) anticommuting $\slashed p$ with gamma matrices carrying the indices $\mu,\nu$ and standing to its right; (b) reordering gamma matrices carrying the indices $\mu,\nu$ among themselves; (c) reordering gamma matrices carrying the indices $\alpha,\beta$ among themselves; and (d) anticommuting $\slashed p$ with gamma matrices carrying the indices $\alpha,\beta$. These operations generate only terms involving $p_\mu$, $p_\nu$, $p_\alpha$, $p_\beta$, $g_{\mu\nu}$, and $g_{\alpha\beta}$. In particular, gamma matrices carrying indices from the two different pairs are never interchanged. Consequently, no cross-index metric tensors $g_{\mu\alpha}$, $g_{\mu\beta}$, $g_{\nu\alpha}$, or $g_{\nu\beta}$ are generated during the reordering. For example,
\begin{align}
	(\slashed p+m)\gamma_\mu\gamma_\alpha
	=-\gamma_\mu\slashed p\gamma_\alpha
	+2p_\mu\gamma_\alpha
	+m\gamma_\mu\gamma_\alpha.
\end{align}
\item 
 The correlation function is symmetric under $\mu\leftrightarrow\nu$ and $\alpha\leftrightarrow\beta$, so that $\gamma_\mu\gamma_\nu$ and $\gamma_\alpha\gamma_\beta$ reduce to $g_{\mu\nu}$ and $g_{\alpha\beta}$. Accordingly, the totally antisymmetric product of five gamma matrices, which vanishes in four dimensions, does not enter the ordered structures considered here.
\end{itemize}
These properties ensure that the spin-$3/2$ and spin-$1/2$ states do not contribute to the two structures in which all four Lorentz indices are carried by cross-index metric tensors. 
The details of this spin-$5/2$ separation are presented in Appendix~\ref{app:spin52}.
The correlation function can therefore be decomposed as
\allowdisplaybreaks
\begin{align}
	\Pi^{\mathrm{Had}}_{\mu\nu\alpha\beta}(p)=\Pi_1^{\mathrm{Had}}(p^2)\,\big(g_{\mu\alpha}g_{\nu\beta}+g_{\mu\beta}g_{\nu\alpha}\big)\slashed p+\Pi_2^{\mathrm{Had}}(p^2)\,\big(g_{\mu\alpha}g_{\nu\beta}+g_{\mu\beta}g_{\nu\alpha}\big)\mathbb 1+\cdots,
	\label{eq:structures}
\end{align}
where the ``$\cdots$'' denotes the remaining Lorentz and Dirac structures. In the spin-$5/2$ contribution, only the first term of the projector $\mathcal P_{\mu\nu\alpha\beta}$ contributes to these two structures, with an overall coefficient $1/2$. This follows from replacing $\tilde g_{\rho\sigma}$ by $g_{\rho\sigma}$ in the terms relevant to the selected structures; the remaining terms of the projector generate structures involving $p_\mu$, $p_\alpha$, $g_{\mu\nu}$, $g_{\alpha\beta}$, or gamma matrices carrying the Lorentz indices. The coefficients of the two structures in Eq.~\eqref{eq:structures} are
\allowdisplaybreaks
\begin{align}
	\Pi_1^{\mathrm{Had}}(p^2)=\frac{\lambda_+^2}{2(m_+^2-p^2)}+\frac{\lambda_-^2}{2(m_-^2-p^2)}+\cdots,\qquad
	\Pi_2^{\mathrm{Had}}(p^2)=\frac{\lambda_+^2m_+}{2(m_+^2-p^2)}-\frac{\lambda_-^2m_-}{2(m_-^2-p^2)}+\cdots .
	\label{eq:Pi12had}
\end{align}
The opposite signs of the positive- and negative-parity contributions in $\Pi_2^{\mathrm{Had}}$, in contrast to their same signs in $\Pi_1^{\mathrm{Had}}$, provide the basis for the parity projection discussed in Sec.~\ref{subsec:parity}, where the Borel transformation is applied after the projection.

It should be emphasized that this separation depends on the choice of basis. In a fully antisymmetrized basis, for example,
\begin{align}
	\gamma_\mu\slashed p\gamma_\alpha=\gamma_{[\mu}\slashed p\gamma_{\alpha]}+p_\mu\gamma_\alpha+p_\alpha\gamma_\mu-g_{\mu\alpha}\slashed p,
\end{align}
so that spin-$3/2$ contributions can enter the coefficient of $g_{\mu\alpha}g_{\nu\beta}\slashed p$.

\subsection{QCD side}\label{subsec: QCD side}
On the QCD side, the correlation function in Eq.~\eqref{eq:corr} is evaluated for large spacelike momenta, $-p^2\gg\Lambda_{\mathrm{QCD}}^2$, by means of the OPE. For this purpose, the heptaquark interpolating current of Eq.~\eqref{eq:J}, which contains the $\Lambda$ current of Eq.~\eqref{eq:etaL}, is substituted into the correlation function.
Applying Wick's theorem to the time-ordered product, the correlation function on the QCD side takes the form
\allowdisplaybreaks
\begin{align}
	\Pi_{\mu\nu\alpha\beta}^{\mathrm{QCD}}(p) =\frac23\ i
	\int d^4 x\ e^{ip\cdot x}\ \Pi_{\mu\nu\alpha\beta}(x),
	\label{eq: corr QCD}
\end{align}
where $\Pi_{\mu\nu\alpha\beta}(x)$ is expressed in terms of the light-quark propagators and Dirac gamma matrices, and the prefactor $2/3=(2/\sqrt6)^2$ originates from the normalization of $\eta_\Lambda$ and $\bar\eta_\Lambda$. 
Owing to the lengthy form of this expression, its explicit form is presented in Appendix~\ref{app:QCD}.

The expressions of $\mathcal P^{ij}(x)$ in terms of the light-quark propagators are given in Eqs.~\eqref{P11}--\eqref{P33} of Appendix~\ref{app:QCD}, together with the light-quark propagator of Eq.~\eqref{eq:prop}, the approximations used for the quark masses and condensates, and the treatment of the gluon fields. Substituting the propagator into Eq.~\eqref{Ps} and using Eq.~\eqref{eq: corr QCD}, the QCD correlation function is obtained as
\allowdisplaybreaks
\begin{align}
	\Pi_{\mu\nu\alpha\beta}^{\mathrm{QCD}}(p) =\frac23\ i
	\int d^4 x\ e^{ip\cdot x}\ \Big(\Pi^{\mathrm{pert}}_{\mu\nu\alpha\beta}(x)+\sum_{D=3}^{15}\Pi^{D}_{\mu\nu\alpha\beta}(x)+\cdots\Big),
	\label{eq: corr QCD1}
\end{align}
where $\Pi^{\mathrm{pert}}_{\mu\nu\alpha\beta}(x)$ denotes the perturbative contribution corresponding to $D=0$, including the terms proportional to $m_s$ without condensates, while
$\Pi^D_{\mu\nu\alpha\beta}(x)$ represents the contributions of vacuum condensates of dimensions $D=3,4,5,\dots,15$, where the powers of $m_s$ are not counted in $D$. The
ellipsis indicates contributions from operators of higher dimensions and from terms with five or more gluon insertions, which are not included in the present calculation. 
Since the explicit expressions for $\Pi^{\mathrm{pert}}_{\mu\nu\alpha\beta}(x)$ and $\Pi^{D}_{\mu\nu\alpha\beta}(x)$ are rather lengthy, they are not presented here.

The Dirac algebra is evaluated exactly in a Clifford algebra basis for all four $(\ell,\ell')$ channels entering the QCD correlation function in Eq.~\eqref{eq: corr QCD1} through Eq.~\eqref{Ps}.
The resulting expressions in coordinate space contain terms with different powers of $(x^2)^{-1}$, Dirac gamma matrix structures, and factors involving the components of the four-vector $x_\mu$. 
By dimensional counting, every term retained in coordinate space falls off at least as fast as $|x|^{-5}$, so that its Fourier transform contains a logarithm and no contact terms proportional to $\delta^4(p)$ or its derivatives arise.
To transform the correlation function from coordinate space to momentum space, the Fourier transformation of the terms involving $(x^2)^{-n}$ is performed. 
In addition, each factor of $x_\mu$ is replaced by a derivative with respect to the corresponding momentum component, according to $x_\mu\rightarrow \frac{\partial}{i\partial p^\mu}$. The resulting Fourier transformation relations are given by~\cite{Khodjamirian:2020btr, Bansal:2022hhz, Drukarev:2004fn},
\begin{align}
	&\int d^4x\frac{e^{ip\cdot x}}{(x^2)^n}
	=\frac{i\pi^22^{4-2n}}{\Gamma(n)\Gamma(n-1)}
	(-p^2)^{n-2}\ln(-p^2)+\mathrm{polynomial},
	\qquad n\ge2,
	\nonumber\\[3pt]
	&\int d^4x e^{ip\cdot x}
	\frac{x_\mu x_\nu\cdots}{(x^2)^n}
	=\left(\frac{\partial}{i\partial p^\mu}
	\frac{\partial}{i\partial p^\nu}\cdots\right)
	\int d^4x\frac{e^{ip\cdot x}}{(x^2)^n}=
	\frac{i\pi^22^{4-2n}}{\Gamma(n)\Gamma(n-1)}
	\left(\frac{\partial}{i\partial p^\mu}
	\frac{\partial}{i\partial p^\nu}\cdots\right)
	\left[(-p^2)^{n-2}\ln(-p^2)+\mathrm{polynomial}\right].
	\label{eq:FT}
\end{align}
It should be noted that the polynomial terms in $p$ are omitted, as they have no spectral discontinuity and vanish under the Borel transformation.

As on the physical side, the states of spin $1/2$ and $3/2$ contribute to other Lorentz structures. For a direct comparison of the two sides, the OPE result is therefore rewritten in the ordered basis introduced in Sec.~\ref{subsec: Physical side}, and only the two structures that receive contributions solely from spin-$5/2$ states are retained. Since the Clifford algebra naturally yields antisymmetrized products of gamma matrices, this rewriting is carried out using the exact identities
\begin{align}
	\gamma_{[\mu\alpha]}&=\gamma_\mu\gamma_\alpha-g_{\mu\alpha},
	\nonumber\\[3pt]
	\gamma_{[\mu}\slashed p\gamma_{\alpha]}&=
	\gamma_\mu\slashed p\gamma_\alpha
	-p_\mu\gamma_\alpha-p_\alpha\gamma_\mu
	+g_{\mu\alpha}\slashed p,
	\label{eq: gamma and p}
\end{align}
together with the corresponding relations for higher-order products.
Following these steps, the QCD side of the correlation function is expressed in terms of the invariant functions corresponding to the retained Lorentz structures as
\allowdisplaybreaks
\begin{align}
	\Pi^{\mathrm{QCD}}_{\mu\nu\alpha\beta}(p)=\Pi_1^{\mathrm{QCD}}(p^2)\big(g_{\mu\alpha}g_{\nu\beta}+g_{\mu\beta}g_{\nu\alpha}\big)\slashed p+\Pi_2^{\mathrm{QCD}}(p^2)\big(g_{\mu\alpha}g_{\nu\beta}+g_{\mu\beta}g_{\nu\alpha}\big)\mathbb 1+\cdots,
	\label{eq:OPE_structures}
\end{align}
where the decomposition is given in the same Lorentz basis as that used for the physical side in Eq.~\eqref{eq:structures}.

According to the dispersion relation, the invariant amplitudes corresponding to the coefficients of the retained Lorentz structures on the QCD side can be expressed in terms of the spectral densities as
\begin{align}
	\Pi_i^{\mathrm{QCD}}(p^2)=\int_{(5m_s)^2}^{\infty}ds\,\frac{\rho_i(s)}{s-p^2}+\text{(subtraction terms)},\qquad i=1,2,
\end{align}
where, since $\rho_i(s)$ grows as $s^8$, the integral is understood with subtractions that are polynomial in $p^2$ and vanish under the Borel transformation.
The continuum threshold $s_0$ enters only later, through the quark--hadron duality assumption in Sec.~\ref{subsec:parity}. The spectral densities $\rho_i(s)$ are obtained from the imaginary parts of the corresponding invariant amplitudes according to
\begin{align}
	\rho_i(s)=\frac{1}{\pi}\,\mathrm{Im}\,\Pi_i^{\mathrm{QCD}}(s+i\epsilon)
	=\sum_{a=0}^{8}c_{i,a}s^a,
	\qquad i=1,2,
\end{align}
where the upper limit $a=8$ corresponds to the highest power of $s$ obtained in the present OPE calculation. 
The coefficients $c_{i,a}$ depend on $\beta$, the strange-quark mass $m_s$, and the vacuum condensates. The explicit expressions for $\rho_1(s)$ and $\rho_2(s)$ are presented in Appendix~\ref{appA}.
In obtaining the spectral densities, the relation $\mathrm{Im}\ln(-s-i\epsilon)=-\pi$ is used, so that each term of the form $c\,(-p^2)^a\ln(-p^2)$ contributes $-c\,(-s)^a$ to $\rho_i(s)$.

The polynomial terms in $p^2$ have no imaginary part and vanish under the Borel transformation; hence, they do not contribute to the spectral densities. Within the adopted OPE truncation, every non-polynomial term has the form $(-p^2)^a\ln(-p^2)$ with integer $a\ge0$, so that $\rho_i(s)$ is a polynomial in $s$. Terms of any other form, such as $(-p^2)^{-k}$ with $k\ge1$, which would give contributions at $s=0$, would first arise
from operators of total mass dimension (including $m_s$) 18 in $\Pi_1^{\mathrm{QCD}}$ and 19 in $\Pi_2^{\mathrm{QCD}}$, and are therefore beyond the truncation considered here.
The lower integration limit, $(5m_s)^2$, corresponds to the
threshold associated with the five strange-quark lines. Since $(5m_s)^2\approx0.22~\mathrm{GeV}^2$ is tiny compared with the continuum threshold and the spectral densities grow rapidly with $s$, the numerical effect of this lower limit
is negligible.

\subsection{Parity projected sum rules}\label{subsec:parity}
The invariant amplitudes $\Pi_1(p^2)$ and $\Pi_2(p^2)$ obtained from the two Lorentz structures retained in the correlation function contain contributions from both positive- and negative-parity states. To separate these contributions, the correlation function is considered in the rest frame, where the external momentum is $p=(p_0,\vec{0})$. In this frame, the two retained structures combine into
\allowdisplaybreaks
\begin{align}
	\Pi(p_0)=\gamma^0 p_0\Pi_1(p_0^2)+\Pi_2(p_0^2).
	\label{eq:restframe}
\end{align}
The positive- and negative-energy projection operators are defined as~\cite{Ohtani:2012ps}
\allowdisplaybreaks
\begin{align}
	P_\pm=\frac{1}{2}(1\pm\gamma^0),
	\label{eq:projectors}
\end{align}
and satisfy $P_\pm^2=P_\pm$, $P_+P_-=0$, and $P_++P_-=1$. Applying these operators to Eq.~\eqref{eq:restframe} gives
\begin{align}
	P_+\Pi(p_0)&=\big[p_0\Pi_1(p_0^2)+\Pi_2(p_0^2)\big]P_+,
	\nonumber\\
	P_-\Pi(p_0)&=-\big[p_0\Pi_1(p_0^2)-\Pi_2(p_0^2)\big]P_-.
\end{align}
Accordingly, the two projected invariant amplitudes are defined as~\cite{Jido:1996ia, Ohtani:2012ps}
\begin{equation}
	\Pi_\pm(p_0)=p_0\Pi_1(p_0^2)\pm\Pi_2(p_0^2).
	\label{eq:Pipm}
\end{equation}
The separation of the two parities can be seen explicitly from the pole contributions in the physical representation. For a state of positive parity, the numerator of the pole term, $\gamma^0p_0+m_+$, evaluated at the pole $p_0=m_+$ becomes $\gamma^0m_++m_+$, whereas for a state of negative parity the numerator $\gamma^0p_0-m_-$ evaluated at $p_0=m_-$ becomes $\gamma^0m_--m_-$.
The action of the projection operators on these structures is
\begin{align}
	P_+(\gamma^0m_++m_+)&=2m_+P_+,
	&
	P_-(\gamma^0m_++m_+)&=0,
	\nonumber\\
	P_+(\gamma^0m_--m_-)&=0,
	&
	P_-(\gamma^0m_--m_-)&=-2m_-P_-.
	\label{eq:parityprojection}
\end{align}
Thus, for $p_0>0$, the positive-parity pole contributes only to $\Pi_+(p_0)$, while the negative-parity pole contributes only to $\Pi_-(p_0)$. 
The opposite-parity state contributes to each projected amplitude only through terms that are regular at $p_0>0$ and therefore have no spectral density.

To express the projected sum rules in terms of spectral densities, the variable $s=p_0^2$ is introduced. Using $\Pi_i(p_0^2)=\int ds\,\rho_i(s)/(s-p_0^2)$ together with
\begin{equation}
	\frac{p_0}{s-p_0^2}=\frac12\Big[\frac{1}{\sqrt s-p_0}-\frac{1}{\sqrt s+p_0}\Big],\qquad
	\frac{1}{s-p_0^2}=\frac{1}{2\sqrt s}\Big[\frac{1}{\sqrt s-p_0}+\frac{1}{\sqrt s+p_0}\Big],
\end{equation}
the projected amplitudes can be written as
\begin{equation}
	\Pi_\pm(p_0)=\frac12\int ds\,\frac{\rho_\pm(s)}{\sqrt s-p_0}-\frac12\int ds\,\frac{\rho_\mp(s)}{\sqrt s+p_0},
	\qquad
	\rho_\pm(s)=\rho_1(s)\pm\frac{\rho_2(s)}{\sqrt{s}} ,
	\label{eq:rhopm}
\end{equation}
where $\rho_1(s)$ and $\rho_2(s)$ are the spectral densities corresponding to the invariant amplitudes $\Pi_1(p^2)$ and $\Pi_2(p^2)$, respectively. For $p_0>0$ the second term is regular, so that the singular part of $\Pi_\pm$ is determined by $\rho_\pm(s)$.
From Eq.~\eqref{eq:Pi12had}, the physical spectral densities of the two invariant amplitudes are
\begin{align}
	\rho_1^{\mathrm{phys}}(s)&=\frac{\lambda_+^2}{2}\,\delta(s-m_+^2)+\frac{\lambda_-^2}{2}\,\delta(s-m_-^2)+\cdots,\nonumber\\
	\rho_2^{\mathrm{phys}}(s)&=\frac{\lambda_+^2m_+}{2}\,\delta(s-m_+^2)-\frac{\lambda_-^2m_-}{2}\,\delta(s-m_-^2)+\cdots,
\end{align}
so that, inserting them into Eq.~\eqref{eq:rhopm},
\begin{equation}
	\rho_\pm^{\mathrm{phys}}(s)=\frac{\lambda_+^2}{2}\Big(1\pm\frac{m_+}{\sqrt s}\Big)\delta(s-m_+^2)+\frac{\lambda_-^2}{2}\Big(1\mp\frac{m_-}{\sqrt s}\Big)\delta(s-m_-^2)+\cdots .
\end{equation}
Since $\sqrt s=m_\pm$ at the respective poles, the coefficients of the two poles are $\lambda_+^2$ and $0$ for the upper sign and $0$ and $\lambda_-^2$ for the lower sign, so that
\begin{equation}
	\rho_\pm^{\mathrm{phys}}(s)
	=\lambda_\pm^2\,\delta(s-m_\pm^2)+\cdots.
	\label{eq:rhopmphys}
\end{equation}
Here, the ellipsis denotes contributions from higher excited states and the continuum, and the contributions of the opposite-parity poles cancel exactly in each projected spectral density.

The QCD spectral densities $\rho_\pm(s)$ are obtained by applying the same combinations as in Eq.~\eqref{eq:rhopm} to the OPE spectral densities $\rho_{1,2}(s)$. We assume quark--hadron duality for each projected channel: the contributions of the excited states and the continuum to $\rho_\pm^{\mathrm{phys}}(s)$ are taken to be equal to the QCD spectral density $\rho_\pm(s)$ above the continuum threshold $s_0$. The Borel transformation with respect to $p^2$ acts on a spectral integral as~\cite{Araki:2014qya},
\begin{equation}
	\mathcal{B}_{M^2}\left[\frac{1}{m^2-p^2}\right]=e^{-m^2/M^2}
	\quad\Longrightarrow\quad
	\mathcal{B}_{M^2}\left[\int ds\,\frac{\rho(s)}{s-p^2}\right]=\int ds\,\rho(s)\,e^{-s/M^2},
	\label{eq:Borel}
\end{equation}
so that the Borel-transformed physical side of each channel is $\lambda_\pm^2e^{-m_\pm^2/M^2}$ plus the continuum, while the QCD side is the integral of $\rho_\pm(s)e^{-s/M^2}$ from $(5m_s)^2$ to infinity. Equating the two sides and subtracting the continuum contribution, which by duality equals the QCD integral above $s_0$,
\begin{equation}
	\lambda_\pm^2e^{-m_\pm^2/M^2}+\int_{s_0}^{\infty}ds\,\rho_\pm(s)\,e^{-s/M^2}=\int_{(5m_s)^2}^{\infty}ds\,\rho_\pm(s)\,e^{-s/M^2},
\end{equation}
we obtain the parity projected sum rules
\begin{equation}
	\lambda_\pm^2 e^{-m_\pm^2/M^2}
	=\Pi_\pm^{\mathrm B}(M^2,s_0)
	\equiv\int_{(5m_s)^2}^{s_0}ds\,
	\rho_\pm(s)e^{-s/M^2},
	\label{eq:sr}
\end{equation}
where $M^2$ is the Borel parameter and $s_0$ is the continuum threshold. The two parity channels are therefore described by independent sum rules, each with its own $s_0$.

The masses of the positive- and negative-parity states are obtained by differentiating the logarithm of the corresponding sum rules with respect to $-1/M^2$, with $s_0$ held fixed. This gives
\begin{equation}
	m_\pm^2=
	\frac{\displaystyle\int_{(5m_s)^2}^{s_0}ds\,
		s\,\rho_\pm(s)e^{-s/M^2}}
	{\displaystyle\int_{(5m_s)^2}^{s_0}ds\,
		\rho_\pm(s)e^{-s/M^2}}.
	\label{eq:mass}
\end{equation}
Once the masses are determined, the corresponding pole residues are extracted from Eq.~\eqref{eq:sr} as
\begin{equation}
	\lambda_\pm^2
	=e^{m_\pm^2/M^2}\Pi_\pm^{\mathrm B}(M^2,s_0).
	\label{eq:residue}
\end{equation}
We note that the parity projected sum rules involve only the zeroth and first moments of $\rho_\pm(s)$, namely the integrals in Eqs.~\eqref{eq:sr} and~\eqref{eq:mass}. The alternative of eliminating one parity from the Borel-transformed sum rules of $\Pi_1$ and $\Pi_2$ taken separately requires derivatives of higher order with respect to $1/M^2$, which amplify the contributions of the continuum and of excited states. The projection avoids this at the price of assuming quark--hadron duality for each projected channel.

For the numerical evaluation, the spectral densities are expressed as polynomials in $s$, $\rho_i(s)=\sum_a c_{i,a}s^a$. Consequently, the integrals in Eqs.~\eqref{eq:sr} and \eqref{eq:mass} can be evaluated analytically in terms of incomplete gamma functions. In particular,
\begin{equation}
	\int_{(5m_s)^2}^{s_0}ds\,s^k e^{-s/M^2}
	=(M^2)^{k+1}
	\left[
	\gamma\left(k+1,\frac{s_0}{M^2}\right)
	-\gamma\left(k+1,\frac{(5m_s)^2}{M^2}\right)
	\right],
	\label{eq:gamma_integral}
\end{equation}
where $\gamma(a,x)$ is the lower incomplete gamma function, defined by
\begin{equation}
	\gamma(a,x)=\int_0^x dt\,t^{a-1}e^{-t}.
\end{equation}
For the terms originating from $\rho_1(s)$, the exponent $k$ is an integer, whereas the terms involving $\rho_2(s)/\sqrt{s}$ give half-integer values of $k$. The analytical results have been checked against direct numerical integration.

Since the positive- and negative-parity channels are isolated by independent sum rules, the corresponding Borel windows and continuum thresholds are examined separately. The mixing parameter $\beta$ is an auxiliary parameter of the interpolating current: the residues depend on it, whereas the physical masses should not. Its working region is therefore also determined separately for each parity, and the residual dependence of the results on $\beta$ within the adopted regions is included in the uncertainties. In each channel, the requirements of positivity of $\Pi_\pm^{\mathrm B}(M^2,s_0)$, pole dominance and OPE convergence are imposed.

\section{Numerical analysis}\label{sec3} 
In this section, the parity projected sum rules derived in the previous section are analyzed numerically to determine the masses and pole residues of the $J^P=5/2^\pm$ heptaquark states. The numerical analysis requires the QCD input parameters summarized in Table~\ref{tab:input}. The strange-quark mass is taken at the PDG central value $m_s^{\overline{\mathrm{MS}}}(2~\mathrm{GeV})=93.5$~MeV
\cite{ParticleDataGroup:2024cfk, ParticleDataGroup:2026mpi}, corresponding to the $\overline{\mathrm{MS}}$ scheme at a renormalization scale of $2$ GeV.
Varying it within its uncertainty ($\pm0.8$~MeV) shifts the extracted masses by about $1$~MeV, which is negligible and is not included in the error budget. The spectral integrals
are evaluated starting from the lower limit $(5m_s)^2=0.219~\mathrm{GeV}^2$, which corresponds to the threshold associated with the five strange-quark lines in the interpolating current.
\begin{table}[H]
	\centering
	\renewcommand{\arraystretch}{1.5}
	\setlength{\tabcolsep}{14pt}
	\caption{QCD input parameters used in the numerical analysis.}
	\label{tab:input}
	\begin{tabular}{llll}
		\toprule
		\toprule
		Parameter & Value & Unit & Ref.\\
		\midrule
		$m_s^{\overline{\mathrm{MS}}}(2\,\mathrm{GeV})$ & $93.5$ & MeV & \cite{ParticleDataGroup:2024cfk}\\[3pt]
		$m_u=m_d$ & $0$ & MeV & --\\[3pt]
		$\langle\bar qq\rangle$ & $-(0.24\pm0.01)^3$ & GeV$^3$ & \cite{Ioffe:2005ym}\\[3pt]
		$\langle\bar ss\rangle$ & $(0.8\pm0.1)\langle\bar qq\rangle$ & GeV$^3$ & \cite{Ioffe:2005ym}\\[3pt]
		$m_0^2$ & $(0.8\pm0.1)$ & GeV$^2$ & \cite{Belyaev:1982sa}\\[3pt]
		$\langle g_s^2G^2\rangle$ & $4\pi^2(0.012\pm0.004)$ & GeV$^4$ & \cite{Shifman:1978bx}\\[3pt]
		$\langle g_s^3G^3\rangle$ & $(0.57\pm0.29)\,\mathrm{GeV}^2
		\langle g_s^2G^2\rangle$ & GeV$^6$ & \cite{Narison:2010cg, Narison:2011xe}\\[3pt]
		$g_s^2$ & $4\pi\alpha_s$ & -- & \cite{ParticleDataGroup:2024cfk}\\[3pt]
		$\alpha_s(M_Z)$ & $0.118$ & -- & \cite{ParticleDataGroup:2024cfk}\\
		\bottomrule
		\bottomrule
	\end{tabular}
\end{table}
The strong coupling is fixed at $\alpha_s(M_Z)=0.118$, where $M_Z$ is the mass of the $Z$ boson. Since the OPE is evaluated at leading order in $\alpha_s$, no radiative corrections or
renormalization group evolution are included. Thus, this parameter is kept fixed at its reference value throughout the numerical analysis. For orientation, the terms proportional
to $g_s^2$ contribute about $1$--$2\%$ of $\Pi_\pm$ up to $D=8$ for $\alpha_s(M_Z)=0.118$, and about $4$--$9\%$ if $\alpha_s=0.3$--$0.5$ is used. 

The numerical analysis involves three auxiliary parameters: the Borel parameter $M^2$, the continuum threshold $s_0$ and the mixing parameter $\beta$. Their working regions are determined by the following criteria, which are applied at the central value of $s_0$ in each channel:
\begin{itemize}
\item \emph{Pole dominance:} The pole contribution,
\begin{align}
{\rm PC}=\frac{\Pi^{\mathrm B}_\pm(M^2,s_0)}{\Pi^{\mathrm B}_\pm(M^2,\infty)},
\end{align}
must be at least $30\%$ at the upper end $M^2_{\max}$ of the Borel window.
	
This lower bound is smaller than the values of about $40$--$50\%$ often adopted in QCDSR analyses of ordinary baryons. The relatively lower pole contribution in the present channels is related to the strong increase of the perturbative spectral density with $s$, which enhances the contribution from the high-energy region in the denominator of the PC ratio. Consequently, a finite continuum threshold leads to a smaller pole contribution than in channels with more slowly increasing spectral densities. Lower pole contributions have also been considered in QCDSR studies of multiquark states; for example, Duan et al. reported values as low as $5.9\%$ in some channels~\cite{Duan:2024uuf}.
\item \emph{OPE convergence:} At the lower end $M^2_{\min}$, the contribution of the highest dimensional term (dimension 15) and that of the sum of the three highest dimensional terms (dimensions 13, 14 and 15) must each be no larger than $5\%$ of $\Pi_\pm$. These conditions must remain satisfied throughout the region $M^2\geq M^2_{\min}$. 
The dimension $D$ of each term is determined by the total dimension of the vacuum condensates it contains, while the strange-quark mass $m_s$ is treated as a coefficient and is
not included in the dimension counting. In particular, the $m_s s^8$ term in $\rho_2$ is included in the perturbative ($D=0$) contribution.
	
\item \emph{Positivity:} The Borel-transformed sum rule must satisfy $\Pi_\pm^{\mathrm{B}}(M^2,s_0)>0$ throughout the Borel window.
	
\item \emph\emph{Mass stability:} The extracted mass $m_\pm$ should show weak dependence on $M^2$ and $\beta$ within the adopted windows. The dependence on $s_0$ cannot be removed (see
below) and is included in the uncertainties.
\end{itemize}
The interval of $s_0$ around the central value is not subject to the $30\%$ bound; it is used to estimate the uncertainties, and the pole contribution at its lower edge is correspondingly smaller (Table~\ref{tab:edges}).
The simultaneous fulfilment of these conditions is particularly restrictive for the present heptaquark channels. Since the perturbative spectral densities grow as $s^8$, the integrand $\rho_\pm(s)e^{-s/M^2}$ has its maximum at $s\simeq8M^2$, which is $23$--$27~\mathrm{GeV}^2$ for the $J^P=5/2^+$ channel and $20$--$26~\mathrm{GeV}^2$ for the $J^P=5/2^-$
channel in the Borel windows adopted below.
A sizeable pole contribution therefore requires $s_0$ above this region, or a small $M^2$. A small $M^2$ is excluded by the convergence criterion, because the high-dimensional condensate terms scale as inverse powers of $M^2$. Both requirements can thus be satisfied simultaneously only for relatively large values of $s_0$.

\begin{figure*}[!htb]
	\centering
	\includegraphics[width=0.894\textwidth]{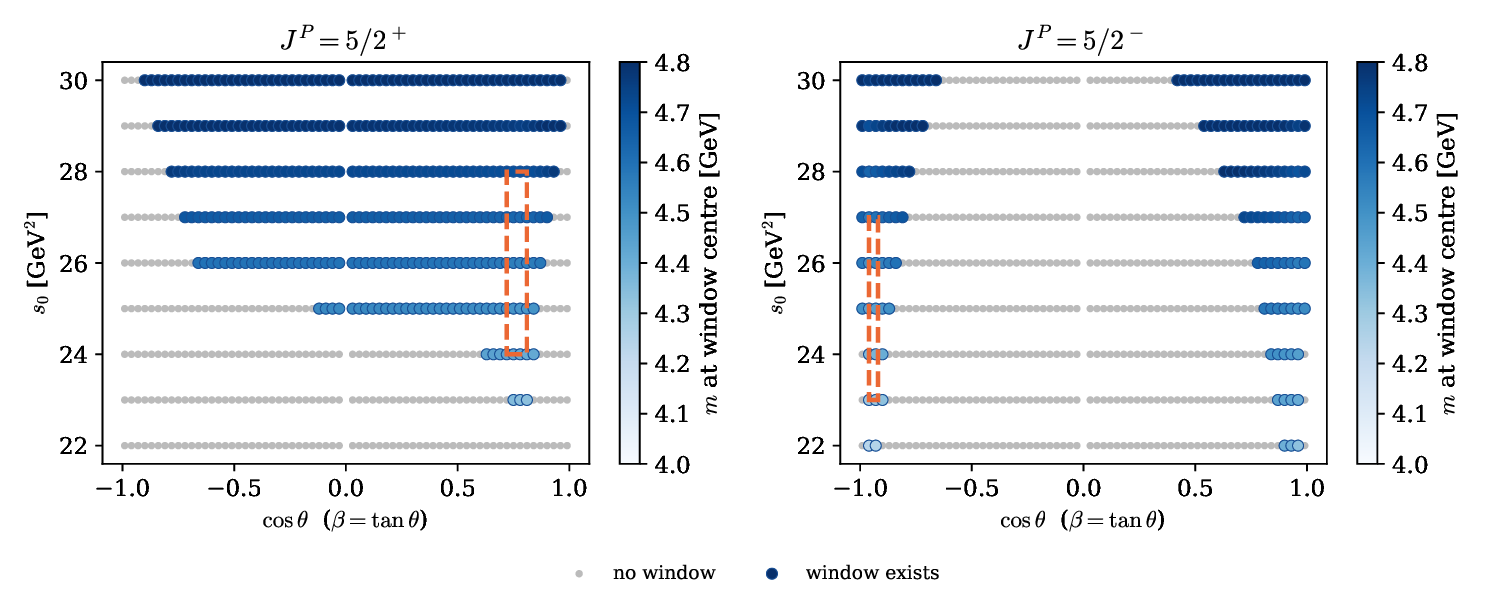}
	\caption{Allowed regions in the $(\cos\theta,s_0)$ plane for the
		$J^P=5/2^+$ (left) and $J^P=5/2^-$ (right) channels.
		Filled circles indicate parameter combinations for which a
		Borel window satisfying the pole-dominance, OPE-convergence
		and positivity criteria is obtained. The colour of each circle
		represents the mass extracted at the centre of the corresponding
		Borel window, whereas grey regions indicate the absence of an
		acceptable window. Dashed rectangles mark the working regions
		adopted for the numerical analysis. The scan is performed with
		steps $\Delta\cos\theta=0.03$, $\Delta s_0=1~\mathrm{GeV}^2$
		and $\Delta M^2=0.05~\mathrm{GeV}^2$.}
	\label{fig:map}
\end{figure*}

To identify the allowed regions, the mixing parameter is scanned over the full range $\beta\in(-\infty,\infty)$, using $\beta=\tan\theta$ and displaying the results in terms of $\cos\theta\in[-1,1]$. Here $\theta\in[0,\pi]$, so that $\cos\theta<0$ corresponds to $\beta<0$, and the regions $\cos\theta>0$ and $\cos\theta<0$ are related by
the transformation $\beta\to-\beta$, but the sum rules are not symmetric under this transformation. The point $\cos\theta=0$ corresponds to the limit $|\beta|\to\infty$. Figure~\ref{fig:map} presents the regions in the $(\cos\theta,s_0)$ plane for which a Borel window satisfying the first three criteria can be found. The colour scale indicates the mass extracted at the centre of each window.

As a first step, the continuum threshold is varied over $12\leq s_0\leq21$~GeV$^2$, covering, in particular, the reference value $(m_\Lambda+2m_\phi+0.5~\text{GeV})^2\approx13.4$~GeV$^2$.
No acceptable Borel window is found for the $5/2^+$ channel in this range. For the $5/2^-$ channel, only very narrow windows appear, starting at $s_0=20$~GeV$^2$ and in the vicinity of
$\cos\theta=\pm0.93$. This indicates that substantially larger continuum thresholds are needed to obtain working regions in both parity channels.

A more detailed examination of the scan at larger $s_0$ reveals different patterns for the two parities:
\begin{itemize}
\item \emph{$5/2^+$ channel:} The Borel windows first appear at the lowest values of $s_0$ for
$\cos\theta\approx0.72$--$0.81$. Away from this interval, the dimension-15 contribution becomes too large unless $s_0\gtrsim25$--$26$~GeV$^2$. Despite the variation of the working region with $\beta$, the extracted mass shows only a weak dependence on the mixing parameter, as will illustrated in the plots.
	
\item \emph{$5/2^-$ channel:} The first Borel windows appear around $\cos\theta\approx-0.96$ to $-0.92$, as well as in the corresponding positive-$\cos\theta$ region, $\cos\theta\approx0.90$--$0.96$. The negative-$\cos\theta$ region provides wider Borel windows and a weaker dependence of the extracted mass on $M^2$. It is therefore selected for the numerical analysis of this channel.
\end{itemize}

\begin{figure}[!htb]
	\centering
	\includegraphics[width=0.8\textwidth]{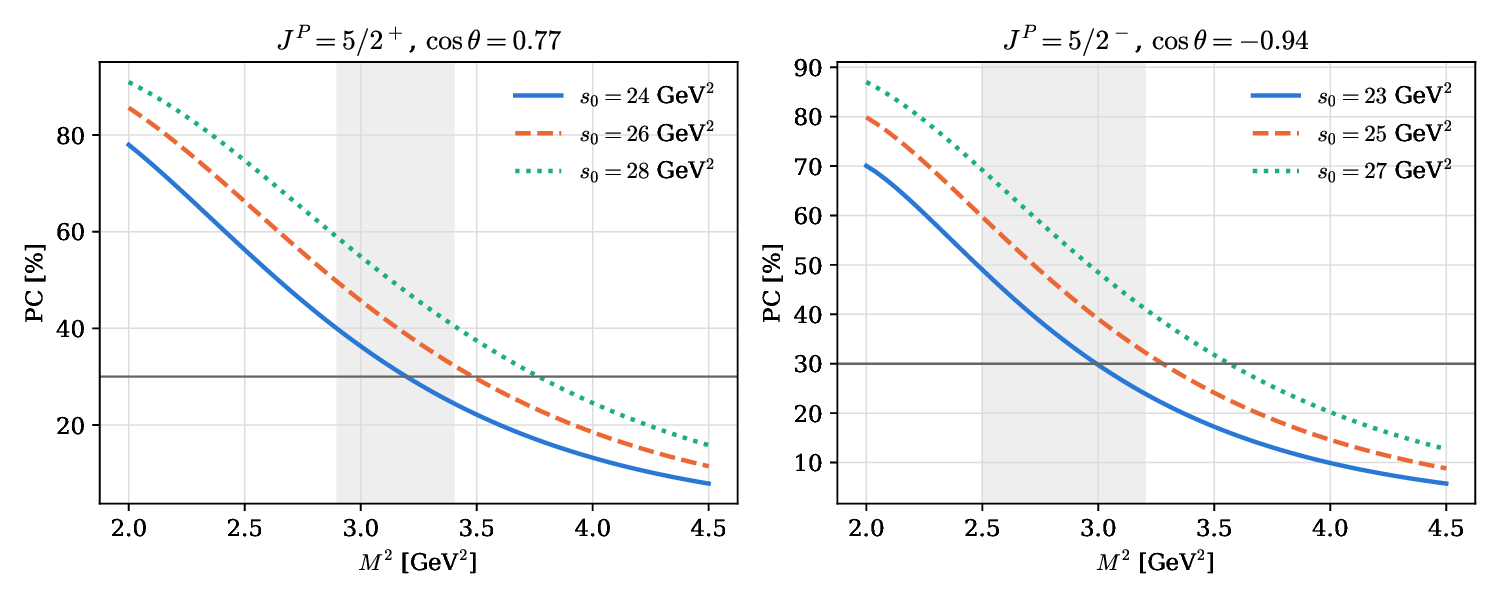}
	\caption{Pole contribution as a function of the Borel parameter $M^2$ for three values of the continuum threshold $s_0$, evaluated at the central value of $\beta$. The horizontal dashed line indicates the $30\%$ criterion, and the shaded region marks the adopted Borel window.}
	\label{fig:pc}
\end{figure}

\begin{figure}[!htb]
	\centering
	\includegraphics[width=0.8\textwidth]{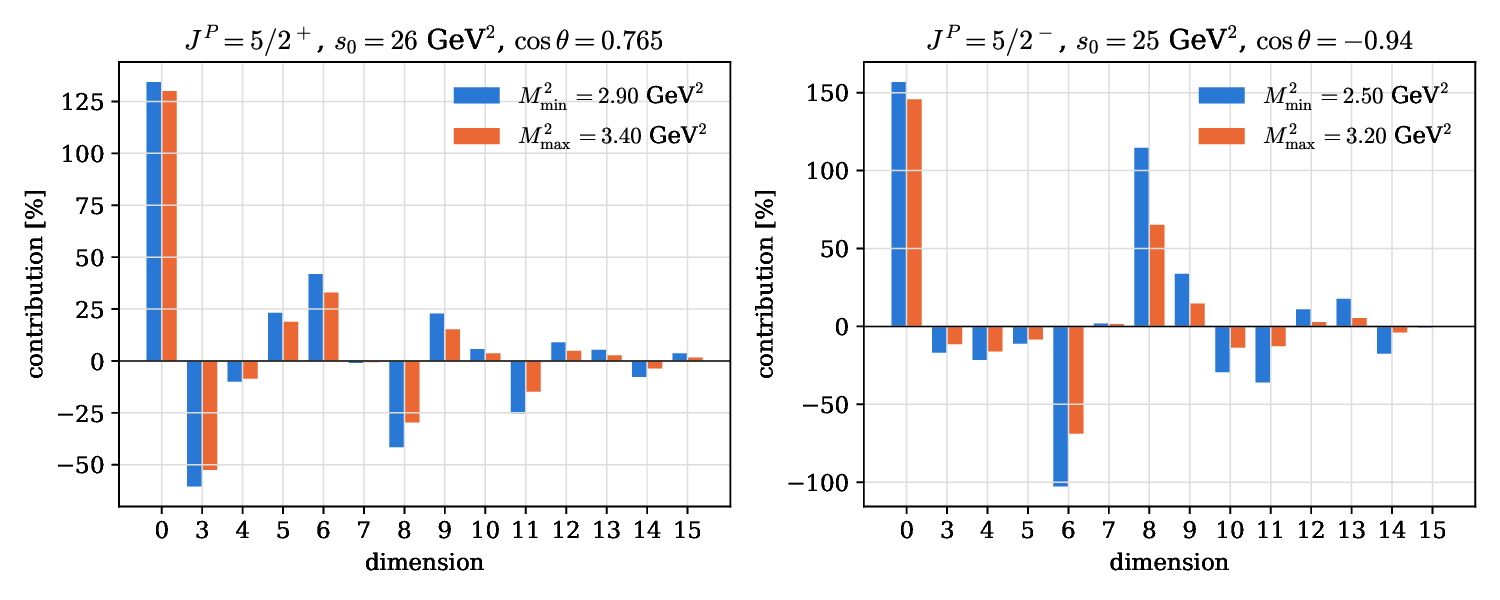}
	\caption{Relative contributions of the individual OPE dimensions to the parity projected sum rules $\Pi_\pm^\mathrm{B}$ at the lower and upper ends of the adopted Borel windows, evaluated at the central values of $s_0$ and $\beta$.}
	\label{fig:dims}
\end{figure}

\begin{figure}[!htb]
	\centering
	\includegraphics[width=0.8\textwidth]{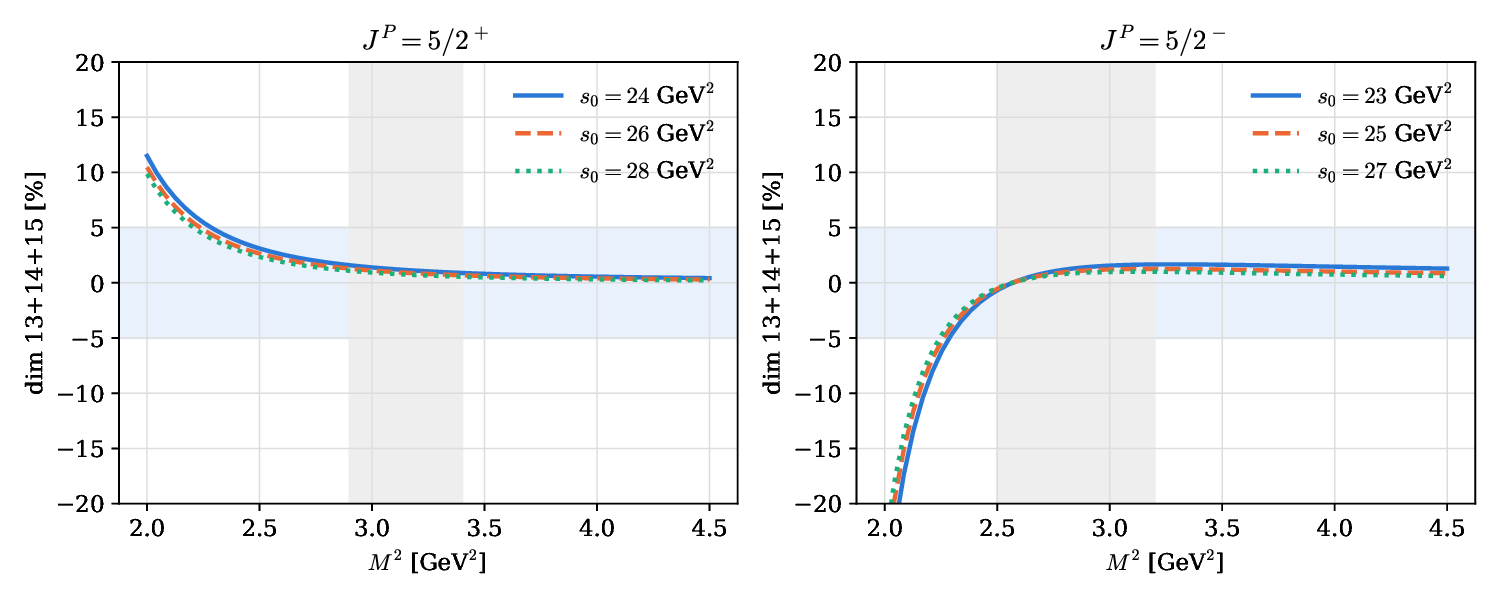}
	\caption{Combined relative contribution of the dimension-13, dimension-14 and dimension-15 OPE terms to the parity projected sum rules $\Pi_\pm^\mathrm{B}$, shown as a function of the Borel parameter $M^2$. The light-shaded band indicates the $\pm5\%$ limits, while the grey-shaded region marks the adopted Borel window.}
	\label{fig:conv}
\end{figure}

Based on these results, the working regions adopted for the two parity channels are summarized in Table~\ref{tab:windows}. The corresponding pole contributions and high-dimensional OPE
contributions at the boundaries of the Borel windows are listed in Table~\ref{tab:edges}. Their dependence on $M^2$ is also shown in Figs.~\ref{fig:pc}--\ref{fig:conv}. At the central values of $s_0$, the pole-dominance and OPE-convergence requirements are satisfied at their respective Borel-window boundaries, while the positivity condition holds throughout the windows. When $s_0$ is decreased to the lower boundary of its adopted interval, the pole contribution at $M^2_{\max}$ decreases to approximately $24$--$25\%$. At the upper boundary, it exceeds $35\%$. Thus, the central values provide a compromise between pole dominance and OPE convergence. Finally, at the central points of the working regions, the differences between the continuum thresholds and the extracted masses are
\begin{align}
	\sqrt{s_0}-m_+=0.54~\text{GeV},\qquad
	\sqrt{s_0}-m_-=0.55~\text{GeV},
\end{align}
These differences are an outcome of the analysis rather than an input: since the integrand $\rho_\pm(s)e^{-s/M^2}$ peaks at $s\simeq 8M^2$, close to $s_0$, the extracted mass follows $s_0$, $m\simeq\sqrt{s_0}-(0.5$--$0.6)$~GeV.

\begin{table}[H]
	\centering
	\renewcommand{\arraystretch}{1.5}
	\setlength{\tabcolsep}{14pt}
	\caption{Adopted working regions for the $J^P=5/2^\pm$ channels. The last column lists the corresponding central values of $\cos\theta$, $\beta$, $s_0$ and $M^2$.}
	\label{tab:windows}
	\begin{tabular}{lccccc}
		\toprule\toprule
		State & $\cos\theta$ & $\beta$ & $s_0$ [GeV$^2$] & $M^2$ [GeV$^2$] & central points\\\midrule
		$5/2^{+}$ & $[0.72,\,0.81]$ & $[0.72,\,0.96]$ & $24$--$28$ & $2.90$--$3.40$ & $0.765,\ 0.842,\ 26,\ 3.15$\\[3pt]
		$5/2^{-}$ & $[-0.96,\,-0.92]$ & $[-0.43,\,-0.29]$ & $23$--$27$ & $2.50$--$3.20$ & $-0.94,\ -0.363,\ 25,\ 2.85$\\
		\bottomrule \bottomrule
	\end{tabular}	
\end{table}
	The $s_0$ interval (central value $\pm2$~GeV$^2$) is a convention here. Fig.~\ref{fig:map}  shows that Borel windows already exist for $s_0\simeq22$--$23$~GeV$^2$, which would lower the
lower mass bound by approximately $0.1$~GeV.

\begin{table}[H]
	\centering
	\renewcommand{\arraystretch}{1.5}
	\setlength{\tabcolsep}{14pt}
	\caption{Pole contributions and relative contributions of the highest dimensional OPE terms and the perturbative term to the parity projected sum rules $\Pi_\pm^{\mathrm{B}}$, evaluated at the lower and upper boundaries of the Borel windows for the three adopted values of $s_0$ and the central value of $\beta$. All contributions are given in percent.}
	\label{tab:edges}
	\begin{tabular}{lcccccc}
		\toprule\toprule
		State & $M^2$ [GeV$^2$] & $s_0$ [GeV$^2$] & PC & dim 13+14+15 & dim 15 & dim 0 (pert.)\\\midrule
		$5/2^{+}$ & $2.90$ & $24$ & $40$ & $+1.6$ & $+4.5$ & $138$ \\[3pt]
		$5/2^{+}$ & $2.90$ & $26$ & $50$ & $+1.3$ & $+3.6$ & $134$ \\[3pt]
		$5/2^{+}$ & $2.90$ & $28$ & $59$ & $+1.1$ & $+3.0$ & $132$ \\[3pt]
		$5/2^{+}$ & $3.40$ & $24$ & $25$ & $+0.9$ & $+2.1$ & $133$ \\[3pt]
		$5/2^{+}$ & $3.40$ & $26$ & $32$ & $+0.7$ & $+1.6$ & $130$ \\[3pt]
		$5/2^{+}$ & $3.40$ & $28$ & $41$ & $+0.5$ & $+1.3$ & $127$ \\[3pt]
		\midrule\midrule
		$5/2^{-}$ & $2.50$ & $23$ & $49$ & $- 0.7$ & $- 0.9$ & $163$ \\[3pt]
		$5/2^{-}$ & $2.50$ & $25$ & $60$ & $- 0.5$ & $- 0.7$ & $157$ \\[3pt]
		$5/2^{-}$ & $2.50$ & $27$ & $69$ & $- 0.5$ & $- 0.6$ & $152$ \\[3pt]
		$5/2^{-}$ & $3.20$ & $23$ & $24$ & $+1.7$ & $- 0.2$ & $153$ \\[3pt]
		$5/2^{-}$ & $3.20$ & $25$ & $32$ & $+1.3$ & $- 0.1$ & $146$ \\[3pt]
		$5/2^{-}$ & $3.20$ & $27$ & $41$ & $+1.0$ & $- 0.1$ & $140$ \\[3pt]
		\bottomrule\bottomrule
	\end{tabular}
\end{table}
To examine the convergence of the OPE, the relative contributions of individual operator dimensions are evaluated at the lower end of the Borel window, $M^2=M^2_{\min}$, using the central values of $s_0$ and $\beta$. The relative contributions of the individual dimensions
$D=0$--$11$ are listed in Table~\ref{tab:ope_contributions}; the contributions of $D=12$--$15$ are below $20\%$ in magnitude, as shown in Fig.~\ref{fig:dims}.
\begin{table}[!ht]
	\centering
	\renewcommand{\arraystretch}{1.5}
	\setlength{\tabcolsep}{14pt}
	\caption{Relative contributions (in \%) of individual OPE dimensions at the lower end of the Borel window, for the central values of $s_0$ and $\beta$.}
	\label{tab:ope_contributions}
	\begin{tabular}{c|cc}
		\toprule\toprule
		Dimension & $J^P=5/2^+$ & $J^P=5/2^-$ \\
		\midrule
		0  & $+134$ & $+157$ \\[3pt]
		3  & $- 60$  & $-17$ \\[3pt]
		4  & $-10$     & $-22$ \\[3pt]
		5  & $+23$  & $-11$ \\[3pt]
		6  & $+42$  & $-103$ \\[3pt]
		7  & $\approx0$  & $\approx0$ \\[3pt]
		8  & $-41$  & $+115$ \\[3pt]
		9  & $+23$  & $+34$ \\[3pt]
		10 & --     & $+5$ \\[3pt]
		11 & $- 25$  & $- 36$ \\
		\bottomrule\bottomrule
	\end{tabular}
\end{table}
The results in Table~\ref{tab:ope_contributions} show that the contributions of successive operator dimensions do not decrease monotonically. In particular, some individual terms are sizable and partially cancel each other. For the $5/2^-$ channel, the dimension-13 and dimension-14 contributions are each about $18\%$ in magnitude, but nearly cancel in their sum. Therefore, requiring each of the three highest dimensional terms to be smaller than $5\%$ would exclude the working region in which pole dominance is also achieved. Instead, the convergence criterion is imposed on the combined contribution of dimensions 13, 14 and 15, together with a separate bound on the dimension-15 term. As shown in Table~\ref{tab:edges}, this condition is satisfied throughout the adopted working regions and is compatible with pole dominance.

It is also worth noting that the perturbative contribution accounts for approximately $127$--$163\%$ of the total sum rule in the adopted Borel windows (Table~\ref{tab:edges}). The fact that this contribution exceeds $100\%$ results from cancellations among the perturbative and condensate terms, some of which have opposite signs. Thus, the individual contributions should be interpreted algebraically, rather than as positive fractions of the total. The sum of all dimension contributions, including the perturbative term, reproduces the total OPE result.
 
\begin{figure}[!htb]
	\centering
	\includegraphics[width=0.8\textwidth]{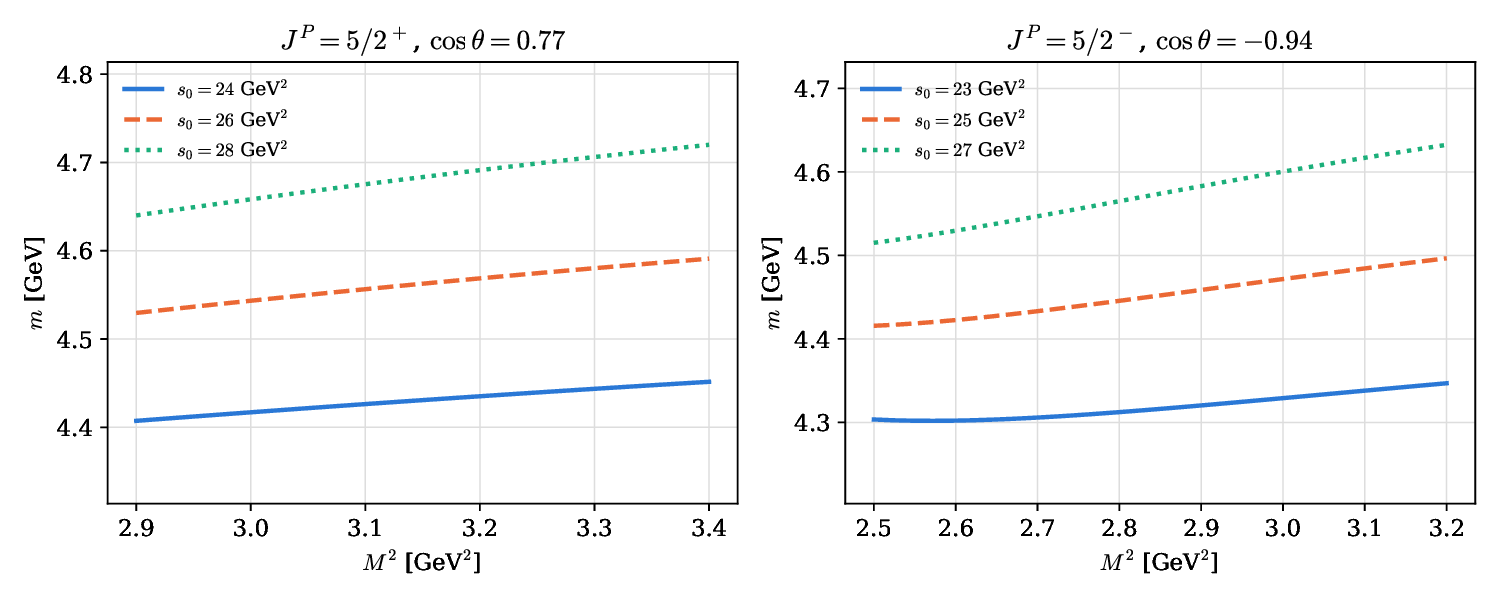}
	\caption{Masses of the $J^P=5/2^\pm$ states as functions of the Borel parameter $M^2$ for three values of the continuum threshold $s_0$, evaluated at the central value of $\beta$.}
	\label{fig:mM}
\end{figure}

\begin{figure}[!htb]
	\centering
	\includegraphics[width=0.8\textwidth]{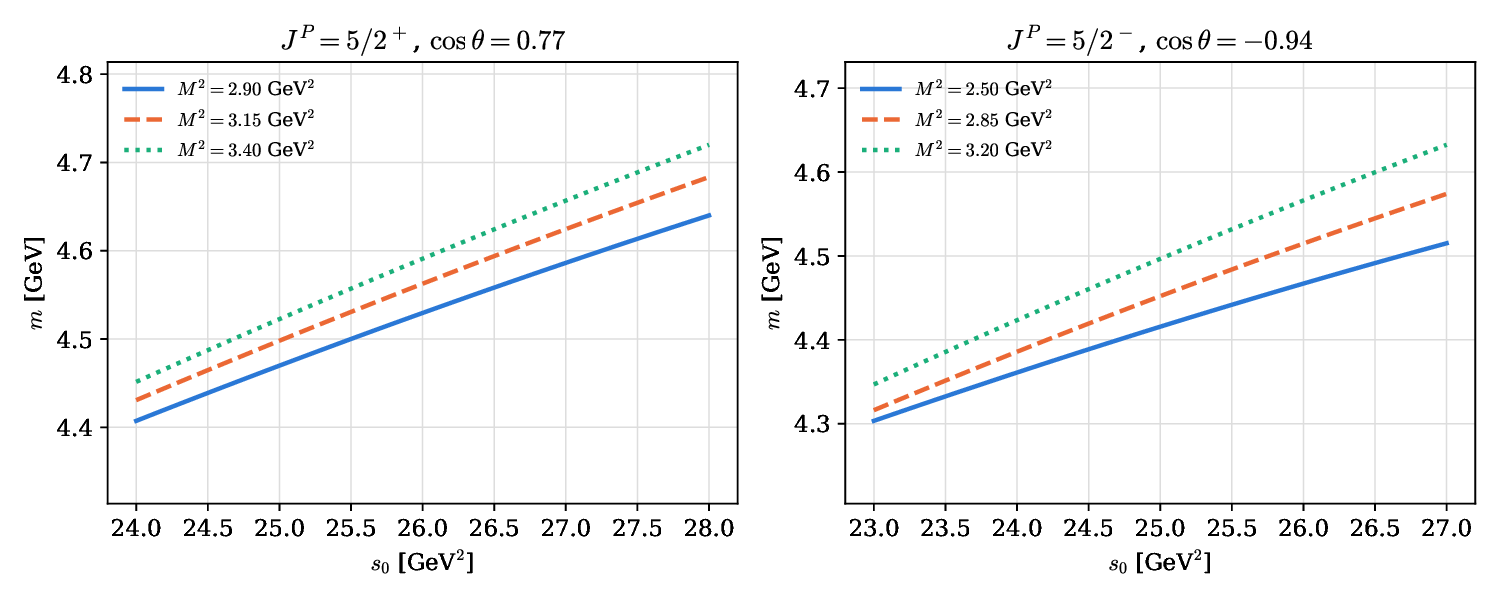}
	\caption{Masses of the $J^P=5/2^\pm$ states as functions of the continuum threshold $s_0$ for three values of the Borel parameter $M^2$, evaluated at the central value of $\beta$.}
	\label{fig:ms0}
\end{figure}

\begin{figure}[!htb]
	\centering
	\includegraphics[width=0.8\textwidth]{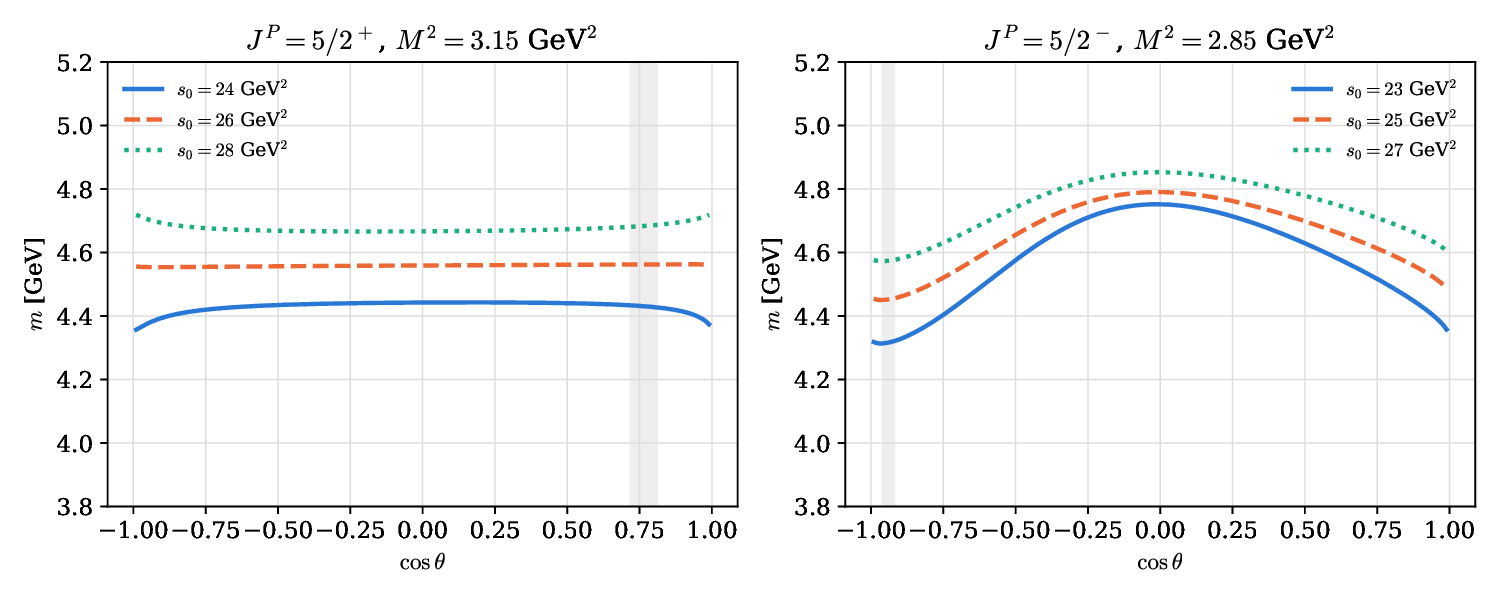}
	\caption{ Masses of the $J^P=5/2^\pm$ states as functions of $\cos\theta$ at the central value of $M^2$ for three values of $s_0$. The shaded bands indicate the adopted $\cos\theta$ ranges; outside these ranges, at least one of the working criteria is not satisfied for the corresponding values of $s_0$.}
	\label{fig:mcos}
\end{figure}

\begin{figure}[!htb]
	\centering
	\includegraphics[width=0.8\textwidth]{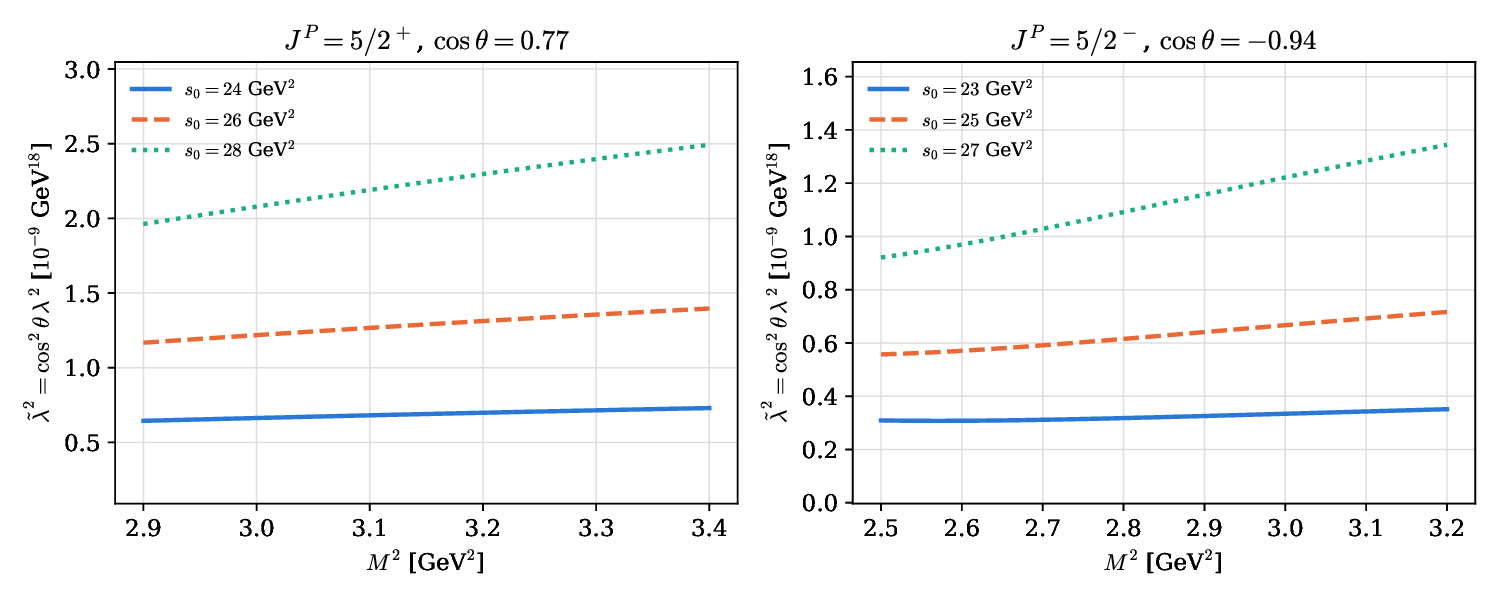}
	\caption{Normalized squared residues $\tilde\lambda_\pm^2=\cos^2\theta\lambda_\pm^2$ as functions of the Borel parameter $M^2$ for three values of the continuum threshold $s_0$, evaluated at the central value of $\beta$.}
	\label{fig:lM}
\end{figure}

\begin{figure}[!htb]
	\centering
	\includegraphics[width=0.8\textwidth]{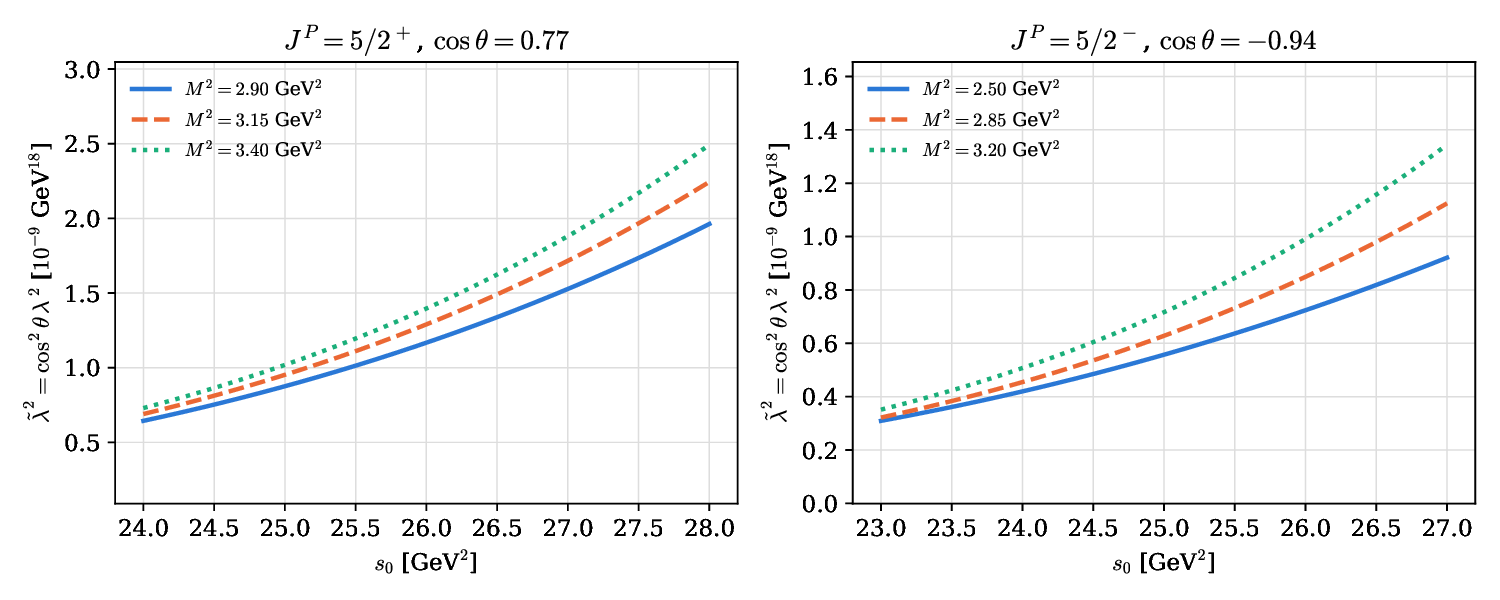}
	\caption{Normalized squared residues $\tilde\lambda_\pm^2$ as functions of the continuum threshold $s_0$ for three values of the Borel parameter $M^2$, evaluated at the central value of $\beta$.}
	\label{fig:ls0}
\end{figure}

\begin{figure}[!htb]
	\centering
	\includegraphics[width=0.8\textwidth]{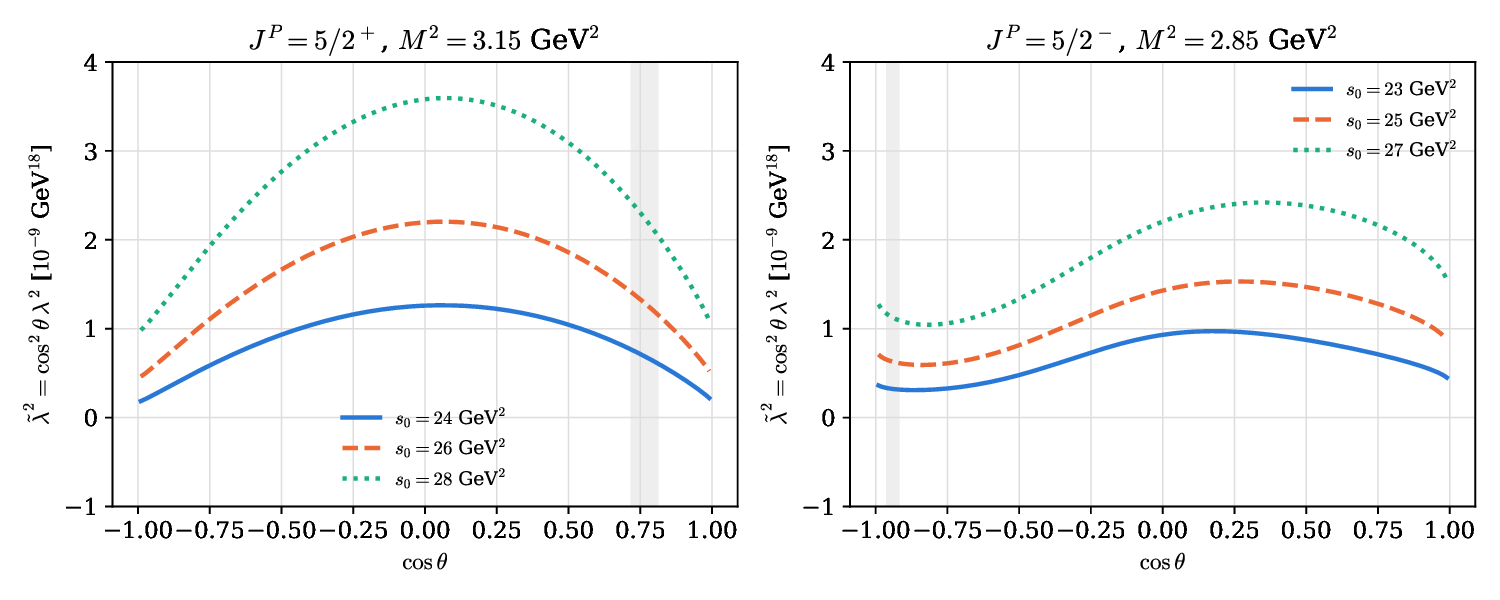}
	\caption{Normalized squared residues $\tilde\lambda_\pm^2$ as functions of $\cos\theta$ at the central value of $M^2$ for three values of $s_0$. The shaded bands indicate the adopted $\cos\theta$ ranges.}
	\label{fig:lcos}
\end{figure}

The masses and pole residues of the $J^P=5/2^\pm$ states are extracted from the parity projected sum rules within the adopted working regions. Figures~\ref{fig:mM}--\ref{fig:mcos} present the extracted masses as functions of the Borel parameter $M^2$, the continuum threshold $s_0$ and the mixing parameter $\cos\theta$. The corresponding normalized pole residues are shown in Figs.~\ref{fig:lM}--\ref{fig:lcos}.

The normalization of the interpolating current requires special attention when extracting the pole residues. Since the norm of $\eta_\Lambda$ grows as $|\beta|$, the squared residues $\lambda_\pm^2$ associated with the current in Eq.~(\ref{eq:etaL}) diverge in the limit $\cos\theta\to0$. To remove this normalization dependence, the residues are quoted for the normalized current $\cos\theta\,\eta_1+\sin\theta\,\eta_2$. Accordingly, we define
\begin{align}
	\tilde\lambda_\pm^2\equiv\cos^2\theta\,\lambda_\pm^2.
\end{align}
The normalized residues remain finite throughout the considered range of $\theta$, while the residues corresponding to the current in Eq.~(\ref{eq:etaL}) are recovered through
\begin{align}
	\lambda_\pm^2=\frac{\tilde\lambda_\pm^2}{\cos^2\theta}.
\end{align}
At the central points of the adopted working regions, the latter are $\lambda_+^2=2.20\times10^{-9}~\mathrm{GeV}^{18}$ and $\lambda_-^2=0.71\times10^{-9}~\mathrm{GeV}^{18}$.

Within the adopted Borel windows, the masses show only a mild dependence on $M^2$, with variations of $44$--$117$~MeV depending on $s_0$ ($61$ and $81$~MeV at the central $s_0$ for the $5/2^+$ and $5/2^-$ channels, respectively).
Their dependence on $\beta$ is negligible within the selected ranges. 
By contrast, the masses increase with $s_0$, by about $63$--$65$~MeV per $\mathrm{GeV}^2$ around the central values, corresponding to $m\simeq\sqrt{s_0}-(0.5$--$0.6)$~GeV, as shown in
Fig.~\ref{fig:ms0}. The normalized residues increase with both $M^2$ and $s_0$, a behaviour commonly observed in QCDSR analyses of multiquark states. Their dependence on $\cos\theta$ is illustrated in Fig.~\ref{fig:lcos}.

To leading order, the pole contribution is approximately given by $P(9,s_0/M^2)$, where $P(a,x)$ is the normalized lower incomplete gamma function. For the three points in
Table~III, this gives approximately $44\%$, $28\%$ and $67\%$, compared with the calculated values of $40\%$, $25\%$ and $60\%$, respectively. Hence, the Borel window
is effectively constrained by $s_0/M^2\gtrsim7.6$. This explains why the extracted masses retain a noticeable dependence on $s_0$ and do not exhibit a broad stability plateau, as shown in Figs.~\ref{fig:ls0} and \ref{fig:lcos}.

The masses, normalized residues and pole contributions at the lower, central and upper values of $M^2$ and $s_0$ are listed in Table~\ref{tab:grid}. The uncertainties are estimated by varying each auxiliary parameter and QCD input separately over its adopted range, while keeping all other parameters at their central values. For each source, the largest upward and downward deviations from the central result are determined separately. The total uncertainties are then obtained by adding the individual deviations in quadrature. The resulting error budget is presented in Table~\ref{tab:errors}.

For a quantitative comparison, Table~\ref{tab:grid} lists the masses, normalized residues and pole contributions at the lower, central and upper values of $M^2$ and $s_0$, with $\beta$ fixed at its central value. The results are given for all nine combinations of these parameter values in each parity channel.

\begin{table}[!htb]
	\centering
	\renewcommand{\arraystretch}{1.5}
	\setlength{\tabcolsep}{14pt}
	\caption{Masses, normalized residues and pole contributions for the nine combinations of the lower, central and upper values of $M^2$ and $s_0$, evaluated at the central value of $\beta$.}\label{tab:grid}
	\begin{tabular}{lccccc}\toprule\toprule
		State & $M^2$ [GeV$^2$] & $s_0$ [GeV$^2$] & $m$ [GeV] & $\tilde\lambda^2$ [$10^{-9}$ GeV$^{18}$] & PC [\%]\\\midrule
		$5/2^{+}$ & $2.90$ & $24$ & $4.407$ & $0.644$ & $40$\\[3pt]
		$5/2^{+}$ & $2.90$ & $26$ & $4.530$ & $1.168$ & $50$\\[3pt]
		$5/2^{+}$ & $2.90$ & $28$ & $4.640$ & $1.963$ & $59$\\[3pt]
		$5/2^{+}$ & $3.15$ & $24$ & $4.431$ & $0.690$ & $31$\\[3pt]
		$5/2^{+}$ & $3.15$ & $26$ & $4.563$ & $1.290$ & $40$\\[3pt]
		$5/2^{+}$ & $3.15$ & $28$ & $4.683$ & $2.244$ & $49$\\[3pt]
		$5/2^{+}$ & $3.40$ & $24$ & $4.452$ & $0.730$ & $25$\\[3pt]
		$5/2^{+}$ & $3.40$ & $26$ & $4.591$ & $1.396$ & $32$\\[3pt]
		$5/2^{+}$ & $3.40$ & $28$ & $4.720$ & $2.493$ & $41$\\[3pt]
		\midrule\midrule
		$5/2^{-}$ & $2.50$ & $23$ & $4.303$ & $0.309$ & $49$\\[3pt]
		$5/2^{-}$ & $2.50$ & $25$ & $4.416$ & $0.557$ & $60$\\[3pt]
		$5/2^{-}$ & $2.50$ & $27$ & $4.515$ & $0.921$ & $69$\\[3pt]
		$5/2^{-}$ & $2.85$ & $23$ & $4.316$ & $0.322$ & $35$\\[3pt]
		$5/2^{-}$ & $2.85$ & $25$ & $4.452$ & $0.628$ & $45$\\[3pt]
		$5/2^{-}$ & $2.85$ & $27$ & $4.574$ & $1.124$ & $54$\\[3pt]
		$5/2^{-}$ & $3.20$ & $23$ & $4.347$ & $0.351$ & $24$\\[3pt]
		$5/2^{-}$ & $3.20$ & $25$ & $4.497$ & $0.716$ & $32$\\[3pt]
		$5/2^{-}$ & $3.20$ & $27$ & $4.632$ & $1.344$ & $41$\\[3pt]
		\bottomrule\bottomrule
	\end{tabular}
\end{table}
The central values $s_0=26~\mathrm{GeV}^2$ and $25~\mathrm{GeV}^2$ for the positive- and negative-parity channels, respectively, are chosen as a compromise with pole dominance, rather than solely to minimize the dependence of the extracted masses on $M^2$. Indeed,
the mass variations across the Borel windows are smaller at the lower ends of the adopted $s_0$ intervals, but the corresponding pole contributions are also smaller.

The variations across the working regions show that the continuum threshold has a stronger effect on the extracted masses and residues than the Borel parameter. To quantify the uncertainties associated with the adopted parameter ranges and QCD inputs, an error analysis is performed by varying each input separately while keeping the others fixed at their central values. The resulting uncertainties are summarized in Table~\ref{tab:errors}.

\begin{table}[!htb]
	\centering
	\renewcommand{\arraystretch}{1.5}
	\setlength{\tabcolsep}{15pt}
	\caption{Individual contributions to the uncertainties in the masses (MeV) and normalized squared residues ($10^{-9}$ GeV$^{18}$) of the $J^P=5/2^\pm$ states.}
	\label{tab:errors}
	\begin{tabular}{lcccc}\toprule\toprule
		Source & $\delta m_{5/2^+}$ & $\delta\tilde\lambda^2_{5/2^+}$ & $\delta m_{5/2^-}$ & $\delta\tilde\lambda^2_{5/2^-}$\\\midrule
		$M^2$ & $^{+28}_{-33}$ & $^{+0.11}_{-0.12}$ & $^{+44}_{-36}$ & $^{+0.09}_{-0.07}$\\[3pt]
		$s_0$ & $^{+121}_{-132}$ & $^{+0.95}_{-0.60}$ & $^{+122}_{-136}$ & $^{+0.50}_{-0.31}$\\[3pt]
		$\cos\theta$ & $^{+0}_{-0}$ & $^{+0.12}_{-0.13}$ & $^{+3}_{-2}$ & $^{+0.02}_{-0.01}$\\[3pt]
		$\langle\bar qq\rangle$ & $^{+2}_{-9}$ & $^{+0.01}_{-0.02}$ & $^{+5}_{-14}$ & $^{+0.03}_{-0.05}$\\[3pt]
		$\langle\bar ss\rangle/\langle\bar qq\rangle$ & $^{+11}_{-8}$ & $^{+0.04}_{-0.02}$ & $^{+5}_{-21}$ & $^{+0.07}_{-0.08}$\\[3pt]
		$m_0^2$ & $^{+17}_{-20}$ & $^{+0.05}_{-0.05}$ & $^{+8}_{-5}$ & $^{+0.03}_{-0.03}$\\[3pt]
		$\langle g_s^2G^2\rangle$ & $^{+23}_{-18}$ & $^{+0.02}_{-0.01}$ & $^{+43}_{-31}$ & $^{+0.04}_{-0.02}$\\[3pt]
		$\langle g_s^3G^3\rangle$ & $^{+0}_{-0}$ & $^{+0.00}_{-0.00}$ & $^{+0}_{-0}$ & $^{+0.00}_{-0.00}$\\[3pt]
		\midrule total & $^{+128}_{-139}$ & $^{+0.97}_{-0.63}$ & $^{+137}_{-146}$ & $^{+0.51}_{-0.33}$\\
		\bottomrule\bottomrule
	\end{tabular}
\end{table}

The continuum threshold is the dominant source of uncertainty in both masses and normalized residues. The next largest contributions arise from the Borel parameter and the gluon condensate. The strange-quark condensate also makes a noticeable contribution to the uncertainty of the negative-parity mass and residue. The dependence on $\cos\theta$, on the other hand, is negligible in both channels. The total uncertainties are obtained by adding the individual contributions in quadrature.

Using the central values of the working regions and the uncertainty estimates discussed above, the final results for the masses and normalized residues of the $J^P=5/2^\pm$ states are collected in Table~\ref{tab:final}.

\begin{table}[!htb]
	\centering
	\renewcommand{\arraystretch}{1.5}
	\setlength{\tabcolsep}{15pt}
	\caption{Final results for the masses and normalized pole residues of the $J^P=5/2^\pm$ $\Lambda\phi\phi$ heptaquark states.}
	\label{tab:final}
	\begin{tabular}{lccc}\toprule\toprule
		State & $m$ [GeV] & $\tilde\lambda^2$ [$10^{-9}$ GeV$^{18}$] & $\tilde\lambda$ [$10^{-5}$ GeV$^9$]\\ \midrule
		$J^P=5/2^+$ & $4.56^{+0.13}_{-0.14}$ & $1.29^{+0.97}_{-0.63}$ & $3.59^{+1.16}_{-1.02}$\\[3pt]
		$J^P=5/2^-$ & $4.45^{+0.14}_{-0.15}$ & $0.63^{+0.51}_{-0.33}$ & $2.51^{+0.87}_{-0.78}$\\
		\bottomrule\bottomrule
	\end{tabular}
\end{table}

\section{Discussion and conclusions}\label{sec4}
The $\Lambda\phi\phi$ threshold is $m_\Lambda+2m_\phi=3.155$~GeV~\cite{ParticleDataGroup:2026mpi}.
The extracted masses lie approximately $1.4$~GeV for the $J^P=5/2^+$ state and $1.3$~GeV for the $J^P=5/2^-$ state above this threshold. They are also above the thresholds of other kinematically accessible channels with the same quantum numbers, such as $\Xi^- K^+\phi$ ($\approx2.83$~GeV) and $\Omega^- K^+K^0$ ($\approx2.66$~GeV), for suitable partial waves.
Thus, if interpreted as physical states, both can decay strongly into these channels. Their decay widths are not determined in the present analysis.  The present analysis is not sensitive to a weakly bound $\Lambda\phi\phi$ state near threshold: no acceptable
Borel window exists for the reference continuum threshold $\sqrt{s_0}=m_\Lambda+2m_\phi+0.5$~GeV, corresponding to
$s_0\simeq13.4$~GeV$^2$. The sum rules with the local current of Eq.~(\ref{eq:J}) instead yield poles at masses around $4.5$~GeV.
This result does not contradict the chromomagnetic model analysis of Ref.~\cite{Park:2017mdp}, which identifies the $q^2s^3\bar{s}^2$ configuration with $I=0$ and total spin $S=5/2$ as a favourable heptaquark configuration. The two approaches, however, do not necessarily describe the same dynamical configuration.

The mass difference between the two parity states is $m_{5/2^+}-m_{5/2^-}=0.11$~GeV, of which $0.099$~GeV equals $\sqrt{26}-\sqrt{25}$, corresponding to the difference
between the central continuum thresholds of the two channels. This mass difference is smaller than the uncertainties of
the extracted masses. 
The two states are therefore compatible with mass degeneracy within the accuracy of the present analysis. Consequently, the expected ordering for an $S$-wave configuration
$\tfrac12^+\otimes1^-\otimes1^-$, with the $5/2^+$ state lying lower, is not resolved. The normalized squared residue of the negative-parity state is approximately half that of
the positive-parity state. The chirality-odd invariant amplitude $\Pi_2$, which determines
the mass splitting between the two parities, vanishes at $\beta=1$ through condensate dimension $D=5$; the first non-vanishing term is proportional to
$m_s\langle\bar{q}q\rangle^2$ ($D=6$). In the adopted working regions, the corresponding coefficient $13-10\beta-3\beta^2$ is nonzero, taking values of $2.45$ at $\beta=0.84$ for the $J^P=5/2^+$ channel and $16.2$ at $\beta=-0.36$ for the $J^P=5/2^-$ channel.

The extracted masses increase with $s_0$ and approximately track $\sqrt{s_0}$. The difference $\sqrt{s_0}-m$ remains around $0.5$~GeV throughout the adopted working regions.
The continuum threshold is also the dominant source of uncertainty in both parity channels. This dependence is worth noting for currents of high dimension, whose spectral densities
grow rapidly with $s$; in the present case, the leading spectral density behaves as $s^8$. The adopted ranges of $s_0$ are those in which pole dominance, OPE convergence and positivity can be satisfied simultaneously.

The correlation function also contains factorizable contributions associated with free $\Lambda\phi\phi$ and other multihadron configurations. These contributions are
retained in the present calculation, following the usual treatment in QCDSR analyses. As discussed in Refs.~\cite{Lucha:2019pmp,Lucha:2019cpe}, their presence
calls for caution when interpreting the extracted pole as a genuine heptaquark state rather than an effective representation of multihadron spectral strength. A more
detailed separation of these contributions is beyond the scope of the present work.

Although the combined contribution of the highest dimensional terms is small within the adopted Borel windows, individual OPE terms of intermediate dimensions, particularly those
between dimensions $3$ and $11$, can be comparable to the perturbative contribution. These terms also undergo substantial cancellations. The extracted results therefore depend to some extent on the vacuum-saturation approximation used for the four-quark and higher-dimensional condensates.
Varying the QCD input parameters within their adopted uncertainties changes the masses by at most about $43$~MeV. This variation is considerably smaller than
the uncertainty associated with $s_0$.

Within the accepted working regions, the mass of the $J^P=5/2^+$ state shows very weak dependence on $\beta$.
For this channel, the mixing parameter mainly affects the range of $s_0$ for which an acceptable Borel window is obtained.
The mass of the $J^P=5/2^-$ state exhibits a stronger dependence on $\cos\theta$ over the full scan. However, only the values within the adopted range satisfy all the working criteria and are used in the final analysis.
The variation outside this range should therefore not be interpreted as an uncertainty of the extracted mass.

The quantum numbers $I=0$, $S=-1$ and $J^P=5/2^\pm$ are not exotic. Conventional $\Lambda^*$ resonances, including $\Lambda(1820)\,5/2^+$, $\Lambda(1830)\,5/2^-$ and $\Lambda(2110)\,5/2^+$, have the same quantum numbers~\cite{ParticleDataGroup:2026mpi}. Such states may also contribute to the correlation function through their coupling
to the seven-quark current. In the single-pole ansatz of Eq.~(\ref{eq:sr}), contributions that cannot be separated at the level of the present analysis may be absorbed into the effective pole. Distinguishing possible conventional baryon contributions from a heptaquark contribution would require a more elaborate analysis, for example one involving multiple poles.

If the spectral strength found here corresponds to physical states, it would appear in channels with $I=0$, $S=-1$ and a substantial $\phi$ content, for example in
$\Lambda\phi\phi$ or $\Xi^-K^+\phi$ final states at invariant masses around $4.5$~GeV. Since such states may decay into several open channels with large phase space,
they may be broad; their widths have not been computed, and the present analysis does not allow a prediction of narrow resonances. Measurements of the $\Lambda\phi$ and
$\Sigma\phi$ interactions could help constrain the interactions relevant to a molecular $\Lambda\phi\phi$ configuration, complementing the $p\phi$ femtoscopic
measurements of Ref.~\cite{ALICE:2021cpv} and the BESIII studies of Ref.~\cite{BESIII:2024muk}. They could also probe binding mechanisms that are not isolated by the local current employed in the present work.

The present analysis has been carried out within several approximations. We have taken $m_u=m_d=0$ and retained terms only up to linear order in $m_s$. Vacuum saturation
has been assumed for the higher dimensional condensates, and the OPE has been truncated at dimension $15$, with terms containing five or more gluon insertions omitted.
The Wilson coefficients have been evaluated at leading order, without $\alpha_s$ corrections, and the scale dependence of the condensates has not been included.
In addition, the hadronic representation employs a pole-plus-continuum ansatz with one pole for each parity.
These approximations should be kept in mind when interpreting the extracted masses and residues.

In conclusion,  we have studied the hidden-strangeness heptaquark $\Lambda\phi\phi$ with quark content $s^3q^2\bar{s}^2$, $I=0$ and $J=5/2$,  which is the most stable heptaquark state based on  Ref.~\cite{Park:2017mdp},   within the framework of QCDSRs. The interpolating current is constructed from the product of a general $\Lambda$ current and two $\phi$ currents. The correlation function has been calculated using the light quark propagator of Eq.~\eqref{eq:prop}, including condensate contributions up to dimension $15$ and terms linear in $m_s$. In the ordered Dirac basis, we have identified the two structures
$(g_{\mu\alpha}g_{\nu\beta}+g_{\mu\beta}g_{\nu\alpha})\slashed p$
and
$(g_{\mu\alpha}g_{\nu\beta}+g_{\mu\beta}g_{\nu\alpha})\mathbb{1}$,
whose coefficients receive contributions only from spin-$5/2$ states. The positive- and negative-parity contributions have then been separated using parity projected sum rules.

By requiring a pole contribution of at least $30\%$, a dimension-15 contribution and the combined contribution of the three highest dimensions each below $5\%$, together with positivity and stability, we have obtained the following working regions:
$0.72\leq\cos\theta\leq0.81$
($0.72\leq\beta\leq0.96$),
$24\leq s_0\leq28$~GeV$^2$ and
$2.90\leq M^2\leq3.40$~GeV$^2$ for the $J^P=5/2^+$
channel, and
$-0.96\leq\cos\theta\leq-0.92$
($-0.43\leq\beta\leq-0.29$),
$23\leq s_0\leq27$~GeV$^2$ and
$2.50\leq M^2\leq3.20$~GeV$^2$ for the
$J^P=5/2^-$ channel.

The resulting masses are
\begin{equation*}
	m_{5/2^+}=4.56^{+0.13}_{-0.14}~\text{GeV},
	\qquad
	m_{5/2^-}=4.45^{+0.14}_{-0.15}~\text{GeV},
\end{equation*}
and the normalized pole residues are
\begin{equation*}
	\tilde\lambda_{5/2^+}
	=(3.59^{+1.16}_{-1.02})\times10^{-5}~\text{GeV}^9,
	\qquad
	\tilde\lambda_{5/2^-}
	=(2.51^{+0.87}_{-0.78})\times10^{-5}~\text{GeV}^9.
\end{equation*}
The two parity states are compatible with mass degeneracy within the uncertainties, and both lie well above the $\Lambda\phi\phi$ threshold. The continuum threshold is
the dominant source of uncertainty in the extracted masses and residues.  The calculated residues can  be used as inputs in future studies of the interactions/decays of these states.

\section*{Declaration of AI-assisted language editing}
The authors have used AI tools,  for language editing,  plotting figures and improving the readability of the manuscript. They take full responsibility for its scientific content.
\appendix
\renewcommand{\thesection}{\Alph{section}}
\renewcommand{\thesubsection}{\thesection. \arabic{subsection}}	
\section{Separation of the spin-$5/2$ contribution in the ordered Dirac basis}
\label{app:spin52}
This appendix presents the algebraic details of the separation of the spin-$5/2$ contribution from the lower spin components of the correlation function.
In particular, it is shown that, when the Dirac structures are arranged in the ordered basis specified below, the coefficients of the two structures
\begin{align}
	\left(g_{\mu\alpha}g_{\nu\beta}
	+g_{\mu\beta}g_{\nu\alpha}\right)\slashed p
	\quad \text{and} \quad
	\left(g_{\mu\alpha}g_{\nu\beta}
	+g_{\mu\beta}g_{\nu\alpha}\right)\mathbb{1}
	\label{eq:spin52_structures}
\end{align}
receive contributions only from spin-$5/2$ states, whereas the corresponding spin-$3/2$ and spin-$1/2$ contributions vanish.

Throughout this appendix, the on-shell condition $p^2=m^2$ is
used in the spin sums. The correlation function is symmetric
under the exchanges $\mu\leftrightarrow\nu$ and
$\alpha\leftrightarrow\beta$. Accordingly, all Lorentz structures
are understood to be symmetrized with respect to these index pairs.
For a tensor $X_{\mu\nu\alpha\beta}$, this symmetrization is defined as

\begin{align}
\mathcal{S}[X]_{\mu\nu\alpha\beta}=\frac{1}{4}\big(&X_{\mu\nu\alpha\beta}+X_{\nu\mu\alpha\beta}+X_{\mu\nu\beta\alpha}+X_{\nu\mu\beta\alpha}\big).
\label{eq:spin52_symmetrization}
\end{align}
The ordering of the Dirac matrices is important for the separation of the spin-$5/2$ contribution. In the basis adopted here, the
matrices carrying the indices $\mu$ and $\nu$ are placed to the left of $\slashed p$, whereas those carrying $\alpha$ and $\beta$ are placed to its right. No antisymmetrization of the Dirac
products is performed. After symmetrization of the index pairs, the relations
\begin{align}
	\gamma_\mu\gamma_\nu\longrightarrow g_{\mu\nu},
	\qquad
	\gamma_\alpha\gamma_\beta\longrightarrow g_{\alpha\beta}
\end{align}
can be used. Thus, at most one gamma matrix carries an index from
each of the pairs $(\mu\nu)$ and $(\alpha\beta)$.
The possible Dirac strings are consequently
\begin{align}
\Gamma\in\{\mathbb{1},\ \slashed p,\ \gamma_\mu,\ \gamma_\mu\slashed p,\ \gamma_\alpha,\ \slashed p\gamma_\alpha,\gamma_\mu\gamma_\alpha,\ \gamma_\mu\slashed p\gamma_\alpha\}.
\label{eq:spin52_dirac_strings}
\end{align}
The remaining Lorentz indices are carried by metric tensors and
momenta. The resulting structures can be classified into four
groups.
For structures without gamma matrices carrying Lorentz indices,
the six independent tensors are
\begin{align}
	t_1&=g_{\mu\nu}g_{\alpha\beta},&
	t_2&=g_{\mu\alpha}g_{\nu\beta}
	+g_{\mu\beta}g_{\nu\alpha},\nonumber\\
	t_3&=g_{\mu\nu}p_\alpha p_\beta,&
	t_4&=p_\mu p_\nu g_{\alpha\beta},\nonumber\\
	t_5&=g_{\mu\alpha}p_\nu p_\beta
	+g_{\mu\beta}p_\nu p_\alpha
	+g_{\nu\alpha}p_\mu p_\beta
	+g_{\nu\beta}p_\mu p_\alpha,&
	t_6&=p_\mu p_\nu p_\alpha p_\beta.
	\label{eq:spin52_tensors}
\end{align}
Each of these tensors can be multiplied by either $\mathbb{1}$ or $\slashed p$, giving twelve structures.
When $\gamma_\mu$ carries one Lorentz index, the three independent tensors in the remaining indices are
\begin{equation}
	\begin{aligned}
		u_1&=p_\nu g_{\alpha\beta},\\
		u_2&=g_{\nu\alpha}p_\beta+g_{\nu\beta}p_\alpha,\\
		u_3&=p_\nu p_\alpha p_\beta.
	\end{aligned}
	\label{eq:spin52_u}
\end{equation}
Multiplication by $\gamma_\mu$ or $\gamma_\mu\slashed p$
gives six additional structures.
Similarly, when $\gamma_\alpha$ carries one Lorentz index, the
three independent tensors in the remaining indices are
\begin{equation}
	\begin{aligned}
		v_1&=g_{\mu\nu}p_\beta,\\
		v_2&=g_{\mu\beta}p_\nu+g_{\nu\beta}p_\mu,\\
		v_3&=p_\mu p_\nu p_\beta.
	\end{aligned}
	\label{eq:spin52_v}
\end{equation}
Multiplication by $\gamma_\alpha$ or $\slashed p\gamma_\alpha$ gives another six structures.
Finally, when both $\gamma_\mu$ and $\gamma_\alpha$ are present,
the two independent tensors in the remaining indices are
\begin{equation}
	w_1=g_{\nu\beta},
	\qquad
	w_2=p_\nu p_\beta.
	\label{eq:spin52_w}
\end{equation}
Their products with $\gamma_\mu\gamma_\alpha$ and
$\gamma_\mu\slashed p\gamma_\alpha$ give four structures. 
The complete ordered basis, denoted by $\{B_k\}_{k=1}^{28}$,
therefore contains $12+6+6+4=28$ symmetrized structures. The
two structures relevant to the spin-$5/2$ separation are
\begin{equation}
	\begin{aligned}
		B_{\mathrm{T}}^{(1)}
		&=t_2\slashed p
		=\left(g_{\mu\alpha}g_{\nu\beta}
		+g_{\mu\beta}g_{\nu\alpha}\right)\slashed p,\\
		B_{\mathrm{T}}^{(0)}
		&=t_2\mathbb{1}
		=\left(g_{\mu\alpha}g_{\nu\beta}
		+g_{\mu\beta}g_{\nu\alpha}\right)\mathbb{1}.
	\end{aligned}
	\label{eq:spin52_target_basis}
\end{equation}
For a generic on-shell momentum, these 28 structures are
linearly independent. Their coefficients in the decomposition
of a given tensor are therefore unique. Since the negative-parity
contributions considered below contain $\gamma_5$ only in pairs,
no structures involving the Levi-Civita tensor are generated.

\vspace{0.3cm}
\textit{Spin sums and vertex contributions:}
The contributions of states with different spins are obtained from the corresponding spin sums and matrix elements of the interpolating current. The following expressions are written in the ordered Dirac basis introduced above.
For spin-$5/2$ states, the spin sum is given by
\begin{align}
\sum_r u_{\mu\nu}(p,r)\bar u_{\alpha\beta}(p,r)=(\slashed p+m)\mathcal{P}_{\mu\nu\alpha\beta},
\label{eq:spin52_sum_appendix}
\end{align}
where $\mathcal{P}_{\mu\nu\alpha\beta}$ is the spin-$5/2$
projector. For a state with parity $s=\pm1$, the corresponding
numerator can be written as
\begin{align}
N_s=s\slashed p+m, \qquad s=+1\ \text{for positive parity},\qquad
s=-1\ \text{for negative parity}.
\label{eq:spin52_Ns}
\end{align}
This form follows from the parity relation in Eq.~\eqref{eq: gammaP}, since the spin-$5/2$ projector commutes with $\gamma_5$. Thus, apart from the residue factors, the spin-$5/2$ contribution to the correlation function is
\begin{align}
\Pi_{\mu\nu\alpha\beta}^{(5/2)}=N_s\mathcal{P}_{\mu\nu\alpha\beta}.
\label{eq:spin52_correlator_appendix}
\end{align}
For spin-$3/2$ states, the Rarita--Schwinger spin sum is
\begin{align}
	S_{\nu\alpha}
	\equiv\sum_r u_\nu(p,r)\bar u_\alpha(p,r)
	=N_s Q_{\nu\alpha},
	\label{eq:spin32_sum_appendix}
\end{align}
where
\begin{align}
	Q_{\nu\alpha}
	=-\Big(
	\widetilde g_{\nu\alpha}
	-\frac{1}{3}\widetilde\gamma_\nu
	\widetilde\gamma_\alpha
	\Big).
	\label{eq:spin32_Q}
\end{align}
On shell, they satisfy
\begin{equation}
	\slashed p\,\widetilde\gamma_\nu
	=\slashed p\gamma_\nu-p_\nu
	=-\widetilde\gamma_\nu\slashed p.
	\label{eq:spin32_gamma_identity}
\end{equation}
Consequently, $Q_{\nu\alpha}$ commutes with $\slashed p$ and with $\gamma_5$. The overall sign in the definition of $Q_{\nu\alpha}$ does not affect the vanishing of the coefficients under consideration.
The spin-$3/2$ contributions arise from the two types of vertices in Eq.~\eqref{spin},
\begin{equation}
	\begin{aligned}
		A_{\mu\nu}&=\gamma_\mu u_\nu+\gamma_\nu u_\mu,\\
		B_{\mu\nu}&=p_\mu u_\nu+p_\nu u_\mu,
	\end{aligned}
	\label{eq:spin32_vertices}
\end{equation}
together with their conjugates,
\begin{equation}
	\begin{aligned}
		\bar A_{\alpha\beta}
		&=\bar u_\alpha\gamma_\beta
		+\bar u_\beta\gamma_\alpha,\\
		\bar B_{\alpha\beta}
		&=p_\alpha\bar u_\beta
		+p_\beta\bar u_\alpha.
	\end{aligned}
	\label{eq:spin32_conjugate_vertices}
\end{equation}
The four possible bilinears are then
\begin{align}
	\Pi_{\mu\nu\alpha\beta}^{AA}
	={}&\gamma_\mu S_{\nu\alpha}\gamma_\beta
	+\gamma_\mu S_{\nu\beta}\gamma_\alpha
	+\gamma_\nu S_{\mu\alpha}\gamma_\beta
	+\gamma_\nu S_{\mu\beta}\gamma_\alpha,
	\nonumber\\
	\Pi_{\mu\nu\alpha\beta}^{AB}
	={}&\gamma_\mu S_{\nu\alpha}p_\beta
	+\gamma_\mu S_{\nu\beta}p_\alpha
	+\gamma_\nu S_{\mu\alpha}p_\beta
	+\gamma_\nu S_{\mu\beta}p_\alpha,
	\nonumber\\
	\Pi_{\mu\nu\alpha\beta}^{BA}
	={}&p_\mu S_{\nu\alpha}\gamma_\beta
	+p_\mu S_{\nu\beta}\gamma_\alpha
	+p_\nu S_{\mu\alpha}\gamma_\beta
	+p_\nu S_{\mu\beta}\gamma_\alpha,
	\nonumber\\
	\Pi_{\mu\nu\alpha\beta}^{BB}
	={}&p_\mu p_\alpha S_{\nu\beta}
	+p_\mu p_\beta S_{\nu\alpha}
	+p_\nu p_\alpha S_{\mu\beta}
	+p_\nu p_\beta S_{\mu\alpha}.
	\label{eq:spin32_bilinears}
\end{align}

For spin-$1/2$ states, the spin sum is
\begin{equation}
	\sum_r u(p,r)\bar u(p,r)=N_s.
\end{equation}
The three vertices in Eq.~\eqref{spin} are
\begin{equation}
	\begin{aligned}
		C_{\mu\nu}^{(1)}&=g_{\mu\nu}u,\\
		C_{\mu\nu}^{(2)}&=p_\mu p_\nu u,\\
		C_{\mu\nu}^{(3)}&=(p_\mu\gamma_\nu+p_\nu\gamma_\mu)u,
	\end{aligned}
	\label{eq:spin12_vertices}
\end{equation}
with conjugates
\begin{equation}
	\begin{aligned}
		\bar C_{\alpha\beta}^{(1)}
		&=g_{\alpha\beta}\bar u,\\
		\bar C_{\alpha\beta}^{(2)}
		&=p_\alpha p_\beta\bar u,\\
		\bar C_{\alpha\beta}^{(3)}
		&=\bar u(p_\alpha\gamma_\beta+p_\beta\gamma_\alpha).
	\end{aligned}
	\label{eq:spin12_conjugate_vertices}
\end{equation}
The nine possible bilinears are therefore
\begin{equation}
	\Pi_{\mu\nu\alpha\beta}^{(ij)}
	=C_{\mu\nu}^{(i)}N_s\bar C_{\alpha\beta}^{(j)},
	\qquad i,j=1,2,3.
	\label{eq:spin12_bilinears}
\end{equation}
For negative-parity states, the vertices contain an additional $\gamma_5$ factor. Moving these factors through the Dirac matrices changes the sign of the $\slashed p$ term in the
numerator, while leaving the commutation properties of $Q_{\nu\alpha}$ unchanged. Thus, the parity dependence is accounted for by $N_s$ in the expressions above, up to overall signs that do not affect whether a given coefficient vanishes.

\vspace{0.3cm}
\textit{Separation of the spin-$5/2$ contribution:}
The two structures in Eq.~(\ref{eq:spin52_target_basis}) contain two metric tensors connecting the index pair $(\mu\nu)$ to the index pair $(\alpha\beta)$, with no gamma matrix carrying
a Lorentz index. Their coefficients can therefore be examined by considering the possible sources of such pairs of cross-index metric tensors in the spin sums and vertices.

For spin-$1/2$ states, the vertices contain only $g_{\mu\nu}$, $g_{\alpha\beta}$, momenta, and terms in which a gamma matrix carrying one Lorentz index is multiplied by
a momentum carrying the other index. No pair of cross-index metric tensors is generated. Reordering $\slashed p$ with the gamma matrices can produce metric tensors, but these
are associated with the Lorentz indices already carried by the vertices. Consequently, the spin-$1/2$ bilinears do not contribute to either structure in Eq.~(\ref{eq:spin52_target_basis}).

For spin-$3/2$ states, the spin sum contains
$\widetilde g_{\nu\alpha}$ and
$\widetilde\gamma_\nu\widetilde\gamma_\alpha$.
The first term provides at most one cross-index metric tensor. In the $AA$ bilinear, this tensor is accompanied by the gamma matrices from the vertices, so the resulting
structures belong to the group containing two gamma matrices with Lorentz indices. They cannot contribute to the two structures in Eq.~(\ref{eq:spin52_target_basis}).
The second term can be reordered using the gamma matrix anticommutation relations and the on-shell identities. After symmetrization, products of gamma matrices carrying
indices within the same pair reduce to metric tensors
$g_{\mu\nu}$ or $g_{\alpha\beta}$. They do not generate the required pair of cross-index metric tensors without additional momentum or gamma matrix factors. In the $AB$, $BA$, and
$BB$ bilinears, the remaining indices are carried by momenta or by gamma matrices from the vertices. These terms also cannot produce either of the two target structures.
Thus, all spin-$3/2$ bilinears have vanishing coefficients for $B_{\mathrm T}^{(1)}$ and $B_{\mathrm T}^{(0)}$ in the ordered basis.

For spin-$5/2$ states, the projector contains the term
\begin{equation}
	\frac{1}{2}\left(
	\widetilde g_{\mu\alpha}\widetilde g_{\nu\beta}
	+\widetilde g_{\mu\beta}\widetilde g_{\nu\alpha}
	\right).
	\label{eq:spin52_double_metric}
\end{equation}
Using the definition of $\widetilde g_{\mu\nu}$, the part containing two cross-index metric tensors is
\begin{equation}
	\frac{1}{2}\left(
	g_{\mu\alpha}g_{\nu\beta}
	+g_{\mu\beta}g_{\nu\alpha}
	\right).
	\label{eq:spin52_cross_metric}
\end{equation}
The remaining terms contain momenta and contribute to other structures in the ordered basis. It follows that the coefficients of the two structures of interest are
\begin{equation}
	c_{\mathrm T}^{(1)}=\frac{s}{2},
	\qquad
	c_{\mathrm T}^{(0)}=\frac{m}{2}.
	\label{eq:spin52_coefficients}
\end{equation}
The first coefficient changes sign with the parity, whereas the second is independent of it. This establishes that the two structures in Eq.~(\ref{eq:spin52_target_basis}) isolate the spin-$5/2$ contribution in the ordered basis.

\vspace{0.3cm}
\textit{Dependence on the choice of basis:}
The separation established above applies to the ordered Dirac basis. The coefficients of individual Lorentz structures can change under a redefinition of the basis,
even though the full correlation function remains unchanged. In particular, consider replacing the Dirac string $\gamma_\mu\slashed p\gamma_\alpha$ by its antisymmetrized form,
\begin{equation}
	\begin{aligned}
		\gamma_{[\mu}\slashed p\gamma_{\alpha]}
		={}&\gamma_\mu\slashed p\gamma_\alpha
		-p_\mu\gamma_\alpha-p_\alpha\gamma_\mu+g_{\mu\alpha}\slashed p.
	\end{aligned}
	\label{eq:spin52_antisym_basis}
\end{equation}
This redefinition changes the decomposition of the same matrix valued tensor in the 28-dimensional basis. In particular, the coefficient of $B_{\mathrm T}^{(1)}$
for the spin-$5/2$ contribution becomes $3s/10$ instead of $s/2$. Moreover, the spin-$3/2$
bilinear $\Pi^{AA}$ acquires a nonzero coefficient, $2s$, in the normalization used above. The coefficient of $B_{\mathrm T}^{(0)}$ remains $m/2$ for spin $5/2$
and zero for $\Pi^{AA}$; the other lower spin bilinears remain unchanged. Thus, in this antisymmetrized basis,
the coefficient of the structure containing $g_{\mu\alpha}g_{\nu\beta}\slashed p$ is contaminated by a spin-$3/2$ contribution.

This basis dependence makes it essential to use the same ordering of the Dirac matrices when comparing the physical and QCD representations of the correlation function.
Accordingly, the QCD side expression must be reduced to the ordered basis before the coefficients of the two structures in Eq.~(\ref{eq:spin52_target_basis}) are
identified. The required rearrangements are performed using the identities given in Eq.~\eqref{eq: gamma and p}.

\section{Explicit expression for the correlation function in coordinate space} \label{app:QCD}	
The explicit expression of the QCD correlation function is obtained by applying Wick's theorem to the quark fields in the interpolating currents. The current $J_{\mu\nu}$ contains the fields $u$ and $d$ once each, the field $s$ three times (once in $\eta_\Lambda$ and once in each $\phi$ current), and the field $\bar s$ twice (once in each $\phi$ current). The conjugate current $\bar J_{\alpha\beta}$ contains $\bar u$ and $\bar d$ once each, $\bar s$ three times, and $s$ twice. For each pair formed by one of the three flavour terms of $\eta_\Lambda$ and one of the three flavour terms of $\bar\eta_\Lambda$ in Eq.~\eqref{eq:etaL}, there are $1!\,1!\,3!\,2!=12$ ways of contracting the fields at $x$ with those at $0$: one for the $u$ line, one for the $d$ line, $3!$ for the three $s$ lines, and $2!$ for the two $\bar s$ lines. This gives $3\times3\times12=108$ contraction terms for each of the four $(\ell,\ell')$ channels of Eq.~\eqref{eq:etaL}.
Collecting all the contraction terms, the QCD correlation function in coordinate space can be written as
\begin{align}
	\Pi_{\mu\nu\alpha\beta}(x)=\sum_{\ell,\ell'=1}^{2}\epsilon^{abc}\epsilon^{a'b'c'}\sum_{i,j=1}^{3}\mathcal P^{ij}(x),
	\label{Ps}
\end{align}
where $\mathcal P^{ij}(x)$ denotes the sum of all contraction terms arising from the $i$-th flavour term of $\eta_\Lambda$ and the $j$-th flavour term of $\bar\eta_\Lambda$ in Eq.~\eqref{eq:etaL}, namely $(uCd)s$, $(uCs)d$ and $-(dCs)u$ for $i=1,2,3$, respectively. The sums over $\ell$ and $\ell'$ run over the Dirac structures $A_{1,2}^{\ell}$ of $\eta_\Lambda$ and $A_{1,2}^{\ell'}$ of $\bar\eta_\Lambda$, and repeated colour indices are summed. Each $\mathcal P^{ij}(x)$ is a $4\times4$ matrix in Dirac space, the open Dirac chain connecting $\eta_\Lambda$ and $\bar\eta_\Lambda$, and it carries the Lorentz indices $\mu\nu\alpha\beta$. The numerical weights, which are $4$, $2$ or $1$ according to the products $2\times2$, $2\times1$ or $1\times1$ of the coefficients of the flavour terms, the overall sign associated with the conjugate current, and the signs arising from Wick contractions are included in the integer coefficients of $\mathcal P^{ij}$.
The explicit expressions of the nine terms $\mathcal P^{ij}$, corresponding to $i,j=1,2,3$, are given below:
\allowdisplaybreaks
\begin{align}
	\mathcal P^{11}(x)=
	&- 4\,A_2^{\ell} S_s^{aa'}(x) A_2^{\ell'}\,\mathrm{Tr}\big[\gamma_\alpha S_{s}^{e'e}(-x) \gamma_\mu S_s^{ee'}(x)\big]\,\mathrm{Tr}\big[\gamma_\beta S_{s}^{f'f}(-x) \gamma_\nu S_s^{ff'}(x)\big]\,\mathrm{Tr}\big[A_1^{\ell} S_d^{bb'}(x) A_1^{\ell'} \widetilde S_u^{cc'}(x)\big]\nonumber\\
	&+ 4\,A_2^{\ell} S_s^{aa'}(x) A_2^{\ell'}\,\mathrm{Tr}\big[\gamma_\alpha S_{s}^{e'e}(-x) \gamma_\nu S_s^{ef'}(x) \gamma_\beta S_{s}^{f'f}(-x) \gamma_\mu S_s^{fe'}(x)\big]\,\mathrm{Tr}\big[A_1^{\ell} S_d^{bb'}(x) A_1^{\ell'} \widetilde S_u^{cc'}(x)\big]\nonumber\\
	&+ 4\,A_2^{\ell} S_s^{aa'}(x) A_2^{\ell'}\,\mathrm{Tr}\big[\gamma_\alpha S_{s}^{e'e}(-x) \gamma_\mu S_s^{ef'}(x) \gamma_\beta S_{s}^{f'f}(-x) \gamma_\nu S_s^{fe'}(x)\big]\,\mathrm{Tr}\big[A_1^{\ell} S_d^{bb'}(x) A_1^{\ell'} \widetilde S_u^{cc'}(x)\big]\nonumber\\
	&- 4\,A_2^{\ell} S_s^{aa'}(x) A_2^{\ell'}\,\mathrm{Tr}\big[\gamma_\alpha S_{s}^{e'e}(-x) \gamma_\nu S_s^{ee'}(x)\big]\,\mathrm{Tr}\big[\gamma_\beta S_{s}^{f'f}(-x) \gamma_\mu S_s^{ff'}(x)\big]\,\mathrm{Tr}\big[A_1^{\ell} S_d^{bb'}(x) A_1^{\ell'} \widetilde S_u^{cc'}(x)\big]\nonumber\\
	&+ 4\,A_2^{\ell} S_s^{ae'}(x) \gamma_\alpha S_{s}^{e'e}(-x) \gamma_\mu S_s^{ea'}(x) A_2^{\ell'}\,\mathrm{Tr}\big[\gamma_\beta S_{s}^{f'f}(-x) \gamma_\nu S_s^{ff'}(x)\big]\,\mathrm{Tr}\big[A_1^{\ell} S_d^{bb'}(x) A_1^{\ell'} \widetilde S_u^{cc'}(x)\big]\nonumber\\
	&- 4\,A_2^{\ell} S_s^{ae'}(x) \gamma_\alpha S_{s}^{e'e}(-x) \gamma_\nu S_s^{ef'}(x) \gamma_\beta S_{s}^{f'f}(-x) \gamma_\mu S_s^{fa'}(x) A_2^{\ell'}\,\mathrm{Tr}\big[A_1^{\ell} S_d^{bb'}(x) A_1^{\ell'} \widetilde S_u^{cc'}(x)\big]\nonumber\\
	&- 4\,A_2^{\ell} S_s^{ae'}(x) \gamma_\alpha S_{s}^{e'e}(-x) \gamma_\mu S_s^{ef'}(x) \gamma_\beta S_{s}^{f'f}(-x) \gamma_\nu S_s^{fa'}(x) A_2^{\ell'}\,\mathrm{Tr}\big[A_1^{\ell} S_d^{bb'}(x) A_1^{\ell'} \widetilde S_u^{cc'}(x)\big]\nonumber\\
	&+ 4\,A_2^{\ell} S_s^{ae'}(x) \gamma_\alpha S_{s}^{e'e}(-x) \gamma_\nu S_s^{ea'}(x) A_2^{\ell'}\,\mathrm{Tr}\big[\gamma_\beta S_{s}^{f'f}(-x) \gamma_\mu S_s^{ff'}(x)\big]\,\mathrm{Tr}\big[A_1^{\ell} S_d^{bb'}(x) A_1^{\ell'} \widetilde S_u^{cc'}(x)\big]\nonumber\\
	&- 4\,A_2^{\ell} S_s^{ae'}(x) \gamma_\beta S_{s}^{e'e}(-x) \gamma_\nu S_s^{ef'}(x) \gamma_\alpha S_{s}^{f'f}(-x) \gamma_\mu S_s^{fa'}(x) A_2^{\ell'}\,\mathrm{Tr}\big[A_1^{\ell} S_d^{bb'}(x) A_1^{\ell'} \widetilde S_u^{cc'}(x)\big]\nonumber\\
	&+ 4\,A_2^{\ell} S_s^{ae'}(x) \gamma_\beta S_{s}^{e'e}(-x) \gamma_\mu S_s^{ea'}(x) A_2^{\ell'}\,\mathrm{Tr}\big[\gamma_\alpha S_{s}^{f'f}(-x) \gamma_\nu S_s^{ff'}(x)\big]\,\mathrm{Tr}\big[A_1^{\ell} S_d^{bb'}(x) A_1^{\ell'} \widetilde S_u^{cc'}(x)\big]\nonumber\\
	&+ 4\,A_2^{\ell} S_s^{ae'}(x) \gamma_\beta S_{s}^{e'e}(-x) \gamma_\nu S_s^{ea'}(x) A_2^{\ell'}\,\mathrm{Tr}\big[\gamma_\alpha S_{s}^{f'f}(-x) \gamma_\mu S_s^{ff'}(x)\big]\,\mathrm{Tr}\big[A_1^{\ell} S_d^{bb'}(x) A_1^{\ell'} \widetilde S_u^{cc'}(x)\big]\nonumber\\
	&- 4\,A_2^{\ell} S_s^{ae'}(x) \gamma_\beta S_{s}^{e'e}(-x) \gamma_\mu S_s^{ef'}(x) \gamma_\alpha S_{s}^{f'f}(-x) \gamma_\nu S_s^{fa'}(x) A_2^{\ell'}\,\mathrm{Tr}\big[A_1^{\ell} S_d^{bb'}(x) A_1^{\ell'} \widetilde S_u^{cc'}(x)\big].
	\label{P11}
\end{align}
\allowdisplaybreaks
\begin{align}
	\mathcal P^{12}(x)=
	&- 2\,A_2^{\ell} S_s^{aa'}(x) A_1^{\ell'} \widetilde S_u^{bb'}(x) A_1^{\ell} S_d^{cc'}(x) A_2^{\ell'}\,\mathrm{Tr}\big[\gamma_\alpha S_{s}^{e'e}(-x) \gamma_\mu S_s^{ee'}(x)\big]\,\mathrm{Tr}\big[\gamma_\beta S_{s}^{f'f}(-x) \gamma_\nu S_s^{ff'}(x)\big]\nonumber\\
	&+ 2\,A_2^{\ell} S_s^{aa'}(x) A_1^{\ell'} \widetilde S_u^{bb'}(x) A_1^{\ell} S_d^{cc'}(x) A_2^{\ell'}\,\mathrm{Tr}\big[\gamma_\alpha S_{s}^{e'e}(-x) \gamma_\nu S_s^{ef'}(x) \gamma_\beta S_{s}^{f'f}(-x) \gamma_\mu S_s^{fe'}(x)\big]\nonumber\\
	&+ 2\,A_2^{\ell} S_s^{aa'}(x) A_1^{\ell'} \widetilde S_u^{bb'}(x) A_1^{\ell} S_d^{cc'}(x) A_2^{\ell'}\,\mathrm{Tr}\big[\gamma_\alpha S_{s}^{e'e}(-x) \gamma_\mu S_s^{ef'}(x) \gamma_\beta S_{s}^{f'f}(-x) \gamma_\nu S_s^{fe'}(x)\big]\nonumber\\
	&- 2\,A_2^{\ell} S_s^{aa'}(x) A_1^{\ell'} \widetilde S_u^{bb'}(x) A_1^{\ell} S_d^{cc'}(x) A_2^{\ell'}\,\mathrm{Tr}\big[\gamma_\alpha S_{s}^{e'e}(-x) \gamma_\nu S_s^{ee'}(x)\big]\,\mathrm{Tr}\big[\gamma_\beta S_{s}^{f'f}(-x) \gamma_\mu S_s^{ff'}(x)\big]\nonumber\\
	&+ 2\,A_2^{\ell} S_s^{ae'}(x) \gamma_\alpha S_{s}^{e'e}(-x) \gamma_\mu S_s^{ea'}(x) A_1^{\ell'} \widetilde S_u^{bb'}(x) A_1^{\ell} S_d^{cc'}(x) A_2^{\ell'}\,\mathrm{Tr}\big[\gamma_\beta S_{s}^{f'f}(-x) \gamma_\nu S_s^{ff'}(x)\big]\nonumber\\
	&- 2\,A_2^{\ell} S_s^{ae'}(x) \gamma_\alpha S_{s}^{e'e}(-x) \gamma_\nu S_s^{ef'}(x) \gamma_\beta S_{s}^{f'f}(-x) \gamma_\mu S_s^{fa'}(x) A_1^{\ell'} \widetilde S_u^{bb'}(x) A_1^{\ell} S_d^{cc'}(x) A_2^{\ell'}\nonumber\\
	&- 2\,A_2^{\ell} S_s^{ae'}(x) \gamma_\alpha S_{s}^{e'e}(-x) \gamma_\mu S_s^{ef'}(x) \gamma_\beta S_{s}^{f'f}(-x) \gamma_\nu S_s^{fa'}(x) A_1^{\ell'} \widetilde S_u^{bb'}(x) A_1^{\ell} S_d^{cc'}(x) A_2^{\ell'}\nonumber\\
	&+ 2\,A_2^{\ell} S_s^{ae'}(x) \gamma_\alpha S_{s}^{e'e}(-x) \gamma_\nu S_s^{ea'}(x) A_1^{\ell'} \widetilde S_u^{bb'}(x) A_1^{\ell} S_d^{cc'}(x) A_2^{\ell'}\,\mathrm{Tr}\big[\gamma_\beta S_{s}^{f'f}(-x) \gamma_\mu S_s^{ff'}(x)\big]\nonumber\\
	&- 2\,A_2^{\ell} S_s^{ae'}(x) \gamma_\beta S_{s}^{e'e}(-x) \gamma_\nu S_s^{ef'}(x) \gamma_\alpha S_{s}^{f'f}(-x) \gamma_\mu S_s^{fa'}(x) A_1^{\ell'} \widetilde S_u^{bb'}(x) A_1^{\ell} S_d^{cc'}(x) A_2^{\ell'}\nonumber\\
	&+ 2\,A_2^{\ell} S_s^{ae'}(x) \gamma_\beta S_{s}^{e'e}(-x) \gamma_\mu S_s^{ea'}(x) A_1^{\ell'} \widetilde S_u^{bb'}(x) A_1^{\ell} S_d^{cc'}(x) A_2^{\ell'}\,\mathrm{Tr}\big[\gamma_\alpha S_{s}^{f'f}(-x) \gamma_\nu S_s^{ff'}(x)\big]\nonumber\\
	&+ 2\,A_2^{\ell} S_s^{ae'}(x) \gamma_\beta S_{s}^{e'e}(-x) \gamma_\nu S_s^{ea'}(x) A_1^{\ell'} \widetilde S_u^{bb'}(x) A_1^{\ell} S_d^{cc'}(x) A_2^{\ell'}\,\mathrm{Tr}\big[\gamma_\alpha S_{s}^{f'f}(-x) \gamma_\mu S_s^{ff'}(x)\big]\nonumber\\
	&- 2\,A_2^{\ell} S_s^{ae'}(x) \gamma_\beta S_{s}^{e'e}(-x) \gamma_\mu S_s^{ef'}(x) \gamma_\alpha S_{s}^{f'f}(-x) \gamma_\nu S_s^{fa'}(x) A_1^{\ell'} \widetilde S_u^{bb'}(x) A_1^{\ell} S_d^{cc'}(x) A_2^{\ell'}.
	\label{P12}
\end{align}
\allowdisplaybreaks
\begin{align}
	\mathcal P^{13}(x)=
	&- 2\,A_2^{\ell} S_s^{aa'}(x) A_1^{\ell'} \widetilde S_d^{bb'}(x) A_1^{\ell} S_u^{cc'}(x) A_2^{\ell'}\,\mathrm{Tr}\big[\gamma_\alpha S_{s}^{e'e}(-x) \gamma_\mu S_s^{ee'}(x)\big]\,\mathrm{Tr}\big[\gamma_\beta S_{s}^{f'f}(-x) \gamma_\nu S_s^{ff'}(x)\big]\nonumber\\
	&+ 2\,A_2^{\ell} S_s^{aa'}(x) A_1^{\ell'} \widetilde S_d^{bb'}(x) A_1^{\ell} S_u^{cc'}(x) A_2^{\ell'}\,\mathrm{Tr}\big[\gamma_\alpha S_{s}^{e'e}(-x) \gamma_\nu S_s^{ef'}(x) \gamma_\beta S_{s}^{f'f}(-x) \gamma_\mu S_s^{fe'}(x)\big]\nonumber\\
	&+ 2\,A_2^{\ell} S_s^{aa'}(x) A_1^{\ell'} \widetilde S_d^{bb'}(x) A_1^{\ell} S_u^{cc'}(x) A_2^{\ell'}\,\mathrm{Tr}\big[\gamma_\alpha S_{s}^{e'e}(-x) \gamma_\mu S_s^{ef'}(x) \gamma_\beta S_{s}^{f'f}(-x) \gamma_\nu S_s^{fe'}(x)\big]\nonumber\\
	&- 2\,A_2^{\ell} S_s^{aa'}(x) A_1^{\ell'} \widetilde S_d^{bb'}(x) A_1^{\ell} S_u^{cc'}(x) A_2^{\ell'}\,\mathrm{Tr}\big[\gamma_\alpha S_{s}^{e'e}(-x) \gamma_\nu S_s^{ee'}(x)\big]\,\mathrm{Tr}\big[\gamma_\beta S_{s}^{f'f}(-x) \gamma_\mu S_s^{ff'}(x)\big]\nonumber\\
	&+ 2\,A_2^{\ell} S_s^{ae'}(x) \gamma_\alpha S_{s}^{e'e}(-x) \gamma_\mu S_s^{ea'}(x) A_1^{\ell'} \widetilde S_d^{bb'}(x) A_1^{\ell} S_u^{cc'}(x) A_2^{\ell'}\,\mathrm{Tr}\big[\gamma_\beta S_{s}^{f'f}(-x) \gamma_\nu S_s^{ff'}(x)\big]\nonumber\\
	&- 2\,A_2^{\ell} S_s^{ae'}(x) \gamma_\alpha S_{s}^{e'e}(-x) \gamma_\nu S_s^{ef'}(x) \gamma_\beta S_{s}^{f'f}(-x) \gamma_\mu S_s^{fa'}(x) A_1^{\ell'} \widetilde S_d^{bb'}(x) A_1^{\ell} S_u^{cc'}(x) A_2^{\ell'}\nonumber\\
	&- 2\,A_2^{\ell} S_s^{ae'}(x) \gamma_\alpha S_{s}^{e'e}(-x) \gamma_\mu S_s^{ef'}(x) \gamma_\beta S_{s}^{f'f}(-x) \gamma_\nu S_s^{fa'}(x) A_1^{\ell'} \widetilde S_d^{bb'}(x) A_1^{\ell} S_u^{cc'}(x) A_2^{\ell'}\nonumber\\
	&+ 2\,A_2^{\ell} S_s^{ae'}(x) \gamma_\alpha S_{s}^{e'e}(-x) \gamma_\nu S_s^{ea'}(x) A_1^{\ell'} \widetilde S_d^{bb'}(x) A_1^{\ell} S_u^{cc'}(x) A_2^{\ell'}\,\mathrm{Tr}\big[\gamma_\beta S_{s}^{f'f}(-x) \gamma_\mu S_s^{ff'}(x)\big]\nonumber\\
	&- 2\,A_2^{\ell} S_s^{ae'}(x) \gamma_\beta S_{s}^{e'e}(-x) \gamma_\nu S_s^{ef'}(x) \gamma_\alpha S_{s}^{f'f}(-x) \gamma_\mu S_s^{fa'}(x) A_1^{\ell'} \widetilde S_d^{bb'}(x) A_1^{\ell} S_u^{cc'}(x) A_2^{\ell'}\nonumber\\
	&+ 2\,A_2^{\ell} S_s^{ae'}(x) \gamma_\beta S_{s}^{e'e}(-x) \gamma_\mu S_s^{ea'}(x) A_1^{\ell'} \widetilde S_d^{bb'}(x) A_1^{\ell} S_u^{cc'}(x) A_2^{\ell'}\,\mathrm{Tr}\big[\gamma_\alpha S_{s}^{f'f}(-x) \gamma_\nu S_s^{ff'}(x)\big]\nonumber\\
	&+ 2\,A_2^{\ell} S_s^{ae'}(x) \gamma_\beta S_{s}^{e'e}(-x) \gamma_\nu S_s^{ea'}(x) A_1^{\ell'} \widetilde S_d^{bb'}(x) A_1^{\ell} S_u^{cc'}(x) A_2^{\ell'}\,\mathrm{Tr}\big[\gamma_\alpha S_{s}^{f'f}(-x) \gamma_\mu S_s^{ff'}(x)\big]\nonumber\\
	&- 2\,A_2^{\ell} S_s^{ae'}(x) \gamma_\beta S_{s}^{e'e}(-x) \gamma_\mu S_s^{ef'}(x) \gamma_\alpha S_{s}^{f'f}(-x) \gamma_\nu S_s^{fa'}(x) A_1^{\ell'} \widetilde S_d^{bb'}(x) A_1^{\ell} S_u^{cc'}(x) A_2^{\ell'}.
	\label{P13}
\end{align}
\allowdisplaybreaks
\begin{align}
	\mathcal P^{21}(x)=
	&- 2\,A_2^{\ell} S_d^{aa'}(x) A_1^{\ell'} \widetilde S_u^{bb'}(x) A_1^{\ell} S_s^{cc'}(x) A_2^{\ell'}\,\mathrm{Tr}\big[\gamma_\alpha S_{s}^{e'e}(-x) \gamma_\mu S_s^{ee'}(x)\big]\,\mathrm{Tr}\big[\gamma_\beta S_{s}^{f'f}(-x) \gamma_\nu S_s^{ff'}(x)\big]\nonumber\\
	&+ 2\,A_2^{\ell} S_d^{aa'}(x) A_1^{\ell'} \widetilde S_u^{bb'}(x) A_1^{\ell} S_s^{cc'}(x) A_2^{\ell'}\,\mathrm{Tr}\big[\gamma_\alpha S_{s}^{e'e}(-x) \gamma_\nu S_s^{ef'}(x) \gamma_\beta S_{s}^{f'f}(-x) \gamma_\mu S_s^{fe'}(x)\big]\nonumber\\
	&+ 2\,A_2^{\ell} S_d^{aa'}(x) A_1^{\ell'} \widetilde S_u^{bb'}(x) A_1^{\ell} S_s^{cc'}(x) A_2^{\ell'}\,\mathrm{Tr}\big[\gamma_\alpha S_{s}^{e'e}(-x) \gamma_\mu S_s^{ef'}(x) \gamma_\beta S_{s}^{f'f}(-x) \gamma_\nu S_s^{fe'}(x)\big]\nonumber\\
	&- 2\,A_2^{\ell} S_d^{aa'}(x) A_1^{\ell'} \widetilde S_u^{bb'}(x) A_1^{\ell} S_s^{cc'}(x) A_2^{\ell'}\,\mathrm{Tr}\big[\gamma_\alpha S_{s}^{e'e}(-x) \gamma_\nu S_s^{ee'}(x)\big]\,\mathrm{Tr}\big[\gamma_\beta S_{s}^{f'f}(-x) \gamma_\mu S_s^{ff'}(x)\big]\nonumber\\
	&+ 2\,A_2^{\ell} S_d^{aa'}(x) A_1^{\ell'} \widetilde S_u^{bb'}(x) A_1^{\ell} S_s^{ce'}(x) \gamma_\alpha S_{s}^{e'e}(-x) \gamma_\mu S_s^{ec'}(x) A_2^{\ell'}\,\mathrm{Tr}\big[\gamma_\beta S_{s}^{f'f}(-x) \gamma_\nu S_s^{ff'}(x)\big]\nonumber\\
	&- 2\,A_2^{\ell} S_d^{aa'}(x) A_1^{\ell'} \widetilde S_u^{bb'}(x) A_1^{\ell} S_s^{ce'}(x) \gamma_\alpha S_{s}^{e'e}(-x) \gamma_\nu S_s^{ef'}(x) \gamma_\beta S_{s}^{f'f}(-x) \gamma_\mu S_s^{fc'}(x) A_2^{\ell'}\nonumber\\
	&- 2\,A_2^{\ell} S_d^{aa'}(x) A_1^{\ell'} \widetilde S_u^{bb'}(x) A_1^{\ell} S_s^{ce'}(x) \gamma_\alpha S_{s}^{e'e}(-x) \gamma_\mu S_s^{ef'}(x) \gamma_\beta S_{s}^{f'f}(-x) \gamma_\nu S_s^{fc'}(x) A_2^{\ell'}\nonumber\\
	&+ 2\,A_2^{\ell} S_d^{aa'}(x) A_1^{\ell'} \widetilde S_u^{bb'}(x) A_1^{\ell} S_s^{ce'}(x) \gamma_\alpha S_{s}^{e'e}(-x) \gamma_\nu S_s^{ec'}(x) A_2^{\ell'}\,\mathrm{Tr}\big[\gamma_\beta S_{s}^{f'f}(-x) \gamma_\mu S_s^{ff'}(x)\big]\nonumber\\
	&- 2\,A_2^{\ell} S_d^{aa'}(x) A_1^{\ell'} \widetilde S_u^{bb'}(x) A_1^{\ell} S_s^{ce'}(x) \gamma_\beta S_{s}^{e'e}(-x) \gamma_\nu S_s^{ef'}(x) \gamma_\alpha S_{s}^{f'f}(-x) \gamma_\mu S_s^{fc'}(x) A_2^{\ell'}\nonumber\\
	&+ 2\,A_2^{\ell} S_d^{aa'}(x) A_1^{\ell'} \widetilde S_u^{bb'}(x) A_1^{\ell} S_s^{ce'}(x) \gamma_\beta S_{s}^{e'e}(-x) \gamma_\mu S_s^{ec'}(x) A_2^{\ell'}\,\mathrm{Tr}\big[\gamma_\alpha S_{s}^{f'f}(-x) \gamma_\nu S_s^{ff'}(x)\big]\nonumber\\
	&+ 2\,A_2^{\ell} S_d^{aa'}(x) A_1^{\ell'} \widetilde S_u^{bb'}(x) A_1^{\ell} S_s^{ce'}(x) \gamma_\beta S_{s}^{e'e}(-x) \gamma_\nu S_s^{ec'}(x) A_2^{\ell'}\,\mathrm{Tr}\big[\gamma_\alpha S_{s}^{f'f}(-x) \gamma_\mu S_s^{ff'}(x)\big]\nonumber\\
	&- 2\,A_2^{\ell} S_d^{aa'}(x) A_1^{\ell'} \widetilde S_u^{bb'}(x) A_1^{\ell} S_s^{ce'}(x) \gamma_\beta S_{s}^{e'e}(-x) \gamma_\mu S_s^{ef'}(x) \gamma_\alpha S_{s}^{f'f}(-x) \gamma_\nu S_s^{fc'}(x) A_2^{\ell'}.
	\label{P21}
\end{align}
\allowdisplaybreaks
\begin{align}
	\mathcal P^{22}(x)=
	&- A_2^{\ell} S_d^{aa'}(x) A_2^{\ell'}\,\mathrm{Tr}\big[\gamma_\alpha S_{s}^{e'e}(-x) \gamma_\mu S_s^{ee'}(x)\big]\,\mathrm{Tr}\big[\gamma_\beta S_{s}^{f'f}(-x) \gamma_\nu S_s^{ff'}(x)\big]\,\mathrm{Tr}\big[A_1^{\ell} S_s^{bb'}(x) A_1^{\ell'} \widetilde S_u^{cc'}(x)\big]\nonumber\\
	&+ A_2^{\ell} S_d^{aa'}(x) A_2^{\ell'}\,\mathrm{Tr}\big[\gamma_\alpha S_{s}^{e'e}(-x) \gamma_\nu S_s^{ef'}(x) \gamma_\beta S_{s}^{f'f}(-x) \gamma_\mu S_s^{fe'}(x)\big]\,\mathrm{Tr}\big[A_1^{\ell} S_s^{bb'}(x) A_1^{\ell'} \widetilde S_u^{cc'}(x)\big]\nonumber\\
	&+ A_2^{\ell} S_d^{aa'}(x) A_2^{\ell'}\,\mathrm{Tr}\big[\gamma_\alpha S_{s}^{e'e}(-x) \gamma_\mu S_s^{ef'}(x) \gamma_\beta S_{s}^{f'f}(-x) \gamma_\nu S_s^{fe'}(x)\big]\,\mathrm{Tr}\big[A_1^{\ell} S_s^{bb'}(x) A_1^{\ell'} \widetilde S_u^{cc'}(x)\big]\nonumber\\
	&- A_2^{\ell} S_d^{aa'}(x) A_2^{\ell'}\,\mathrm{Tr}\big[\gamma_\alpha S_{s}^{e'e}(-x) \gamma_\nu S_s^{ee'}(x)\big]\,\mathrm{Tr}\big[\gamma_\beta S_{s}^{f'f}(-x) \gamma_\mu S_s^{ff'}(x)\big]\,\mathrm{Tr}\big[A_1^{\ell} S_s^{bb'}(x) A_1^{\ell'} \widetilde S_u^{cc'}(x)\big]\nonumber\\
	&+ A_2^{\ell} S_d^{aa'}(x) A_2^{\ell'}\,\mathrm{Tr}\big[\gamma_\beta S_{s}^{e'e}(-x) \gamma_\nu S_s^{ee'}(x)\big]\,\mathrm{Tr}\big[A_1^{\ell} S_s^{bf'}(x) \gamma_\alpha S_{s}^{f'f}(-x) \gamma_\mu S_s^{fb'}(x) A_1^{\ell'} \widetilde S_u^{cc'}(x)\big]\nonumber\\
	&- A_2^{\ell} S_d^{aa'}(x) A_2^{\ell'}\,\mathrm{Tr}\big[A_1^{\ell} S_s^{be'}(x) \gamma_\alpha S_{s}^{e'e}(-x) \gamma_\nu S_s^{ef'}(x) \gamma_\beta S_{s}^{f'f}(-x) \gamma_\mu S_s^{fb'}(x) A_1^{\ell'} \widetilde S_u^{cc'}(x)\big]\nonumber\\
	&- A_2^{\ell} S_d^{aa'}(x) A_2^{\ell'}\,\mathrm{Tr}\big[A_1^{\ell} S_s^{be'}(x) \gamma_\alpha S_{s}^{e'e}(-x) \gamma_\mu S_s^{ef'}(x) \gamma_\beta S_{s}^{f'f}(-x) \gamma_\nu S_s^{fb'}(x) A_1^{\ell'} \widetilde S_u^{cc'}(x)\big]\nonumber\\
	&+ A_2^{\ell} S_d^{aa'}(x) A_2^{\ell'}\,\mathrm{Tr}\big[\gamma_\beta S_{s}^{e'e}(-x) \gamma_\mu S_s^{ee'}(x)\big]\,\mathrm{Tr}\big[A_1^{\ell} S_s^{bf'}(x) \gamma_\alpha S_{s}^{f'f}(-x) \gamma_\nu S_s^{fb'}(x) A_1^{\ell'} \widetilde S_u^{cc'}(x)\big]\nonumber\\
	&- A_2^{\ell} S_d^{aa'}(x) A_2^{\ell'}\,\mathrm{Tr}\big[A_1^{\ell} S_s^{be'}(x) \gamma_\beta S_{s}^{e'e}(-x) \gamma_\nu S_s^{ef'}(x) \gamma_\alpha S_{s}^{f'f}(-x) \gamma_\mu S_s^{fb'}(x) A_1^{\ell'} \widetilde S_u^{cc'}(x)\big]\nonumber\\
	&+ A_2^{\ell} S_d^{aa'}(x) A_2^{\ell'}\,\mathrm{Tr}\big[\gamma_\alpha S_{s}^{e'e}(-x) \gamma_\nu S_s^{ee'}(x)\big]\,\mathrm{Tr}\big[A_1^{\ell} S_s^{bf'}(x) \gamma_\beta S_{s}^{f'f}(-x) \gamma_\mu S_s^{fb'}(x) A_1^{\ell'} \widetilde S_u^{cc'}(x)\big]\nonumber\\
	&+ A_2^{\ell} S_d^{aa'}(x) A_2^{\ell'}\,\mathrm{Tr}\big[\gamma_\alpha S_{s}^{e'e}(-x) \gamma_\mu S_s^{ee'}(x)\big]\,\mathrm{Tr}\big[A_1^{\ell} S_s^{bf'}(x) \gamma_\beta S_{s}^{f'f}(-x) \gamma_\nu S_s^{fb'}(x) A_1^{\ell'} \widetilde S_u^{cc'}(x)\big]\nonumber\\
	&- A_2^{\ell} S_d^{aa'}(x) A_2^{\ell'}\,\mathrm{Tr}\big[A_1^{\ell} S_s^{be'}(x) \gamma_\beta S_{s}^{e'e}(-x) \gamma_\mu S_s^{ef'}(x) \gamma_\alpha S_{s}^{f'f}(-x) \gamma_\nu S_s^{fb'}(x) A_1^{\ell'} \widetilde S_u^{cc'}(x)\big].
	\label{P22}
\end{align}
\allowdisplaybreaks
\begin{align}
	\mathcal P^{23}(x)=
	&+ A_2^{\ell} S_d^{aa'}(x) A_1^{\ell'} \widetilde S_s^{bb'}(x) A_1^{\ell} S_u^{cc'}(x) A_2^{\ell'}\,\mathrm{Tr}\big[\gamma_\alpha S_{s}^{e'e}(-x) \gamma_\mu S_s^{ee'}(x)\big]\,\mathrm{Tr}\big[\gamma_\beta S_{s}^{f'f}(-x) \gamma_\nu S_s^{ff'}(x)\big]\nonumber\\
	&- A_2^{\ell} S_d^{aa'}(x) A_1^{\ell'} \widetilde S_s^{bb'}(x) A_1^{\ell} S_u^{cc'}(x) A_2^{\ell'}\,\mathrm{Tr}\big[\gamma_\alpha S_{s}^{e'e}(-x) \gamma_\nu S_s^{ef'}(x) \gamma_\beta S_{s}^{f'f}(-x) \gamma_\mu S_s^{fe'}(x)\big]\nonumber\\
	&- A_2^{\ell} S_d^{aa'}(x) A_1^{\ell'} \widetilde S_s^{bb'}(x) A_1^{\ell} S_u^{cc'}(x) A_2^{\ell'}\,\mathrm{Tr}\big[\gamma_\alpha S_{s}^{e'e}(-x) \gamma_\mu S_s^{ef'}(x) \gamma_\beta S_{s}^{f'f}(-x) \gamma_\nu S_s^{fe'}(x)\big]\nonumber\\
	&+ A_2^{\ell} S_d^{aa'}(x) A_1^{\ell'} \widetilde S_s^{bb'}(x) A_1^{\ell} S_u^{cc'}(x) A_2^{\ell'}\,\mathrm{Tr}\big[\gamma_\alpha S_{s}^{e'e}(-x) \gamma_\nu S_s^{ee'}(x)\big]\,\mathrm{Tr}\big[\gamma_\beta S_{s}^{f'f}(-x) \gamma_\mu S_s^{ff'}(x)\big]\nonumber\\
	&- A_2^{\ell} S_d^{aa'}(x) A_1^{\ell'} \widetilde S_s^{eb'}(x) \gamma_\mu \widetilde S_{s}^{e'e}(-x) \gamma_\alpha \widetilde S_s^{be'}(x) A_1^{\ell} S_u^{cc'}(x) A_2^{\ell'}\,\mathrm{Tr}\big[\gamma_\beta S_{s}^{f'f}(-x) \gamma_\nu S_s^{ff'}(x)\big]\nonumber\\
	&+ A_2^{\ell} S_d^{aa'}(x) A_1^{\ell'} \widetilde S_s^{eb'}(x) \gamma_\mu \widetilde S_{s}^{e'e}(-x) \gamma_\beta \widetilde S_s^{fe'}(x) \gamma_\nu \widetilde S_{s}^{f'f}(-x) \gamma_\alpha \widetilde S_s^{bf'}(x) A_1^{\ell} S_u^{cc'}(x) A_2^{\ell'}\nonumber\\
	&+ A_2^{\ell} S_d^{aa'}(x) A_1^{\ell'} \widetilde S_s^{eb'}(x) \gamma_\nu \widetilde S_{s}^{e'e}(-x) \gamma_\beta \widetilde S_s^{fe'}(x) \gamma_\mu \widetilde S_{s}^{f'f}(-x) \gamma_\alpha \widetilde S_s^{bf'}(x) A_1^{\ell} S_u^{cc'}(x) A_2^{\ell'}\nonumber\\
	&- A_2^{\ell} S_d^{aa'}(x) A_1^{\ell'} \widetilde S_s^{eb'}(x) \gamma_\nu \widetilde S_{s}^{e'e}(-x) \gamma_\alpha \widetilde S_s^{be'}(x) A_1^{\ell} S_u^{cc'}(x) A_2^{\ell'}\,\mathrm{Tr}\big[\gamma_\beta S_{s}^{f'f}(-x) \gamma_\mu S_s^{ff'}(x)\big]\nonumber\\
	&+ A_2^{\ell} S_d^{aa'}(x) A_1^{\ell'} \widetilde S_s^{eb'}(x) \gamma_\mu \widetilde S_{s}^{e'e}(-x) \gamma_\alpha \widetilde S_s^{fe'}(x) \gamma_\nu \widetilde S_{s}^{f'f}(-x) \gamma_\beta \widetilde S_s^{bf'}(x) A_1^{\ell} S_u^{cc'}(x) A_2^{\ell'}\nonumber\\
	&- A_2^{\ell} S_d^{aa'}(x) A_1^{\ell'} \widetilde S_s^{eb'}(x) \gamma_\mu \widetilde S_{s}^{e'e}(-x) \gamma_\beta \widetilde S_s^{be'}(x) A_1^{\ell} S_u^{cc'}(x) A_2^{\ell'}\,\mathrm{Tr}\big[\gamma_\alpha S_{s}^{f'f}(-x) \gamma_\nu S_s^{ff'}(x)\big]\nonumber\\
	&- A_2^{\ell} S_d^{aa'}(x) A_1^{\ell'} \widetilde S_s^{eb'}(x) \gamma_\nu \widetilde S_{s}^{e'e}(-x) \gamma_\beta \widetilde S_s^{be'}(x) A_1^{\ell} S_u^{cc'}(x) A_2^{\ell'}\,\mathrm{Tr}\big[\gamma_\alpha S_{s}^{f'f}(-x) \gamma_\mu S_s^{ff'}(x)\big]\nonumber\\
	&+ A_2^{\ell} S_d^{aa'}(x) A_1^{\ell'} \widetilde S_s^{eb'}(x) \gamma_\nu \widetilde S_{s}^{e'e}(-x) \gamma_\alpha \widetilde S_s^{fe'}(x) \gamma_\mu \widetilde S_{s}^{f'f}(-x) \gamma_\beta \widetilde S_s^{bf'}(x) A_1^{\ell} S_u^{cc'}(x) A_2^{\ell'}.
	\label{P23}
\end{align}
\allowdisplaybreaks
\begin{align}
	\mathcal P^{31}(x)=
	&- 2\,A_2^{\ell} S_u^{aa'}(x) A_1^{\ell'} \widetilde S_d^{bb'}(x) A_1^{\ell} S_s^{cc'}(x) A_2^{\ell'}\,\mathrm{Tr}\big[\gamma_\alpha S_{s}^{e'e}(-x) \gamma_\mu S_s^{ee'}(x)\big]\,\mathrm{Tr}\big[\gamma_\beta S_{s}^{f'f}(-x) \gamma_\nu S_s^{ff'}(x)\big]\nonumber\\
	&+ 2\,A_2^{\ell} S_u^{aa'}(x) A_1^{\ell'} \widetilde S_d^{bb'}(x) A_1^{\ell} S_s^{cc'}(x) A_2^{\ell'}\,\mathrm{Tr}\big[\gamma_\alpha S_{s}^{e'e}(-x) \gamma_\nu S_s^{ef'}(x) \gamma_\beta S_{s}^{f'f}(-x) \gamma_\mu S_s^{fe'}(x)\big]\nonumber\\
	&+ 2\,A_2^{\ell} S_u^{aa'}(x) A_1^{\ell'} \widetilde S_d^{bb'}(x) A_1^{\ell} S_s^{cc'}(x) A_2^{\ell'}\,\mathrm{Tr}\big[\gamma_\alpha S_{s}^{e'e}(-x) \gamma_\mu S_s^{ef'}(x) \gamma_\beta S_{s}^{f'f}(-x) \gamma_\nu S_s^{fe'}(x)\big]\nonumber\\
	&- 2\,A_2^{\ell} S_u^{aa'}(x) A_1^{\ell'} \widetilde S_d^{bb'}(x) A_1^{\ell} S_s^{cc'}(x) A_2^{\ell'}\,\mathrm{Tr}\big[\gamma_\alpha S_{s}^{e'e}(-x) \gamma_\nu S_s^{ee'}(x)\big]\,\mathrm{Tr}\big[\gamma_\beta S_{s}^{f'f}(-x) \gamma_\mu S_s^{ff'}(x)\big]\nonumber\\
	&+ 2\,A_2^{\ell} S_u^{aa'}(x) A_1^{\ell'} \widetilde S_d^{bb'}(x) A_1^{\ell} S_s^{ce'}(x) \gamma_\alpha S_{s}^{e'e}(-x) \gamma_\mu S_s^{ec'}(x) A_2^{\ell'}\,\mathrm{Tr}\big[\gamma_\beta S_{s}^{f'f}(-x) \gamma_\nu S_s^{ff'}(x)\big]\nonumber\\
	&- 2\,A_2^{\ell} S_u^{aa'}(x) A_1^{\ell'} \widetilde S_d^{bb'}(x) A_1^{\ell} S_s^{ce'}(x) \gamma_\alpha S_{s}^{e'e}(-x) \gamma_\nu S_s^{ef'}(x) \gamma_\beta S_{s}^{f'f}(-x) \gamma_\mu S_s^{fc'}(x) A_2^{\ell'}\nonumber\\
	&- 2\,A_2^{\ell} S_u^{aa'}(x) A_1^{\ell'} \widetilde S_d^{bb'}(x) A_1^{\ell} S_s^{ce'}(x) \gamma_\alpha S_{s}^{e'e}(-x) \gamma_\mu S_s^{ef'}(x) \gamma_\beta S_{s}^{f'f}(-x) \gamma_\nu S_s^{fc'}(x) A_2^{\ell'}\nonumber\\
	&+ 2\,A_2^{\ell} S_u^{aa'}(x) A_1^{\ell'} \widetilde S_d^{bb'}(x) A_1^{\ell} S_s^{ce'}(x) \gamma_\alpha S_{s}^{e'e}(-x) \gamma_\nu S_s^{ec'}(x) A_2^{\ell'}\,\mathrm{Tr}\big[\gamma_\beta S_{s}^{f'f}(-x) \gamma_\mu S_s^{ff'}(x)\big]\nonumber\\
	&- 2\,A_2^{\ell} S_u^{aa'}(x) A_1^{\ell'} \widetilde S_d^{bb'}(x) A_1^{\ell} S_s^{ce'}(x) \gamma_\beta S_{s}^{e'e}(-x) \gamma_\nu S_s^{ef'}(x) \gamma_\alpha S_{s}^{f'f}(-x) \gamma_\mu S_s^{fc'}(x) A_2^{\ell'}\nonumber\\
	&+ 2\,A_2^{\ell} S_u^{aa'}(x) A_1^{\ell'} \widetilde S_d^{bb'}(x) A_1^{\ell} S_s^{ce'}(x) \gamma_\beta S_{s}^{e'e}(-x) \gamma_\mu S_s^{ec'}(x) A_2^{\ell'}\,\mathrm{Tr}\big[\gamma_\alpha S_{s}^{f'f}(-x) \gamma_\nu S_s^{ff'}(x)\big]\nonumber\\
	&+ 2\,A_2^{\ell} S_u^{aa'}(x) A_1^{\ell'} \widetilde S_d^{bb'}(x) A_1^{\ell} S_s^{ce'}(x) \gamma_\beta S_{s}^{e'e}(-x) \gamma_\nu S_s^{ec'}(x) A_2^{\ell'}\,\mathrm{Tr}\big[\gamma_\alpha S_{s}^{f'f}(-x) \gamma_\mu S_s^{ff'}(x)\big]\nonumber\\
	&- 2\,A_2^{\ell} S_u^{aa'}(x) A_1^{\ell'} \widetilde S_d^{bb'}(x) A_1^{\ell} S_s^{ce'}(x) \gamma_\beta S_{s}^{e'e}(-x) \gamma_\mu S_s^{ef'}(x) \gamma_\alpha S_{s}^{f'f}(-x) \gamma_\nu S_s^{fc'}(x) A_2^{\ell'}.
	\label{P31}
\end{align}
\allowdisplaybreaks
\begin{align}
	\mathcal P^{32}(x)=
	&+ A_2^{\ell} S_u^{aa'}(x) A_1^{\ell'} \widetilde S_s^{bb'}(x) A_1^{\ell} S_d^{cc'}(x) A_2^{\ell'}\,\mathrm{Tr}\big[\gamma_\alpha S_{s}^{e'e}(-x) \gamma_\mu S_s^{ee'}(x)\big]\,\mathrm{Tr}\big[\gamma_\beta S_{s}^{f'f}(-x) \gamma_\nu S_s^{ff'}(x)\big]\nonumber\\
	&- A_2^{\ell} S_u^{aa'}(x) A_1^{\ell'} \widetilde S_s^{bb'}(x) A_1^{\ell} S_d^{cc'}(x) A_2^{\ell'}\,\mathrm{Tr}\big[\gamma_\alpha S_{s}^{e'e}(-x) \gamma_\nu S_s^{ef'}(x) \gamma_\beta S_{s}^{f'f}(-x) \gamma_\mu S_s^{fe'}(x)\big]\nonumber\\
	&- A_2^{\ell} S_u^{aa'}(x) A_1^{\ell'} \widetilde S_s^{bb'}(x) A_1^{\ell} S_d^{cc'}(x) A_2^{\ell'}\,\mathrm{Tr}\big[\gamma_\alpha S_{s}^{e'e}(-x) \gamma_\mu S_s^{ef'}(x) \gamma_\beta S_{s}^{f'f}(-x) \gamma_\nu S_s^{fe'}(x)\big]\nonumber\\
	&+ A_2^{\ell} S_u^{aa'}(x) A_1^{\ell'} \widetilde S_s^{bb'}(x) A_1^{\ell} S_d^{cc'}(x) A_2^{\ell'}\,\mathrm{Tr}\big[\gamma_\alpha S_{s}^{e'e}(-x) \gamma_\nu S_s^{ee'}(x)\big]\,\mathrm{Tr}\big[\gamma_\beta S_{s}^{f'f}(-x) \gamma_\mu S_s^{ff'}(x)\big]\nonumber\\
	&- A_2^{\ell} S_u^{aa'}(x) A_1^{\ell'} \widetilde S_s^{eb'}(x) \gamma_\mu \widetilde S_{s}^{e'e}(-x) \gamma_\alpha \widetilde S_s^{be'}(x) A_1^{\ell} S_d^{cc'}(x) A_2^{\ell'}\,\mathrm{Tr}\big[\gamma_\beta S_{s}^{f'f}(-x) \gamma_\nu S_s^{ff'}(x)\big]\nonumber\\
	&+ A_2^{\ell} S_u^{aa'}(x) A_1^{\ell'} \widetilde S_s^{eb'}(x) \gamma_\mu \widetilde S_{s}^{e'e}(-x) \gamma_\beta \widetilde S_s^{fe'}(x) \gamma_\nu \widetilde S_{s}^{f'f}(-x) \gamma_\alpha \widetilde S_s^{bf'}(x) A_1^{\ell} S_d^{cc'}(x) A_2^{\ell'}\nonumber\\
	&+ A_2^{\ell} S_u^{aa'}(x) A_1^{\ell'} \widetilde S_s^{eb'}(x) \gamma_\nu \widetilde S_{s}^{e'e}(-x) \gamma_\beta \widetilde S_s^{fe'}(x) \gamma_\mu \widetilde S_{s}^{f'f}(-x) \gamma_\alpha \widetilde S_s^{bf'}(x) A_1^{\ell} S_d^{cc'}(x) A_2^{\ell'}\nonumber\\
	&- A_2^{\ell} S_u^{aa'}(x) A_1^{\ell'} \widetilde S_s^{eb'}(x) \gamma_\nu \widetilde S_{s}^{e'e}(-x) \gamma_\alpha \widetilde S_s^{be'}(x) A_1^{\ell} S_d^{cc'}(x) A_2^{\ell'}\,\mathrm{Tr}\big[\gamma_\beta S_{s}^{f'f}(-x) \gamma_\mu S_s^{ff'}(x)\big]\nonumber\\
	&+ A_2^{\ell} S_u^{aa'}(x) A_1^{\ell'} \widetilde S_s^{eb'}(x) \gamma_\mu \widetilde S_{s}^{e'e}(-x) \gamma_\alpha \widetilde S_s^{fe'}(x) \gamma_\nu \widetilde S_{s}^{f'f}(-x) \gamma_\beta \widetilde S_s^{bf'}(x) A_1^{\ell} S_d^{cc'}(x) A_2^{\ell'}\nonumber\\
	&- A_2^{\ell} S_u^{aa'}(x) A_1^{\ell'} \widetilde S_s^{eb'}(x) \gamma_\mu \widetilde S_{s}^{e'e}(-x) \gamma_\beta \widetilde S_s^{be'}(x) A_1^{\ell} S_d^{cc'}(x) A_2^{\ell'}\,\mathrm{Tr}\big[\gamma_\alpha S_{s}^{f'f}(-x) \gamma_\nu S_s^{ff'}(x)\big]\nonumber\\
	&- A_2^{\ell} S_u^{aa'}(x) A_1^{\ell'} \widetilde S_s^{eb'}(x) \gamma_\nu \widetilde S_{s}^{e'e}(-x) \gamma_\beta \widetilde S_s^{be'}(x) A_1^{\ell} S_d^{cc'}(x) A_2^{\ell'}\,\mathrm{Tr}\big[\gamma_\alpha S_{s}^{f'f}(-x) \gamma_\mu S_s^{ff'}(x)\big]\nonumber\\
	&+ A_2^{\ell} S_u^{aa'}(x) A_1^{\ell'} \widetilde S_s^{eb'}(x) \gamma_\nu \widetilde S_{s}^{e'e}(-x) \gamma_\alpha \widetilde S_s^{fe'}(x) \gamma_\mu \widetilde S_{s}^{f'f}(-x) \gamma_\beta \widetilde S_s^{bf'}(x) A_1^{\ell} S_d^{cc'}(x) A_2^{\ell'}.
	\label{P32}
\end{align}
\allowdisplaybreaks
\begin{align}
	\mathcal P^{33}(x)=
	&- A_2^{\ell} S_u^{aa'}(x) A_2^{\ell'}\,\mathrm{Tr}\big[\gamma_\alpha S_{s}^{e'e}(-x) \gamma_\mu S_s^{ee'}(x)\big]\,\mathrm{Tr}\big[\gamma_\beta S_{s}^{f'f}(-x) \gamma_\nu S_s^{ff'}(x)\big]\,\mathrm{Tr}\big[A_1^{\ell} S_d^{bb'}(x) A_1^{\ell'} \widetilde S_s^{cc'}(x)\big]\nonumber\\
	&+ A_2^{\ell} S_u^{aa'}(x) A_2^{\ell'}\,\mathrm{Tr}\big[\gamma_\alpha S_{s}^{e'e}(-x) \gamma_\nu S_s^{ef'}(x) \gamma_\beta S_{s}^{f'f}(-x) \gamma_\mu S_s^{fe'}(x)\big]\,\mathrm{Tr}\big[A_1^{\ell} S_d^{bb'}(x) A_1^{\ell'} \widetilde S_s^{cc'}(x)\big]\nonumber\\
	&+ A_2^{\ell} S_u^{aa'}(x) A_2^{\ell'}\,\mathrm{Tr}\big[\gamma_\alpha S_{s}^{e'e}(-x) \gamma_\mu S_s^{ef'}(x) \gamma_\beta S_{s}^{f'f}(-x) \gamma_\nu S_s^{fe'}(x)\big]\,\mathrm{Tr}\big[A_1^{\ell} S_d^{bb'}(x) A_1^{\ell'} \widetilde S_s^{cc'}(x)\big]\nonumber\\
	&- A_2^{\ell} S_u^{aa'}(x) A_2^{\ell'}\,\mathrm{Tr}\big[\gamma_\alpha S_{s}^{e'e}(-x) \gamma_\nu S_s^{ee'}(x)\big]\,\mathrm{Tr}\big[\gamma_\beta S_{s}^{f'f}(-x) \gamma_\mu S_s^{ff'}(x)\big]\,\mathrm{Tr}\big[A_1^{\ell} S_d^{bb'}(x) A_1^{\ell'} \widetilde S_s^{cc'}(x)\big]\nonumber\\
	&+ A_2^{\ell} S_u^{aa'}(x) A_2^{\ell'}\,\mathrm{Tr}\big[\gamma_\beta S_{s}^{e'e}(-x) \gamma_\nu S_s^{ee'}(x)\big]\,\mathrm{Tr}\big[A_1^{\ell} S_s^{bf'}(x) \gamma_\alpha S_{s}^{f'f}(-x) \gamma_\mu S_s^{fb'}(x) A_1^{\ell'} \widetilde S_d^{cc'}(x)\big]\nonumber\\
	&- A_2^{\ell} S_u^{aa'}(x) A_2^{\ell'}\,\mathrm{Tr}\big[A_1^{\ell} S_s^{be'}(x) \gamma_\alpha S_{s}^{e'e}(-x) \gamma_\nu S_s^{ef'}(x) \gamma_\beta S_{s}^{f'f}(-x) \gamma_\mu S_s^{fb'}(x) A_1^{\ell'} \widetilde S_d^{cc'}(x)\big]\nonumber\\
	&- A_2^{\ell} S_u^{aa'}(x) A_2^{\ell'}\,\mathrm{Tr}\big[A_1^{\ell} S_s^{be'}(x) \gamma_\alpha S_{s}^{e'e}(-x) \gamma_\mu S_s^{ef'}(x) \gamma_\beta S_{s}^{f'f}(-x) \gamma_\nu S_s^{fb'}(x) A_1^{\ell'} \widetilde S_d^{cc'}(x)\big]\nonumber\\
	&+ A_2^{\ell} S_u^{aa'}(x) A_2^{\ell'}\,\mathrm{Tr}\big[\gamma_\beta S_{s}^{e'e}(-x) \gamma_\mu S_s^{ee'}(x)\big]\,\mathrm{Tr}\big[A_1^{\ell} S_s^{bf'}(x) \gamma_\alpha S_{s}^{f'f}(-x) \gamma_\nu S_s^{fb'}(x) A_1^{\ell'} \widetilde S_d^{cc'}(x)\big]\nonumber\\
	&- A_2^{\ell} S_u^{aa'}(x) A_2^{\ell'}\,\mathrm{Tr}\big[A_1^{\ell} S_s^{be'}(x) \gamma_\beta S_{s}^{e'e}(-x) \gamma_\nu S_s^{ef'}(x) \gamma_\alpha S_{s}^{f'f}(-x) \gamma_\mu S_s^{fb'}(x) A_1^{\ell'} \widetilde S_d^{cc'}(x)\big]\nonumber\\
	&+ A_2^{\ell} S_u^{aa'}(x) A_2^{\ell'}\,\mathrm{Tr}\big[\gamma_\alpha S_{s}^{e'e}(-x) \gamma_\nu S_s^{ee'}(x)\big]\,\mathrm{Tr}\big[A_1^{\ell} S_s^{bf'}(x) \gamma_\beta S_{s}^{f'f}(-x) \gamma_\mu S_s^{fb'}(x) A_1^{\ell'} \widetilde S_d^{cc'}(x)\big]\nonumber\\
	&+ A_2^{\ell} S_u^{aa'}(x) A_2^{\ell'}\,\mathrm{Tr}\big[\gamma_\alpha S_{s}^{e'e}(-x) \gamma_\mu S_s^{ee'}(x)\big]\,\mathrm{Tr}\big[A_1^{\ell} S_s^{bf'}(x) \gamma_\beta S_{s}^{f'f}(-x) \gamma_\nu S_s^{fb'}(x) A_1^{\ell'} \widetilde S_d^{cc'}(x)\big]\nonumber\\
	&- A_2^{\ell} S_u^{aa'}(x) A_2^{\ell'}\,\mathrm{Tr}\big[A_1^{\ell} S_s^{be'}(x) \gamma_\beta S_{s}^{e'e}(-x) \gamma_\mu S_s^{ef'}(x) \gamma_\alpha S_{s}^{f'f}(-x) \gamma_\nu S_s^{fb'}(x) A_1^{\ell'} \widetilde S_d^{cc'}(x)\big].
	\label{P33}
\end{align}
The traces appearing in $\mathcal P^{ij}(x)$ are taken over Dirac indices; they are Dirac scalars that still carry Lorentz indices. They arise from closed fermion lines: the $\bar ss$ loops formed by the vertices of the $\phi$ currents, which may be merged into a single longer loop when the two $\phi$ vertices are exchanged, and the closed chains formed by the diquarks of $\eta_\Lambda$ and $\bar\eta_\Lambda$, which in the exchange terms may also contain $\phi$ vertices.

In Eqs.~\eqref{P11}--\eqref{P33}, $S_q^{ab}(x)$ with $q=u,d,s$ denotes the light-quark propagator, while $\widetilde S_q^{ab}(x)=C\big[S_q^{ab}(x)\big]^T C$ denotes the charge-conjugated quark propagator. The propagator $S_s^{ab}(-x)$ describes the contraction of the field $\bar s(x)$ with $s(0)$, i.e.\ the $\bar s$ lines of the $\phi$ currents.
The light-quark propagator is given by~\cite{Agaev:2020zad, Asmaee:2025elo}
\begin{align}
	S_q^{ab}(x)&=\frac{i\slashed x}{2\pi^2x^4}\,\delta^{ab}-\frac{m_q}{4\pi^2x^2}\,\delta^{ab}-\frac{\langle\bar qq\rangle}{12}\Big(1-\frac{im_q\slashed x}{4}\Big)\delta^{ab}-\frac{x^2}{192}\,m_0^2\langle\bar qq\rangle\Big(1-\frac{im_q\slashed x}{6}\Big)\delta^{ab}\nonumber\\
	&-\frac{ig_sG^{\alpha\beta}_{ab}}{32\pi^2x^2}\big(\slashed x\,\sigma_{\alpha\beta}+\sigma_{\alpha\beta}\,\slashed x\big)-\frac{ix^2\slashed x}{7776}\,g_s^2\langle\bar qq\rangle^2\delta^{ab}-\frac{x^4\langle\bar qq\rangle\langle g_s^2G^2\rangle}{27648}\,\delta^{ab}+\cdots,
	\label{eq:prop}
\end{align}
where $G^{\alpha\beta}_{ab}=G_A^{\alpha\beta}t^A_{ab}$, where $t^A=\lambda^A/2$ are the generators of the $SU(3)$ color group, and $m_0^2\langle\bar qq\rangle=\langle\bar qg_s\sigma Gq\rangle$ denotes the mixed quark-gluon condensate. The first two terms in Eq.~\eqref{eq:prop} represent the perturbative part of the quark propagator, while the next two terms describe the contributions from the quark and mixed quark-gluon condensates, including their respective quark-mass corrections. The term proportional to $G^{\alpha\beta}_{ab}$ accounts for the emission of a single gluon from the quark line. The last two terms arise from the four-quark condensate and the product of the quark and gluon condensates, respectively, with vacuum saturation applied to the corresponding higher-dimensional operators.

Equation~\eqref{eq:prop} is used for all three quark flavours, with $m_u=m_d=0$, while the strange-quark mass $m_s$ is retained up to first order throughout the correlation function. Accordingly, terms of order $m_s^2$ and higher are neglected. The quark and mixed quark-gluon condensates are taken to be flavour dependent, with $\langle\bar uu\rangle=\langle\bar dd\rangle\equiv\langle\bar qq\rangle\neq\langle\bar ss\rangle$, and the same flavour dependence is assumed for the mixed condensates. Gluon fields arising from different propagators are averaged in pairs according to~\cite{Asmaee:2025elo, Asmaee:2026wrk, Asmaee:2026nhr}
\begin{align}
	\langle g_s^2G^A_{\alpha\beta}G^B_{\mu\nu}\rangle
	=\frac{\delta^{AB}}{96}\,\langle g_s^2G^2\rangle
	\big(g_{\alpha\mu}g_{\beta\nu}-g_{\alpha\nu}g_{\beta\mu}\big),
\end{align}
while triple-gluon contributions are expressed in terms of the condensate $\langle g_s^3G^3\rangle$. Four-gluon contributions are factorized into products of two-gluon averages. Contributions involving five or more gluon fields are neglected. 
All terms with condensate dimension $D\leq 15$ are retained in the OPE; the powers of $m_s$ multiplying the condensates are not counted in $D$ (so terms of total mass dimension up to 16 appear).

Each term in Eqs.~\eqref{P11} -- \eqref{P33} contains seven quark propagators connecting the points $x$ and $0$: five propagators $S_q^{ab}(x)$, corresponding to the $u$, $d$, and three $s$ quark lines, and two propagators $S_s^{ab}(-x)$, corresponding to the two $\bar{s}$ fields in $J_{\mu\nu}(x)$. The quark fields appearing in the diquark structures of $\eta_\Lambda$ and $\bar\eta_\Lambda$ are represented by the charge-conjugated propagator $\widetilde S_q^{ab}(x)$. Contractions between fields belonging to the same current, which are located at the same space-time point, are excluded. This corresponds to treating the interpolating currents as normal-ordered operators and excludes contributions associated with the mixing of the heptaquark current with lower-dimensional operators.

\section{Spectral densities}\label{appA}	
The spectral densities corresponding to the two invariant amplitudes $\Pi_1^{\mathrm{QCD}}(p^2)$ and $\Pi_2^{\mathrm{QCD}}(p^2)$ introduced in Eq.~\eqref{eq:OPE_structures} are given below up to condensate dimension $D=8$ (with $m_s$ not counted in $D$), while the contributions with $D=9$--$15$ are represented by the ellipses.

The spectral density $\rho_1(s)$ corresponding to the Lorentz structure
$\big(g_{\mu\alpha}g_{\nu\beta}+g_{\mu\beta}g_{\nu\alpha}\big)\slashed p$
is given by
\allowdisplaybreaks
\begin{align}
\rho_1(s)&=\frac{1}{2^{34}\,3^{7}\,5\,7^{2}\,\pi^{12}}\,\big(31+10\beta+31\beta^2\big)\,s^{8}\nonumber\\&+\frac{1}{2^{26}\,3^{7}\,5^{2}\,7\,\pi^{10}}\,\big(799+490\beta+799\beta^2\big)\,\langle\bar ss\rangle\,m_s\,s^{6}\nonumber\\&+\frac{1}{2^{23}\,3^{7}\,5^{2}\,7\,\pi^{10}}\,\big(1+4\beta-5\beta^2\big)\,\langle\bar qq\rangle\,m_s\,s^{6}\nonumber\\&-\frac{1}{2^{31}\,3^{8}\,5^{3}\,7\,\pi^{12}}\,\big(2417+134\beta+2417\beta^2\big)\,\langle g_s^2G^2\rangle\,s^{6}\nonumber\\&-\frac{1}{2^{27}\,3^{7}\,5^{2}\,\pi^{10}}\,\big(1087+1138\beta+1087\beta^2\big)\,\langle\bar sg_s\sigma Gs\rangle\,m_s\,s^{5}\nonumber\\&-\frac{1}{2^{24}\,3^{6}\,5^{2}\,\pi^{10}}\,\big(1+4\beta-5\beta^2\big)\,\langle\bar qg_s\sigma Gq\rangle\,m_s\,s^{5}\nonumber\\&+\frac{11}{2^{32}\,3^{7}\,5^{2}\,\pi^{12}}\,\big(1-2\beta+\beta^2\big)\,\langle g_s^3G^3\rangle\,s^{5}\nonumber\\&+\frac{1}{2^{24}\,3^{7}\,5^{2}\,\pi^{8}}\,\big(671-46\beta+671\beta^2\big)\,\langle\bar ss\rangle^{2}\,s^{5}\nonumber\\&+\frac{1}{2^{23}\,3^{10}\,\pi^{10}}\,\big(31+10\beta+31\beta^2\big)\,\langle\bar ss\rangle^{2}\,g_s^{2}\,s^{5}\nonumber\\&-\frac{1}{2^{20}\,3^{7}\,5^{2}\,\pi^{8}}\,\big(1+4\beta-5\beta^2\big)\,\langle\bar qq\rangle\,\langle\bar ss\rangle\,s^{5}\nonumber\\&-\frac{1}{2^{24}\,3^{7}\,5\,\pi^{8}}\,\big(217-50\beta-167\beta^2\big)\,\langle\bar qq\rangle^{2}\,s^{5}\nonumber\\&+\frac{1}{2^{22}\,3^{10}\,5\,\pi^{10}}\,\big(31+10\beta+31\beta^2\big)\,\langle\bar qq\rangle^{2}\,g_s^{2}\,s^{5}\nonumber\\&+\frac{1}{2^{30}\,3^{6}\,5\,7\,\pi^{10}}\,\big(18307+16594\beta+18307\beta^2\big)\,\langle\bar ss\rangle\,\langle g_s^2G^2\rangle\,m_s\,s^{4}\nonumber\\&+\frac{1}{2^{27}\,3^{6}\,5\,7\,\pi^{10}}\,\big(1129-2108\beta+979\beta^2\big)\,\langle\bar qq\rangle\,\langle g_s^2G^2\rangle\,m_s\,s^{4}\nonumber\\&-\frac{1}{2^{36}\,3^{7}\,5\,7\,\pi^{12}}\,\big(59203+33010\beta+59203\beta^2\big)\,\langle g_s^2G^2\rangle^{2}\,s^{4}\nonumber\\&-\frac{1}{2^{24}\,3^{3}\,5\,7\,\pi^{8}}\,\big(199-14\beta+199\beta^2\big)\,\langle\bar ss\rangle\,\langle\bar sg_s\sigma Gs\rangle\,s^{4}\nonumber\\&+\frac{1}{2^{23}\,3^{3}\,5\,7\,\pi^{8}}\,\big(1+4\beta-5\beta^2\big)\,\langle\bar qg_s\sigma Gq\rangle\,\langle\bar ss\rangle\,s^{4}\nonumber\\&+\frac{1}{2^{23}\,3^{3}\,5\,7\,\pi^{8}}\,\big(1+4\beta-5\beta^2\big)\,\langle\bar qq\rangle\,\langle\bar sg_s\sigma Gs\rangle\,s^{4}\nonumber\\&+\frac{1}{2^{23}\,3^{4}\,7\,\pi^{8}}\,\big(95-22\beta-73\beta^2\big)\,\langle\bar qq\rangle\,\langle\bar qg_s\sigma Gq\rangle\,s^{4}+\dots
	\label{eq:rho1}
	\end{align}
	The spectral density $\rho_2(s)$ corresponding to the Lorentz structure
	$\big(g_{\mu\alpha}g_{\nu\beta}+g_{\mu\beta}g_{\nu\alpha}\big)\mathbb{1}$
	is given by
	\allowdisplaybreaks
	\begin{align}
		\rho_2(s)&=-\frac{1}{2^{32}\,3^{3}\,5^{2}\,7^{2}\,11\,\pi^{12}}\,\big(13-10\beta-3\beta^2\big)\,m_s\,s^{8}\nonumber\\&+\frac{1}{2^{25}\,3^{4}\,5^{3}\,7^{2}\,\pi^{10}}\,\big(13-10\beta-3\beta^2\big)\,\langle\bar ss\rangle\,s^{7}\nonumber\\&+\frac{1}{2^{23}\,3^{5}\,5^{2}\,7^{2}\,\pi^{10}}\,\big(1+4\beta-5\beta^2\big)\,\langle\bar qq\rangle\,s^{7}\nonumber\\&+\frac{1}{2^{32}\,3^{7}\,5^{2}\,\pi^{12}}\,\big(527-350\beta-177\beta^2\big)\,\langle g_s^2G^2\rangle\,m_s\,s^{6}\nonumber\\&-\frac{1}{2^{26}\,3^{6}\,5^{2}\,\pi^{10}}\,\big(13-10\beta-3\beta^2\big)\,\langle\bar sg_s\sigma Gs\rangle\,s^{6}\nonumber\\&-\frac{1}{2^{24}\,3^{7}\,5\,\pi^{10}}\,\big(1+4\beta-5\beta^2\big)\,\langle\bar qg_s\sigma Gq\rangle\,s^{6}\nonumber\\&+\frac{11}{2^{31}\,3^{3}\,5^{2}\,7\,\pi^{12}}\,\big(1-2\beta+\beta^2\big)\,\langle g_s^3G^3\rangle\,m_s\,s^{5}\nonumber\\&-\frac{1}{2^{23}\,3^{3}\,5^{2}\,7\,\pi^{8}}\,\big(343-142\beta-201\beta^2\big)\,\langle\bar ss\rangle^{2}\,m_s\,s^{5}\nonumber\\&-\frac{1}{2^{23}\,3^{6}\,5^{2}\,\pi^{10}}\,\big(13-10\beta-3\beta^2\big)\,\langle\bar ss\rangle^{2}\,g_s^{2}\,m_s\,s^{5}\nonumber\\&+\frac{19}{2^{22}\,3^{4}\,5\,7\,\pi^{8}}\,\big(1+4\beta-5\beta^2\big)\,\langle\bar qq\rangle\,\langle\bar ss\rangle\,m_s\,s^{5}\nonumber\\&+\frac{1}{2^{22}\,3^{4}\,5^{2}\,7\,\pi^{8}}\,\big(149-46\beta+149\beta^2\big)\,\langle\bar qq\rangle^{2}\,m_s\,s^{5}\nonumber\\&-\frac{1}{2^{24}\,3^{6}\,5^{2}\,\pi^{10}}\,\big(13-10\beta-3\beta^2\big)\,\langle\bar qq\rangle^{2}\,g_s^{2}\,m_s\,s^{5}\nonumber\\&-\frac{1}{2^{28}\,3^{4}\,5^{2}\,7\,\pi^{10}}\,\big(425-274\beta-151\beta^2\big)\,\langle\bar ss\rangle\,\langle g_s^2G^2\rangle\,s^{5}\nonumber\\&+\frac{1}{2^{25}\,3^{5}\,5^{2}\,7\,\pi^{10}}\,\big(97-242\beta+145\beta^2\big)\,\langle\bar qq\rangle\,\langle g_s^2G^2\rangle\,s^{5}\nonumber\\&-\frac{1}{2^{33}\,3^{6}\,5\,7\,\pi^{12}}\,\big(2449-8066\beta+5617\beta^2\big)\,\langle g_s^2G^2\rangle^{2}\,m_s\,s^{4}\nonumber\\&+\frac{1}{2^{22}\,3^{4}\,7\,\pi^{8}}\,\big(329-146\beta-183\beta^2\big)\,\langle\bar ss\rangle\,\langle\bar sg_s\sigma Gs\rangle\,m_s\,s^{4}\nonumber\\&-\frac{13}{2^{21}\,3^{4}\,7\,\pi^{8}}\,\big(1+4\beta-5\beta^2\big)\,\langle\bar qg_s\sigma Gq\rangle\,\langle\bar ss\rangle\,m_s\,s^{4}\nonumber\\&-\frac{1}{2^{20}\,3^{5}\,\pi^{8}}\,\big(1+4\beta-5\beta^2\big)\,\langle\bar qq\rangle\,\langle\bar sg_s\sigma Gs\rangle\,m_s\,s^{4}\nonumber\\&-\frac{1}{2^{22}\,3^{4}\,7\,\pi^{8}}\,\big(85-26\beta+85\beta^2\big)\,\langle\bar qq\rangle\,\langle\bar qg_s\sigma Gq\rangle\,m_s\,s^{4}+\dots
	\label{eq:rho2}
	\end{align}


\begin{thebibliography}{999}
\bibitem{Gell-Mann:1964ewy}
M.~Gell-Mann, A Schematic Model of Baryons and Mesons,
\href{https://doi.org//10.1016/S0031-9163(64)92001-3}{Phys. Lett. \textbf{8}, 214-215 (1964)}.

\bibitem{Zweig:1964ruk}
G.~Zweig,
An SU(3) model for strong interaction symmetry and its breaking. Version 1,
\href{https://doi.org//10.17181/CERN-TH-401}{CERN Report No. CERN-TH-401 (1964)}.

\bibitem{Zweig:1964jf}
G.~Zweig,
An SU(3) model for strong interaction symmetry and its breaking. Version 2,
\href{https://doi.org//10.17181/CERN-TH-412}{CERN Report No. CERN-TH-412 (1964)}.

\bibitem{Jaffe:1976ig}
R.~L.~Jaffe,
Multi-Quark Hadrons. 1. The Phenomenology of (2 Quark 2 anti-Quark) Mesons,
\href{https://doi.org//10.1103/PhysRevD.15.267}{Phys. Rev. D \textbf{15}, 267 (1977)}.

\bibitem{Jaffe:1976yi}
R.~L.~Jaffe,
Perhaps a Stable Dihyperon,
\href{https://doi.org/10.1103/PhysRevLett.38.195}{Phys. Rev. Lett. \textbf{38}, 195-198 (1977)},
\href{https://doi.org/10.1103/PhysRevLett.38.617}{erratum: Phys. Rev. Lett. \textbf{38}, 617 (1977)}.

\bibitem{Belle:2003nnu}
S.~K.~Choi \textit{et al.} [Belle],
Observation of a narrow charmonium-like state in exclusive $B^\pm \to K^\pm \pi^+ \pi^- J/\psi$ decays,
\href{https://doi.org/10.1103/PhysRevLett.91.262001}{Phys. Rev. Lett. \textbf{91}, 262001 (2003)},
\href{https://arxiv.org/abs/hep-ex/0309032}{[arXiv:hep-ex/0309032 [hep-ex]]}.

\bibitem{Chen:2022asf}
H.~X.~Chen, W.~Chen, X.~Liu, Y.~R.~Liu and S.~L.~Zhu,
An updated review of the new hadron states,
\href{https://doi.org/10.1088/1361-6633/aca3b6}{Rept. Prog. Phys. \textbf{86}, 026201 (2023)},
\href{https://arxiv.org/abs/2204.02649}{[arXiv:2204.02649 [hep-ph]]}.

\bibitem{Brambilla:2019esw}
N.~Brambilla, S.~Eidelman, C.~Hanhart, A.~Nefediev, C.~P.~Shen, C.~E.~Thomas, A.~Vairo and C.~Z.~Yuan,
The $XYZ$ states: experimental and theoretical status and perspectives,
\href{https://doi.org/10.1016/j.physrep.2020.05.001}{Phys. Rept. \textbf{873}, 1-154 (2020)},
\href{https://arxiv.org/abs/1907.07583}{[arXiv:1907.07583 [hep-ex]]}.

\bibitem{LHCb:2015yax}
R.~Aaij \textit{et al.} [LHCb],
Observation of $J/\psi p$ Resonances Consistent with Pentaquark States in $\Lambda_b^0 \to J/\psi K^- p$ Decays,
\href{https://doi.org/10.1103/PhysRevLett.115.072001}{Phys. Rev. Lett. \textbf{115}, 072001 (2015)},
\href{https://arxiv.org/abs/1507.03414}{[arXiv:1507.03414 [hep-ex]]}.

\bibitem{LHCb:2019kea}
R.~Aaij \textit{et al.} [LHCb],
Observation of a narrow pentaquark state, $P_c(4312)^+$, and of two-peak structure of the $P_c(4450)^+$,
\href{https://doi.org/10.1103/PhysRevLett.122.222001}{Phys. Rev. Lett. \textbf{122}, 222001 (2019)},
\href{https://arxiv.org/abs/1904.03947}{[arXiv:1904.03947 [hep-ex]]}.

\bibitem{LHCb:2020jpq}
R.~Aaij \textit{et al.} [LHCb],
Evidence of a $J/\psi\Lambda$ structure and observation of excited $\Xi^-$ states in the $\Xi^-_b \to J/\psi\Lambda K^-$ decay,
\href{https://doi.org/10.1016/j.scib.2021.02.030}{Sci. Bull. \textbf{66}, 1278-1287 (2021)},
\href{https://arxiv.org/abs/2012.10380}{[arXiv:2012.10380 [hep-ex]]}.

\bibitem{LHCb:2022ogu}
R.~Aaij \textit{et al.} [LHCb],
Observation of a J/{\ensuremath{\psi}}{\ensuremath{\Lambda}} Resonance Consistent with a Strange Pentaquark Candidate in B-{\textrightarrow}J/{\ensuremath{\psi}}{\ensuremath{\Lambda}}p{\textasciimacron} Decays,
\href{https://doi.org/10.1103/PhysRevLett.131.031901}{Phys. Rev. Lett. \textbf{131}, 031901 (2023)},
\href{https://arxiv.org/abs/2210.10346}{[arXiv:2210.10346 [hep-ex]]}.

\bibitem{LEPS:2003wug}
T.~Nakano \textit{et al.} [LEPS],
Evidence for a narrow S = +1 baryon resonance in photoproduction from the neutron,
\href{https://doi.org/10.1103/PhysRevLett.91.012002}{Phys. Rev. Lett. \textbf{91}, 012002 (2003)},
\href{https://arxiv.org/abs/hep-ex/0301020}{[arXiv:hep-ex/0301020 [hep-ex]]}.

\bibitem{Hicks:2005gp}
K.~H.~Hicks,
Experimental search for pentaquarks,
\href{https://doi.org/10.1016/j.ppnp.2005.05.002}{Prog. Part. Nucl. Phys. \textbf{55}, 647-676 (2005)},
\href{https://arxiv.org/abs/hep-ex/0504027}{[arXiv:hep-ex/0504027 [hep-ex]]}.

\bibitem{Hicks:2012zz}
K.~H.~Hicks,
On the conundrum of the pentaquark,
\href{https://doi.org/10.1140/epjh/e2012-20032-0}{Eur. Phys. J. H \textbf{37}, 1-31 (2012)}.

\bibitem{Gao:2000az}
H.~Gao, T.~S.~H.~Lee and V.~Marinov,
Phi0 - N bound state,
\href{https://doi.org/10.1103/PhysRevC.63.022201}{Phys. Rev. C \textbf{63}, 022201 (2001)},
\href{https://arxiv.org/abs/nucl-th/0010042}{[arXiv:nucl-th/0010042 [nucl-th]]}.

\bibitem{ALICE:2021cpv}
S.~Acharya \textit{et al.} [ALICE],
Experimental Evidence for an Attractive p-$\phi$ Interaction,
\href{https://doi.org/10.1103/PhysRevLett.127.172301}{Phys. Rev. Lett. \textbf{127}, 172301 (2021)},
\href{https://arxiv.org/abs/2105.05578}{[arXiv:2105.05578 [nucl-ex]]}.

\bibitem{Lyu:2022imf}
Y.~Lyu, T.~Doi, T.~Hatsuda, Y.~Ikeda, J.~Meng, K.~Sasaki and T.~Sugiura,
Attractive N-{\ensuremath{\phi}} interaction and two-pion tail from lattice QCD near physical point,
\href{https://doi.org/10.1103/PhysRevD.106.074507}{Phys. Rev. D \textbf{106}, 074507 (2022)},
\href{https://arxiv.org/abs/2205.10544}{[arXiv:2205.10544 [hep-lat]]}.

\bibitem{BESIII:2024muk}
M.~Ablikim \textit{et al.} [BESIII],
Study of the decay ${\psi}(3686){\rightarrow}{\Sigma}^0{\bar{\Sigma}}{\textasciimacron}^0{\phi}$,
\href{https://doi.org/10.1103/PhysRevD.111.052012}{Phys. Rev. D \textbf{111}, 052012 (2025)},
\href{https://arxiv.org/abs/2412.06409}{[arXiv:2412.06409 [hep-ex]]}.

\bibitem{Liu:2025hvc}
X.~Liu, Y.~Tan, Y.~Wu, D.~Chen, H.~Huang and J.~Ping,
Dynamical study of hidden-strange pentaquarks as analogs of the hidden-charm states,
\href{https://doi.org/10.1140/epjc/s10052-026-15819-5}{Eur. Phys. J. C \textbf{86}, 605 (2026)},
\href{https://arxiv.org/abs/2512.11915}{[arXiv:2512.11915 [hep-ph]]}.

\bibitem{Ben:2025vfw}
D.~Ben and S.~Q.~Zhang,
Strange pentaquark molecules in QCD sum rules,
\href{https://doi.org/10.1103/hbtg-qny8}{Phys. Rev. D \textbf{114}, 034030 (2026)},
\href{https://arxiv.org/abs/2510.13548}{[arXiv:2510.13548 [hep-ph]]}.

\bibitem{Bicudo:2003rw}
P.~Bicudo and G.~M.~Marques,
The Theta+(1540) as a heptaquark with the overlap of a pion, a kaon and a nucleon,
\href{https://doi.org/10.1103/PhysRevD.69.011503}{Phys. Rev. D \textbf{69}, 011503 (2004)},
\href{https://arxiv.org/abs/hep-ph/0308073}{[arXiv:hep-ph/0308073 [hep-ph]]}.

\bibitem{NunezV:2004qam}
M.~Nunez V., S.~Lerma H., P.~O.~Hess, S.~Jesgarz, O.~Civitarese and M.~Reboiro,
Modelling pentaquark and heptaquark states,
\href{https://doi.org/10.1103/PhysRevC.70.025201}{Phys. Rev. C \textbf{70}, 025201 (2004)},
\href{https://arxiv.org/abs/nucl-th/0405052}{[arXiv:nucl-th/0405052 [nucl-th]]}.

\bibitem{Park:2017mdp}
A.~Park, W.~Park and S.~H.~Lee,
Heptaquarks with two heavy antiquarks in a simple chromomagnetic model,
\href{https://doi.org/10.1103/PhysRevD.96.034029}{Phys. Rev. D \textbf{96}, 034029 (2017)},
\href{https://arxiv.org/abs/1706.10025}{[arXiv:1706.10025 [hep-ph]]}.

\bibitem{Shifman:1978bx}
M.~A.~Shifman, A.~I.~Vainshtein and V.~I.~Zakharov,
QCD and Resonance Physics. Theoretical Foundations,
\href{https://doi.org/10.1016/0550-3213(79)90022-1}{Nucl. Phys. B \textbf{147}, 385-447 (1979)}.

\bibitem{Shifman:1978by}
M.~A.~Shifman, A.~I.~Vainshtein and V.~I.~Zakharov,
QCD and Resonance Physics: Applications,
\href{https://doi.org/10.1016/0550-3213(79)90023-3}{Nucl. Phys. B \textbf{147}, 448-518 (1979)}.

\bibitem{Reinders:1984sr}
L.~J.~Reinders, H.~Rubinstein and S.~Yazaki,
Hadron Properties from QCD Sum Rules,
\href{https://doi.org/10.1016/0370-1573(85)90065-1}{Phys. Rept. \textbf{127}, 1 (1985)}.

\bibitem{Ioffe:1981kw}
B.~L.~Ioffe,
Calculation of Baryon Masses in Quantum Chromodynamics,
\href{https://doi.org/10.1016/0550-3213(81)90259-5}{Nucl. Phys. B \textbf{188}, 317-341 (1981)},
\href{https://doi.org/10.1016/0550-3213(81)90315-1}{[erratum: Nucl. Phys. B \textbf{191}, 591-592 (1981)]}.

\bibitem{Agaev:2020zad}
S.~Agaev, K.~Azizi and H.~Sundu,
Four-quark exotic mesons,
\href{https://doi.org/10.3906/fiz-2003-15}{Turk. J. Phys. \textbf{44}, 95-173 (2020)},
\href{https://arxiv.org/abs/2004.12079}{[arXiv:2004.12079 [hep-ph]]}.

\bibitem{Azizi:2023iym}
K.~Azizi, Y.~Sarac and H.~Sundu,
Investigation of the strange pentaquark candidate P{\ensuremath{\psi}}s{\ensuremath{\Lambda}}(4338)0 recently observed by LHCb,
\href{https://doi.org/10.1103/PhysRevD.108.074010}{Phys. Rev. D \textbf{108}, 074010 (2023)},
\href{https://arxiv.org/abs/2304.00604}{[arXiv:2304.00604 [hep-ph]]}.

\bibitem{Yang:2022uot}
P.~Yang and W.~Chen,
QCD sum rule study for hidden-strange pentaquarks*,
\href{https://doi.org/10.1088/1674-1137/ac9889}{Chin. Phys. C \textbf{47}, 013105 (2023)},
\href{https://arxiv.org/abs/2203.15616}{[arXiv:2203.15616 [hep-ph]]}.

\bibitem{Mutuk:2022zgn}
H.~Mutuk and K.~Azizi,
Investigation of ${\Delta}^0{\Delta}^0$ dibaryon in QCD,
\href{https://doi.org/10.1103/PhysRevD.105.094021}{Phys. Rev. D \textbf{105}, 094021 (2022)},
\href{https://arxiv.org/abs/2204.03050}{[arXiv:2204.03050 [hep-ph]]}.

\bibitem{Ahmadi:2025vjv}
M.~Ahmadi, H.~Mohseni and K.~Azizi,
QCD sum rule study of the tensor {\ensuremath{\Delta}}0{\ensuremath{\Delta}}0 dibaryon state,
\href{https://doi.org/10.1103/nfm8-q2hq}{Phys. Rev. D \textbf{112}, 094003 (2025)},
\href{https://arxiv.org/abs/2508.12105}{[arXiv:2508.12105 [hep-ph]]}.

\bibitem{Duan:2024uuf}
F.~B.~Duan, Q.~N.~Wang, Z.~Y.~Yang, X.~L.~Chen and W.~Chen,
Doubly charmed pentaquark states in QCD sum rules,
\href{https://doi.org/10.1103/PhysRevD.109.094018}{Phys. Rev. D \textbf{109}, 094018 (2024)},
\href{https://arxiv.org/abs/2401.10078}{[arXiv:2401.10078 [hep-ph]]}.

\bibitem{Jido:1996ia}
D.~Jido, N.~Kodama and M.~Oka,
Negative parity nucleon resonance in the QCD sum rule,
\href{https://doi.org/10.1103/PhysRevD.54.4532}{Phys. Rev. D \textbf{54}, 4532-4536 (1996)},
\href{https://arxiv.org/abs/hep-ph/9604280}{[arXiv:hep-ph/9604280 [hep-ph]]}.

\bibitem{Ohtani:2012ps}
K.~Ohtani, P.~Gubler and M.~Oka,
Parity projection of QCD sum rules for the nucleon,
\href{https://doi.org/10.1103/PhysRevD.87.034027}{Phys. Rev. D \textbf{87}, 034027 (2013)},
\href{https://arxiv.org/abs/1209.1463}{[arXiv:1209.1463 [hep-ph]]}.

\bibitem{Lucha:2019pmp}
W.~Lucha, D.~Melikhov and H.~Sazdjian,
Tetraquark-adequate formulation of QCD sum rules,
\href{https://doi.org/10.1103/PhysRevD.100.014010}{Phys. Rev. D \textbf{100}, 014010 (2019)},
\href{https://arxiv.org/abs/1901.03881}{[arXiv:1901.03881 [hep-ph]]}.

\bibitem{Lucha:2019cpe}
W.~Lucha, D.~Melikhov and H.~Sazdjian,
Tetraquark-adequate QCD sum rules for quark-exchange processes,
\href{https://doi.org/10.1103/PhysRevD.100.074029}{Phys. Rev. D \textbf{100}, 074029 (2019)},
\href{https://arxiv.org/abs/1909.06324}{[arXiv:1909.06324 [hep-ph]]}.

\bibitem{Chung:1981cc}
Y.~Chung, H.~G.~Dosch, M.~Kremer and D.~Schall,
Baryon Sum Rules and Chiral Symmetry Breaking,
\href{https://doi.org/10.1016/0550-3213(82)90154-7}{Nucl. Phys. B \textbf{197}, 55-75 (1982)}.

\bibitem{Colangelo:2000dp}
P.~Colangelo and A.~Khodjamirian,
QCD sum rules, a modern perspective,
\href{https://doi.org/10.1142/9789812810458_0033}{CERN Report No. CERN-TH-2000-296 (2000)},
\href{https://arxiv.org/abs/hep-ph/0010175}{[arXiv:hep-ph/0010175 [hep-ph]]}.

\bibitem{Wang:2017zjw}
Z.~G.~Wang,
Analysis of $\Omega _c(3000)$ , $\Omega _c(3050)$ , $\Omega _c(3066)$ , $\Omega _c(3090)$ and $\Omega _c(3119)$ with QCD sum rules,
\href{https://doi.org/10.1140/epjc/s10052-017-4895-5}{Eur. Phys. J. C \textbf{77}, 325 (2017)},
\href{https://arxiv.org/abs/1704.01854}{[arXiv:1704.01854 [hep-ph]]}.

\bibitem{Azizi:2023tmw}
K.~Azizi, Y.~Sarac and H.~Sundu,
Investigation of $\Lambda (1405)$ as a molecular pentaquark state,
\href{https://doi.org/10.1140/epjc/s10052-024-12795-6}{Eur. Phys. J. C \textbf{84}, 428 (2024)},
\href{https://arxiv.org/abs/2306.07393}{[arXiv:2306.07393 [hep-ph]]}.

\bibitem{Rarita:1941mf}
W.~Rarita and J.~Schwinger,
On a theory of particles with half integral spin,
\href{https://doi.org/10.1103/PhysRev.60.61}{Phys. Rev. \textbf{60}, 61 (1941)}.

\bibitem{Asmaee:2025elo}
Z.~Asmaee, N.~Hajirasouliha and K.~Azizi,
Tensor form factors of the {\ensuremath{\Delta}}+ baryon induced by isovector and isoscalar currents in QCD,
\href{https://doi.org/10.1103/mlt1-gvnw}{Phys. Rev. D \textbf{113}, 054002 (2026)},
\href{https://arxiv.org/abs/2511.12360}{[arXiv:2511.12360 [hep-ph]]}.

\bibitem{Asmaee:2026wrk}
Z.~Asmaee and K.~Azizi,
Tensor form factors of decuplet hyperons in QCD,
\href{https://doi.org/10.1103/zwcs-5qx3}{Phys. Rev. D \textbf{113}, 094020 (2026)},
\href{https://arxiv.org/abs/2601.17948}{[arXiv:2601.17948 [hep-ph]]}.

\bibitem{Asmaee:2026nhr}
Z.~Asmaee and K.~Azizi,
Photon and gluon gravitational form factors of proton in QCD,
\href{https://arxiv.org/abs/2608.23788}{[arXiv:2608.23788 [hep-ph]]}.

\bibitem{Khodjamirian:2020btr}
A.~Khodjamirian,
Hadron Form Factors,
\href{https://doi.org/10.1201/9781315142005}{CRC Press, Taylor \& Francis Group, Boca Raton, FL, USA (2020)}.

\bibitem{Bansal:2022hhz}
A.~Bansal,
$D^0\rightarrow \bar p e^+$ Form Factors in LCSR,
\href{https://arxiv.org/abs/2205.13564}{[arXiv:2205.13564 [hep-ph]]}.

\bibitem{Drukarev:2004fn}
E.~G.~Drukarev, M.~G.~Ryskin and V.~A.~Sadovnikova,
QCD sum rules description of nucleons in asymmetric nuclear matter,
\href{https://doi.org/10.1103/PhysRevC.70.065206}{Phys. Rev. C \textbf{70}, 065206 (2004)},
\href{https://arxiv.org/abs/nucl-th/0406027}{[arXiv:nucl-th/0406027 [nucl-th]]}.

\bibitem{Araki:2014qya}
K.~J.~Araki, K.~Ohtani, P.~Gubler and M.~Oka,
QCD sum rules on the complex Borel plane,
\href{https://doi.org/10.1093/ptep/ptu092}{PTEP \textbf{2014}, 073B03 (2014)},
\href{https://arxiv.org/abs/1403.6299}{[arXiv:1403.6299 [hep-ph]]}.

\bibitem{ParticleDataGroup:2024cfk}
S.~Navas \textit{et al.} [Particle Data Group],
Review of particle physics,
\href{https://doi.org/10.1103/PhysRevD.110.030001}{Phys. Rev. D \textbf{110}, 030001 (2024)}.

\bibitem{ParticleDataGroup:2026mpi}
F.~Takahashi \textit{et al.} [Particle Data Group],
Review of Particle Physics,
\href{https://doi.org/10.1142/s0217751x26300115}{Int. J. Mod. Phys. A \textbf{41}, 2630011 (2026)}.

\bibitem{Ioffe:2005ym}
B.~L.~Ioffe,
QCD at low energies,
\href{https://doi.org/10.1016/j.ppnp.2005.05.001}{Prog. Part. Nucl. Phys. \textbf{56}, 232-277 (2006)},
\href{https://arxiv.org/abs/hep-ph/0502148}{[arXiv:hep-ph/0502148 [hep-ph]]}.

\bibitem{Belyaev:1982sa}
V.~M.~Belyaev and B.~L.~Ioffe,
Determination of Baryon and Baryonic Resonance Masses from QCD Sum Rules. 1. Nonstrange Baryons,
Sov. Phys. JETP \textbf{56}, 493-501 (1982).

\bibitem{Narison:2010cg}
S.~Narison,
Gluon condensates and c, b quark masses from quarkonia ratios of moments,
\href{https://doi.org/10.1016/j.physletb.2011.09.116}{Phys. Lett. B \textbf{693}, 559-566 (2010)},
\href{https://doi.org/10.1016/j.physletb.2010.09.007}{[erratum: Phys. Lett. B \textbf{705}, 544-544 (2011)]},
\href{https://arxiv.org/abs/1004.5333}{[arXiv:1004.5333 [hep-ph]]}.

\bibitem{Narison:2011xe}
S.~Narison,
Gluon Condensates and precise $\overline{m}_{c,b}$ from QCD-Moments and their ratios to Order $\alpha_s^3$ and {\ensuremath{<}} G$^4$ {\ensuremath{>}},
\href{https://doi.org/10.1016/j.physletb.2011.11.058}{Phys. Lett. B \textbf{706}, 412-422 (2012)},
\href{https://arxiv.org/abs/1105.2922}{[arXiv:1105.2922 [hep-ph]]}.
\end{thebibliography}
\end{document}